\documentclass[11pt,a4paper]{article}
\usepackage[width=168mm,height=263mm,includeheadfoot]{geometry}
\usepackage{amsmath,amssymb,amsthm,booktabs,tikz}
\usepackage[bookmarksnumbered=true,colorlinks=true,linkcolor=teal,citecolor=teal,urlcolor=teal]{hyperref}
\hypersetup{pdftitle={Computing high-temperature series for Ising models in subexponential bit time and sublinear working space},pdfauthor={Z. C. Tu}}
\definecolor{sea}{RGB}{0,96,114}
\definecolor{rust}{RGB}{168,65,22}
\newtheorem{theorem}{Theorem}
\newtheorem{lemma}[theorem]{Lemma}
\newtheorem{proposition}[theorem]{Proposition}
\newtheorem{corollary}[theorem]{Corollary}
\newtheorem{maincor}{Corollary}[theorem]
\newcommand{\Site}{\textnormal{\textsc{SiteResidue}}}
\newcommand{\poly}{\operatorname{poly}}
\newcommand{\Z}{\mathbb Z}
\newcommand{\Q}{\mathbb Q}
\newcommand{\N}{\mathbb N_0}
\newcommand{\Count}{\textnormal{\textsc{Count}}}

\newcommand{\Entry}{\textnormal{\textsc{Entry}}}
\newcommand{\Mean}{\textnormal{\textsc{Mean}}}
\newcommand{\Budget}{\textnormal{\textsc{Budget}}}
\newcommand{\First}{\textnormal{\textsc{First}}}
\newtheorem{auxprop}{Proposition}

\newcommand{\Bits}{\textnormal{\textsc{BitStream}}}
\newcommand{\Stream}{\textnormal{\textsc{Stream}}}
\newcommand{\Series}{\textnormal{\textsc{Series}}}
\newcommand{\Res}{\textnormal{\textsc{Residue}}}
\newcommand{\Pow}{\textnormal{\textsc{Power}}}
\newcommand{\Sel}{\mathcal I}
\newtheorem*{coefest}{Coefficient bound}
\newcommand{\e}{\mathrm e}
\newcommand{\Tr}{\mathcal T}

\makeatletter
\renewcommand\section{\@startsection{section}{1}{\z@}%
 {-2.6ex plus -.8ex minus -.2ex}{1.35ex plus .2ex}{\normalfont\Large\bfseries}}
\renewcommand\subsection{\@startsection{subsection}{2}{\z@}%
 {-2.1ex plus -.7ex minus -.2ex}{1ex plus .2ex}{\normalfont\large\bfseries}}
\renewcommand\paragraph{\@startsection{paragraph}{4}{\z@}%
 {1.75ex plus .4ex minus .2ex}{-0.8em}{\normalfont\normalsize\bfseries}}
\makeatother
\AtBeginDocument{\setlength{\abovedisplayskip}{7pt plus 2pt minus 2pt}
\setlength{\belowdisplayskip}{7pt plus 2pt minus 2pt}}
\title{Computing high-temperature series for Ising models\\
in subexponential bit time and sublinear working space}
\author{Z. C. Tu\\
\small School of Physics and Astronomy, Beijing Normal University, Beijing 100875, China}
\date{December 29, 2026}
\begin{document}
\maketitle
\vspace{-1.5em}
\begin{abstract}
We give a deterministic algorithm for the high-temperature series of the
zero-field nearest-neighbour Ising model on $\Z^d$. For fixed $d\ge2$
it writes all pressure coefficients through order $N$ in
$t=\tanh(\beta J)$ as reduced fractions in
$\exp(O_d(N^{1-1/d}))\poly_d(N)$ bit operations with
$O_d(N^{1-1/d})$ working bits in the same execution.
The exponent is $2/3$ on the simple cubic lattice.
Although a finite box can have order $N^d$ sites, a contributing
edge set uses at most $N$ bonds. We select a unique balanced cut
for each set and bound the total number of bits needed to encode
its occupied crossings along a recursive path. We regenerate
output digits from small residues. A product of $2^d$ box factors
gives the same resource bounds for the integer coefficients of
the normalized partition function per site. We determine the
shortest sufficient sides for this product. A zero-free disk
gives corresponding bounds in the requested precision at fixed
rational $t$ in a high-temperature interval. We also recover the
logarithmic derivative from vertex counts modulo any $q\ge2$
without increasing the modulus. On the cubic lattice the leading
coefficients of the associated moment polynomials have an
exponential growth rate greater than $13$.
\end{abstract}


\section{Introduction}\label{sec:intro}
At zero magnetic field, differentiating the high-temperature series of
the Ising pressure gives the internal energy and specific heat. The
large-order behaviour of these series provides information about the
critical point. On the square lattice, Onsager's solution \cite{onsager}
explains the logarithmic divergence of the specific heat. Its integral
also gives an explicit high-temperature expansion \cite{ons} whose
first $N$ coefficients can be computed in polynomial bit time.
On the simple cubic lattice, how much time and working memory suffice
to compute the entire series through order $N$ without assuming a
closed form?

Bhanot et al.~\cite{bhanot} used a recursive transfer matrix to
compute the simple cubic free energy through order 24 and estimate
the specific-heat exponent. The finite-lattice method \cite{enting}
recovers infinite-volume coefficients from weighted sums over finite
boxes. In three dimensions the weights of Guttmann and Enting
\cite{ge} leave only six values of the sum of the side lengths at
a sufficiently large cutoff. Arisue and Fujiwara \cite{af}
restricted bond occupations between successive layers and reached
order 46. Their estimate of the computing time has $N\log N$ in
the exponent. We study the asymptotic cost of exact coefficient
generation, including the memory used by the arithmetic.

Even a single box can be large. Two paths between opposite corners of
an $L\times L\times L$ cube, taking the axes in opposite orders,
form a polygon of length $6(L-1)$. A plane perpendicular to an axis
has $L^2$ possible crossing bonds. Yet for any configuration of at
most $N$ bonds some plane in the middle third meets only $O(N/L)$
of them. These scales balance at $L\asymp N^{1/3}$. Summing over
all eligible planes would count the same configuration several times.
We select one plane at each recursive split by comparing the total
occupations of groups of planes. The comparisons can be checked
when the two sides are joined. Along a path, the binary lengths of
the indices describing all occupied crossings sum to $O(N^{2/3})$.
This controls the size of the search tree and the memory used in a
depth-first traversal. A separate difficulty remains. A register
sized to our coefficient height bound would use linearly many bits.
We therefore regenerate the digits from small residues and reduce
each fraction as we write it.

\subsection{Model and main result}

Let $G=(V,E)$ be a finite free box in the nearest-neighbour lattice
$\Z^d$. Write $K=\beta J$, $t=\tanh K$, and let $\partial F$ be the
set of odd-degree vertices of $F\subseteq E$. Expanding each factor
$\exp(K\sigma_x\sigma_y)=\cosh K(1+t\sigma_x\sigma_y)$ and summing
over $\sigma_x=\pm1$ gives the even-subgraph expansion
of van der Waerden~\cite{vdw}
\begin{equation}\label{eq:Z}
 Z_G=2^{|V|}(\cosh K)^{|E|}P_G(t),\qquad
 P_G(t)=\sum_{F\subseteq E:\,\partial F=\varnothing} t^{|F|}.
\end{equation}
Use free boxes with every side tending to infinity. Initially all limits
of series are coefficientwise. Define
\begin{equation}\label{eq:pressure}
 \Phi_d=\lim_G |V|^{-1}\log P_G=\sum_{n\ge1}a_nt^n,\quad
 U=t\Phi_d'=\sum_{n\ge1}b_nt^n,\quad b_n=na_n .
\end{equation}
The dimensionless pressure and the free energy per site are
\begin{equation}\label{eq:phys}
 \psi_d=\log 2-\tfrac d2\log(1-t^2)+\Phi_d,\qquad
 f_d=-\psi_d/\beta\quad(\beta\ne0).
\end{equation}
Thus $[t^n]\psi_d=(b_n+d\,\mathbf1_{2\mid n})/n$ for $n\ge1$.
The constant $\log 2$ is kept symbolically. Analytic evaluation is
addressed in Sect.~\ref{sec:tail}.

The input is the truncation order $N$. We charge the bit cost
of constructing the boxes, computing their contributions and
writing the infinite-volume coefficients. Only the read-only input
and the output already written are excluded from working space.

\begin{theorem}\label{main}
Fix $d\ge2$. On input $N\ge1$ in binary, a deterministic multitape
Turing machine with a read-only input and a write-only sequential
output emits, in order, one record per $n=1,\ldots,N$ of the form
\[
 \left(n,\ b_n,\ a_n=\frac{b_n}{n},\
 [t^n]\psi_d=\frac{b_n+d\,\mathbf1_{2\mid n}}{n}\right).
\]
Integers use binary magnitude, most significant bit first, with
a minus sign for negative values. Fields are delimited. Each
fraction is reduced, with a positive denominator, and zero is
$0/1$. The $b_n$ are integers. The same
execution has bit time and working space
\begin{align}
 T_d(N)&=\exp\!\bigl(O_d(N^{1-1/d})\bigr)\poly_d(N),\label{eq:time}\\
 S_d(N)&=O_d(N^{1-1/d})\quad\text{bits}.\label{eq:space}
\end{align}
For binary $q\ge2$, the list of $b_n\bmod q$ can be
emitted with factor $\poly_d(N,\log q)$ in
\eqref{eq:time} and $O_d(N^{1-1/d}+\log q)$ working bits.
\end{theorem}

Removing the elementary factors in \eqref{eq:Z} defines the
normalized partition function per site as the formal series
\begin{equation}\label{eq:site}
 \mathcal Z_d(t)=\lim_G P_G(t)^{1/|V|}=e^{\Phi_d(t)}
   =\sum_{n\ge0}g_n t^n,\qquad g_0=1 .
\end{equation}
The root has constant term one. The limit follows coefficientwise
from \eqref{eq:pressure}. Restoring the elementary factors gives
$e^{\psi_d}=2(1-t^2)^{-d/2}\mathcal Z_d$.

\begin{maincor}[Normalized partition function per site]\label{cor:site}
For each fixed $d\ge2$ the coefficients $g_n$ are integers.
In the model of Theorem~\ref{main}, one execution writes
$(n,g_n)$ for $0\le n\le N$ in increasing order, with the integer
conventions of Theorem~\ref{main},
within both bounds \eqref{eq:time} and \eqref{eq:space}.
\end{maincor}

The bounds use $N$ as the size parameter and include all recomputation.
For $d=1$ a free interval has $P_G=1$. For $d=2$ we compare with
Onsager's solution in Sect.~\ref{sec:interval}.

\begin{table}[!ht]
\centering\small
\caption{Upper bounds at fixed dimension. Put $\alpha=1-1/d$,
$\ell=\lceil\log_2(N+2)\rceil$ and $L=\lceil\log_2(q+1)\rceil$.
The entries use big $O$ notation. Time bounds omit polynomial
factors before taking logs. All lists end at $N$. The last row assumes
fixed $t\in\Q$ with $|t|<R_d$ as in Corollary~\ref{cor:bits}.}\label{tab:resources}
\begin{tabular}{@{}llll@{}}
\toprule
Input and method & Output & Log bit time & Working bits\\
\midrule
$N$, periodic classes & $b_n$ & $(N\ell)^\alpha$ &
 $\exp(O_d((N\ell)^\alpha))$\\
$N$, recursive cuts & pressure records & $N^\alpha$ & $N^\alpha$\\
$N$, $2^d$ box factors & $g_n$ & $N^\alpha$ & $N^\alpha$\\
$N$, vertex activity & $G_m,A_m$ and records & $N^\alpha$ & $N^\alpha$\\
$N,q$, direct vertex queries & $b_n\bmod q$ & $N^\alpha$ & $N^\alpha+\ell L$\\
$N,q$, internal CRT & $b_n\bmod q$ & $N^\alpha$ & $N^\alpha+L$\\
$b$, fixed coupling & $\psi_d(t)$ within $2^{-b}$ & $b^\alpha$ & $b^\alpha$\\
\bottomrule
\end{tabular}
\end{table}

Sections~\ref{sec:boxes}--\ref{sec:cost} prove Theorem~\ref{main}
and Corollary~\ref{cor:site}.
The lower bounds in Sect.~\ref{sec:lower} concern specified implementations.
Section~\ref{sec:tail} gives certified pressure estimates.
Table~\ref{tab:resources} counts live bits. Some checks in
Sect.~\ref{sec:checks} use dense tables. Section~\ref{sec:conclusion}
discusses the remaining cost. Appendix~\ref{app:alg} collects the pseudocode.

Theorem~\ref{thm:vertex} treats the moment polynomials studied by
Moussa \cite{moussa}. Two logarithmic derivatives of one integral
series permit modular recovery from finite boxes. Using the hard-core
interpretation of Butera and Pernici \cite{bp} and deletion ratios
of Scott and Sokal \cite{ss}, Theorem~\ref{thm:growth} bounds the
growth of the leading moment coefficients, a different sequence from $b_n$.

\subsection{Series generation and recent results on the cubic model}

\paragraph{The two output series.}
For the simple cubic lattice, Li et al.~\cite[Lemma~C.1]{liDA}
proved integrality of the normalized series and its logarithmic
derivative by taking mixed differences of box logarithms.
Their Theorems~4.1 and 4.4~\cite{liDA} imply that both
$e^{\Phi_3}$ and $e^{\psi_3}$ are non-D-finite at isotropic high
temperature. A D-finite series satisfies a nontrivial linear
differential equation with polynomial coefficients. Thus the coefficients $g_n$
of \eqref{eq:site} for $d=3$ admit no fixed-order linear recurrence with
polynomial coefficients in $n$. For each of the two pressures,
Li et al.\ exclude algebraic differential equations through order
two and leave D-finiteness open. These results concern the form
of an equation for a single series. A computation can use other
series as intermediate quantities. For instance,
\[
 ng_n=\sum_{j=1}^n b_jg_{n-j}
\]
has growing length and uses the pressure coefficients. Keeping the
two lists makes the conversion straightforward but gives no
sublinear space bound. Section~\ref{sec:site} instead computes
each $g_n$ from $2^d$ factors. We specify the finite side lengths
that suffice at order $n$ and account for every bit of the output.

In a second preprint, Li et al.~\cite[Theorems~4.5, 6.1 and B.5]{li}
expand the pressure in moment polynomials and reconstruct
their coefficients from traces on a periodic cube. Their finite-shell
identity \cite[Theorem~A.3]{li} provides another starting point.
Section~\ref{sec:vertex} evaluates the required finite boxes by
counting vertex sets and proves that these counts modulo $q$ suffice
to recover $b_n\bmod q$. The proof of Theorem~\ref{main} uses
only the bond expansion.

\paragraph{Scope of the comparison.}
For independent variables and generic temperature paths, earlier
work \cite[Theorems~2.1--2.4]{tu} establishes non-D-finiteness
using cyclotomic poles. At low temperature the ALLVERSE Team
\cite[Theorems~1 and~8]{allverse} proves algebraic independence
of the reduced pressure and its mixed derivatives in two or
three independent weights. Specialization to one variable can
destroy such independence. In a magnetic field Luo and Tian
\cite{luotian} exclude algebraic differential equations in the
coupling outside a countable exceptional set of dimensionless
fields in $d\ge2$. Their result does not apply at zero field.

\subsection{Relation to counting algorithms}
Zbarsky \cite{zb} selects sparse periodic hyperplanes for walks
and polygons. Nederlof \cite{ne} uses the first light separator
to count pattern copies, while Nederlof and Szil\'agyi \cite{ns}
apply inclusion--exclusion over sparse lines.
Section~\ref{sec:compare} compares the choices of cuts. For the same even-subgraph
sum, the recursive upper bound saves a factor $(\log N)^{1-1/d}$
in the exponent compared with our single periodic grid in
Appendix~\ref{sec:period}.

Patel and Regts \cite{pr} use initial coefficients to approximate
graph polynomials on bounded-degree graphs. In geometric separator
bounds \cite{berg}, raising the number of objects to the power
$1-1/d$ would give order $N^{d-1}$ for a box of volume $\Theta(N^d)$.
The random low-treewidth covers of Marx and Pilipczuk \cite{mp}
can cover a solution more than once. Cycle counting in planar
triangulations \cite{cm} requires connectivity, whereas our box
polynomials include disconnected even sets. Algebraization can
save space in dynamic programming \cite{ln}, including for grid
matchings \cite{fy}. Here the space bound follows by encoding the
occupied crossings and regenerating individual bits.

\paragraph{Counting by volume and by series order.}
Bhattacharjee's preprint \cite{bhatt} gives two ways of computing the
complete even-subgraph polynomial on a finite graph with $v=|V|$,
$m=|E|$ and bounded maximum degree $\Delta$. For unit couplings at
zero field, a spin configuration with $j$ disagreeing bonds has
energy $2j-m$. Thus the density of states in
\cite[Theorem~6.18(i)]{bhatt} gives the multiplicities $H_j$ in
\begin{equation}\label{eq:spinbox}
 P_G(t)=2^{-v}\sum_{j=0}^m H_j(1+t)^{m-j}(1-t)^j .
\end{equation}
This follows by grouping the spin sum in \eqref{eq:Z}.
Alternatively, in \cite[Theorem~7.5(i)]{bhatt} give each edge
weight one and allow all even degrees, including zero, at every
vertex. The counts at weight $j$ give $[t^j]P_G$ directly.
Allowing only odd degrees on a prescribed set $S$ and only even
degrees elsewhere gives the counts with $\partial F=S$.

The energy bound in the spin problem is $m=O_\Delta(v)$.
In the edge problem the local factors act on $m$ Boolean variables.
For these specializations the weighted counting theorem
\cite[Theorem~5.3 and Lemma~5.5]{bhatt} gives polynomial space
and deterministic bit time
\[
 \poly(v)\,2^{O_\Delta(v(\log\log v)^2/\sqrt{\log v})}.
\]
Here the bit estimate uses polynomial dimension of the truncated
algebra and bounded integer coefficients in the local factors.

The same theorem applies to our vertex polynomial
\eqref{eq:vertexQ}. To see this, set $B=dv+1$, let $s_u$ be a
Boolean occupancy with $s_u=0$ outside the box, and put
\[
 f_u=s_u\left(d-\sum_{i=1}^d s_{u+e_i}\right),\qquad
 \phi_u=W^{Bs_u+f_u}.
\]
Each internal occupied bond is subtracted once. For the occupied
set $S$, $\sum_u f_u=E_D(S)\le dv<B$. Hence
\[
 \sum_{\boldsymbol s}\prod_{u\in D}\phi_u
  =\sum_{a,e} [x^ay^e]Q_D(x,y)\, W^{Ba+e}.
\]
The exponent determines both indices. There are $v$ factors, each
depending on at most $d+1$ sites. Multilinear interpolation on the
Boolean cube expresses each coefficient of a local monomial as
a signed sum of at most $2^{d+1}$ powers of $W$. The algebra
$\Q[W]/(W^{Bv+dv+1})$ has dimension $O_d(v^2)$ and retains every
term. For the hard-core specialization, \cite[Theorem~6.7]{bhatt}
also covers the independence polynomial on arbitrary graphs in
polynomial space, with $(\log v)^{1/4}$ in place of $\sqrt{\log v}$
in the exponent denominator.

The distinction is the size parameter. To keep activity orders
$a\le N$ one may take $B=dN+1$ and work modulo $W^{B(N+1)}$.
Indeed $e\le da<B$ for retained terms, and every higher activity
order vanishes. This reduces the dimension to $O_d(N^2)$ but
leaves the number of Boolean variables unchanged. Each of the $2^d$ boxes in Sect.~\ref{sec:site} has
$v=\Theta_d(N^d)$ sites. Direct substitution gives an exponent
$O_d(N^d(\log\log N)^2/\sqrt{\log N})$. This upper bound alone
does not imply \eqref{eq:time} and \eqref{eq:space}, nor does it
give a lower bound for other implementations. We use the order
restriction to limit the occupied bonds on selected cuts before
summing over configurations. The resulting bound includes the
working bits for the ordered, reduced output.

\section{Exact reduction to free boxes}\label{sec:boxes}
For $a\in\N^d$ let $D_a=\prod_i\{0,\ldots,a_i\}$ with all internal
lattice edges, $P_a=P_{D_a}$ and $U_a=tP_a'/P_a$.
Write $|a|_1=\sum_i a_i$ and use componentwise inequalities.
Put $M=\lfloor N/2\rfloor$. Congruences of univariate series below
are modulo $t^{N+1}$.

\begin{lemma}\label{lem:support}
Assign an independent variable $z_e$ to each edge in \eqref{eq:Z}.
For a prescribed nonzero multi-index $\alpha$, the coefficient of
$z^\alpha$ in $\log P_G(\boldsymbol z)$ is independent of the
ambient graph outside its edge support. A nonzero coefficient has
connected support. For each such nonzero coefficient, the edge
multigraph of multiplicities $\alpha_e$ has even degrees. If its coordinate spans are $s_i$, then
$2|s|_1\le\sum_e\alpha_e$.
\end{lemma}
\begin{proof}
Work over $\Q$ and set all variables outside the support to zero.
The polynomial becomes the even-subgraph polynomial on the support,
with isolated sites immaterial. For disjoint vertex components it
factors, so its formal logarithm is a sum and has no monomial meeting
two components. This argument retains the multiplicities of $\alpha$.
In the expansion of $\log(1+(P_G-1))$ each contributing product is
a list of nonempty even subgraphs. Its degrees add with multiplicity.
For each intermediate plane $x_i=k+1/2$ between the extreme occupied
coordinates, connectivity gives at least one crossing. The sum of
degrees on one side counts internal edges twice and crossing edges
once, so the crossing multiplicity is even. Each nearest-neighbour
edge crosses exactly one such plane in its own direction. Summation
proves the bound and also shows that the total degree is even.
\end{proof}

\begin{proposition}\label{prop:shell}
The limits in \eqref{eq:pressure} exist coefficientwise and $b_n\in\Z$.
A closed finite-box formula is
\begin{equation}\label{eq:shell}
 U\equiv\sum_{\substack{a\in\N^d\\0\le M-|a|_1\le2d-1}}
 (-1)^{M-|a|_1}\binom{2d-1}{M-|a|_1}\,U_a .
\end{equation}
This requires $O_d((N+1)^{d-1})$ ordered boxes.
\end{proposition}
\begin{proof}
Act on the logarithm with $\sum_e z_e\partial_{z_e}$, then set
every $z_e=t$. This multiplies a monomial of degree $n$ by $n$.
Group the resulting terms by their smallest axis-parallel box,
translating its lower corner to zero while retaining all orientations.
Let $W_s$ be their sum for span $s$. By Lemma~\ref{lem:support} a
translated term has the same coefficient anywhere it fits. Hence
\begin{equation}\label{eq:inv}
 U_a=\sum_{s\le a}\prod_{i=1}^d(a_i-s_i+1)\,W_s,\qquad
 W_s\equiv0\quad\text{if }|s|_1>M .
\end{equation}
As $P_a(0)=1$, $U_a\in\Z[[t]]$. The diagonal in \eqref{eq:inv} is
one, so induction on $|a|_1$ gives integral $W_a$. Divide by
$\prod_i(a_i+1)$ and pass to the limit. At each degree only finitely
many spans occur and every placement factor divided by volume tends
to one. Thus $U\equiv\sum_{|s|_1\le M}W_s$ and integration with
zero constant term gives $\Phi_d$.

For a family $X_a$ write $\widehat X(\boldsymbol x)=\sum_a X_a x^a$.
Since $\sum_{k\ge0}(k+1)x^k=(1-x)^{-2}$, inversion yields
\[
 \widehat W=\prod_{i=1}^d(1-x_i)^2\widehat U_{\rm box},
 \qquad \widehat U_{\rm box}=\sum_a U_a x^a .
\]
The coefficient of $z^M$ in $\widehat W(z,\ldots,z)/(1-z)$ is
the required partial sum. Expanding $(1-z)^{2d-1}$ proves
\eqref{eq:shell}. Each layer of total span $h$ has
$\binom{h+d-1}{d-1}$ ordered vectors and there are at most $2d$ layers.
\end{proof}

For $d=3$ the weights in descending total span are
$1,-5,10,-10,5,-1$, as in Guttmann and Enting
\cite[Eqs.~(5a)--(5f)]{ge}, with vertex lengths shifted by one.
Permuting axes permits reuse of a box polynomial. Each ordered
vector in \eqref{eq:shell} still contributes its own weight.

\paragraph{Two distinct cutoffs.}
In dimension three write $s$ for the sum of the three vertex
lengths. Here $r=\lfloor N/2\rfloor+3-s$. The weights
$(-1)^r\binom5r$ per ordered box in Li et al.~\cite[Theorem A.3]{li}
use $r=N+2-s$, since a connected support of $N$ vertices spans at
most $N-1$ steps. Their sum over sorted side lengths includes
the number of distinct permutations. They use a plus exterior and a minus sign
for their logarithmic derivative. Section~\ref{sec:vertex} gives
the conversion. In both calculations, if $P=1+\sum_{i\ge1}p_it^i$
and $u_n=[t^n]tP'/P$, then $u_0=0$ and
\begin{equation}\label{eq:derivative}
 u_n=np_n-\sum_{i=1}^n p_i u_{n-i}
\end{equation}
by multiplication by $P$. The remaining difficulty is to obtain
the box counts and perform the division within the space limit.

\subsection{One marked bond}
\begin{corollary}\label{cor:edge}
For a marked bond $e$ let $Q_{G,e}=\sum_{\partial F=\varnothing,\,e\in F}t^{|F|}$.
If both endpoints are at graph distance greater than $N$ from the
boundary of a free box $G$, then $U\equiv dQ_{G,e}/P_G$.
\end{corollary}
\begin{proof}
Before specialization $z_e\partial_{z_e}\log P_G$ becomes
$Q_{G,e}/P_G$ upon setting all variables equal. By connectivity,
its terms through order $N$ fit within distance $N$ of $e$.
Their coefficients therefore stabilize in the interior. Summing
the derivatives gives $U_G=tP_G'/P_G$. For each fixed order the
boundary contributions per bond are uniformly bounded, since only
finitely many local graphs occur. Their fraction tends to zero.
There are asymptotically $d$ bonds per site and the interior values
agree by isotropy.
\end{proof}

\section{A canonical sparse cut}\label{sec:cut}
Let $D$ be a nontrivial rectangular subbox. Choose the first axis of
maximal vertex length $L$. Number its slices $1,\ldots,L$ locally
and use the candidate cuts
\begin{equation}\label{eq:I}
 I=\{\lceil L/3\rceil,\ldots,\lfloor 2L/3\rfloor\},\qquad
 B_j=\{\text{edges between slices }j\text{ and }j+1\}.
\end{equation}
Both children have length at most $2L/3$ along this axis.
For $L=3q,3q+1,3q+2$ the cardinalities of $I$ are respectively
$q+1,q,q+1$, so $|I|\ge L/4$ for $L\ge2$.
The $B_j$ are disjoint and each has size at most $L^{d-1}$.

\begin{lemma}\label{lem:canonical}
Each internal edge set $F$ of size at most $N$ determines one
$j(F)\in I$ with
\begin{equation}\label{eq:cap}
 |F\cap B_{j(F)}|\le\lfloor N/|I|\rfloor .
\end{equation}
For any proposed $j$ the predicate $j(F)=j$ is a conjunction of at
most $\lceil\log_2|I|\rceil$ sign tests on additive integer statistics.
\end{lemma}
\begin{proof}
Set $m_i=|F\cap B_i|$. Starting with $J=I$, bisect any nonsingleton
interval into consecutive halves $J_l,J_r$ with
$|J_l|=\lfloor |J|/2\rfloor$. Keep the half with smaller mean $m_i$,
choosing the left half on equality. The mean never increases since
the parent mean is a weighted average. Initially it is at most
$N/|I|$. This proves \eqref{eq:cap} at the unique singleton.
For a specified leaf $j$ follow the path to it and record at each step
\begin{equation}\label{eq:row}
 w_J(F)=|J_r|\sum_{i\in J_l}m_i-|J_l|\sum_{i\in J_r}m_i .
\end{equation}
The required sign is $w_J\le0$ on a left branch and $w_J>0$ on a
right branch. These are precisely the mean comparisons after clearing
positive denominators. The larger half has size at most
$\lceil |J|/2\rceil$, which gives the stated depth bound.
\end{proof}

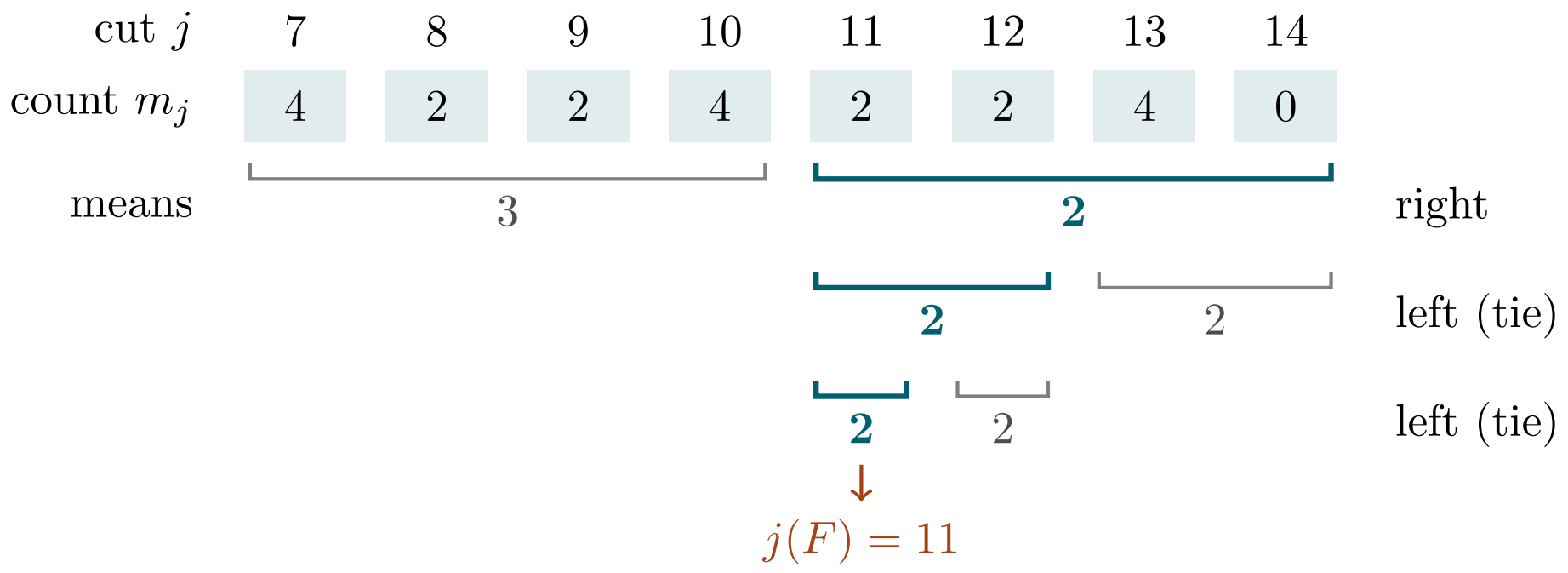
\begin{figure}[tb]
\centering
\begin{tikzpicture}[x=1.10cm,y=.87cm,font=\small]
\foreach \k/\v in {0/4,1/2,2/2,3/4,4/2,5/2,6/4,7/0}{
  \pgfmathtruncatemacro{\plane}{7+\k}
  \node at (\k,3.12) {$\plane$};
  \fill[sea!12] (\k-.36,2.13) rectangle (\k+.36,2.77);
  \node at (\k,2.45) {$\v$};
}
\node[anchor=east] at (-.6,3.12) {cut $j$};
\node[anchor=east] at (-.6,2.45) {count $m_j$};
\foreach \a/\b/\h/\v in {0/3/1.8/3,6/7/.83/2,5/5/-.14/2}{
 \draw[gray,thick] (\a-.32,\h+.14)--(\a-.32,\h)--(\b+.32,\h)--(\b+.32,\h+.14);
 \node[below,black!70] at ({(\a+\b)/2},\h){$\v$};
}
\foreach \a/\b/\h/\v in {4/7/1.8/2,4/5/.83/2,4/4/-.14/2}{
 \draw[sea,very thick] (\a-.32,\h+.14)--(\a-.32,\h)--(\b+.32,\h)--(\b+.32,\h+.14);
 \node[below,sea] at ({(\a+\b)/2},\h){$\mathbf{\v}$};
}
\node[anchor=east] at (-.6,1.55) {means};
\node[anchor=west] at (7.65,1.55) {right};
\node[anchor=west] at (7.65,.58) {left (tie)};
\node[anchor=west] at (7.65,-.39) {left (tie)};
\draw[rust,thick,->] (4,-.75)--(4,-1.08);
\node[below,rust] at (4,-1.08) {$j(F)=11$};
\end{tikzpicture}
\caption{Canonical selection for $L=21$ and eight candidate cuts.
The darker bracket marks the retained interval. The selected count is
two although cut 14 has count zero. Only the three comparisons on
the selected path must be certified.}\label{fig:cut}
\end{figure}

For the counts in Fig.~\ref{fig:cut}, the path to cut 11 has row
values $16,0,0$. Permitting equality on both branches would duplicate
the configuration. The empty configuration provides a more extreme
example, since every candidate would qualify. The strict right test
ensures the identity
\begin{equation}\label{eq:partition}
 \sum_{j\in I}\mathbf1_{\{|F\cap B_j|\le\lfloor N/|I|\rfloor\}}
             \mathbf1_{\{\text{all path tests for }j\text{ pass}\}}=1
 \qquad (|F|\le N).
\end{equation}
No division by a number of admissible cuts is needed.

\subsection{Two other rules for the same count}\label{sec:alternative}
Call the rule of Lemma~\ref{lem:canonical} \Mean. We use two
other rules to identify which properties of the construction are
responsible for the complexity bound. In all three, let $\Sel$
be the actual ordered set of candidates and $p=|\Sel|$.
The proposed crossing set always has to satisfy
$|A|\le\lfloor N/p\rfloor$. The budget is global even when
a call requests a smaller local degree.

\paragraph{Bisection using a fixed budget (\Budget).}
Use $\Sel=I$ and write $c(J)=\sum_{i\in J}m_i$.
Maintain $p\,c(J)\le N|J|$, which holds initially by disjointness.
With the halves of Lemma~\ref{lem:canonical}, go left exactly when
\begin{equation}\label{eq:budget}
 c(J_l)\le\left\lfloor N|J_l|/p\right\rfloor .
\end{equation}
If the test fails, integrality gives $p\,c(J_l)>N|J_l|$.
Subtracting from the invariant gives $p\,c(J_r)<N|J_r|$. Thus
the invariant holds for either choice. A singleton satisfies the
cap. Every path test uses one ordinary count on a union of
planes, with one fixed integer threshold. There are at most
$\lceil\log_2 p\rceil$ tests. With $p=2$, $N=4$ and counts
$(2,0)$, \Budget{} chooses the first plane and \Mean{} the
second. The latter selects independently of $N$ and attains
the stronger bound $m_{j(F)}\le c(I)/|I|$.

\paragraph{First light plane in a shorter list (\First).}
Use the first
\begin{equation}\label{eq:first}
 p=\min\{|I|,\lceil\sqrt N\rceil\}
\end{equation}
members of $I$ in coordinate order. At least one count is at most
$s=\lfloor N/p\rfloor$, since $p(s+1)>N$.
Choose the first such plane. For a proposed plane impose the cap
on its crossing set and require $m_i>s$ on every earlier member
of $\Sel$. The cap and these at most $p-1$ tests are jointly
necessary and sufficient. For example with $p=2,N=2$ and counts
$(2,0)$, the first leaf passes its empty list of earlier tests but
fails the cap. The two tests must be used together.
For either new rule \eqref{eq:partition} holds with $I$ replaced
by $\Sel$ and with its own path tests. Every child is still
balanced because $\Sel\subseteq I$.

\subsection{Sparse interfaces in earlier algorithms}\label{sec:compare}

\paragraph{Lattice walks and polygons.}
For length $n$, Zbarsky \cite[Sects.~2--3]{zb} obtains time
$\exp(O(\sqrt{n\log n}))$ in two dimensions and
$\exp(O_d(n^{1-1/d}\log n))$ in higher dimensions.
In the planar construction a residue class of columns modulo
$k$ is good when each column in it has at most $\lfloor n/k\rfloor$
crossings. Inclusion--exclusion accounts for the possible good
classes. In higher dimensions the sweep advances through prisms
of side at most $k$. The bound on the number of exposed bonds is
$2dn/k+dk^{d-1}$. The state includes a pairing of path ends.
The higher-dimensional estimate allows general matchings.
An even graph can have several components and vertices of degree
four or more. Pairing its incident edges could count it several
times. We require only vertex parity for the local constraint,
and connected support emerges upon taking the logarithm.
The resulting bounds do not give an improved algorithm for
self-avoiding walks.

\paragraph{Disjoint and overlapping witnesses.}
Nederlof \cite{ne} counts copies of a specified $k$-vertex pattern in a planar
host. The parameter factor is $2^{O(k/\log k)}$ in general
and $2^{\widetilde O(\sqrt k)}$ for families including connected
patterns of bounded degree, times a polynomial in the host size.
A monitor bounds the number of image vertices in a set.
The rule behind \First{} already appears in Nederlof's preprint
\cite[Definition~3.1, Lemma~3.11 and Eq.~(7)]{ne}. The count
on the chosen separator is at most a threshold, and each
earlier count must exceed it.
Here we count occupied bonds on disjoint planes. The \Budget{}
test uses an ordinary count on a union, and \Mean{} can use two
counts. Bisection needs only $O(\log p)$ new coordinates even
with all $p$ planes present. Signed weights are optional.

For bounded-ply unit disk graphs, Nederlof and Szil\'agyi
\cite[Sect.~4]{ns} use inclusion--exclusion over sparse lines,
combining strips via a matrix indexed by a line, a pattern
separation and a partial embedding. In our recursion each
configuration has one witness at each node. The labels record
additive comparisons, and each boundary parity is determined
by the ancestor choices. No list of pattern separations is needed.
In the space-saving algorithms of Lokshtanov and Nederlof
\cite{ln} and F\"urer and Yu \cite{fy}, algebraization allows table
entries to be regenerated. The grid analysis in \cite{fy} uses
the union of bags along a path. Our path cost depends on the
truncated occupation budget as well as the face size.

\paragraph{A one-scale comparison for the Ising count.}
To separate the role of scale from that of connectivity, we
give a variant for the box polynomial $P_D$ itself. This
comparison combines the periodic geometry of \cite{zb} with
\Budget{}. It is our adaptation. Consider a box with sides
$O_d(N)$ and choose $1\le k\le N+1$. Put a bond from $x$
to $x+e_i$ in $C_r$ when $x_i\equiv r\pmod k$, pooling the
directions. Apply \Budget{} to the $k$ disjoint classes. The
selected class has at most $N/k$ occupied bonds \emph{in total}.
Deleting the whole class leaves cells of side at most $k$.

For each proposed class enumerate its occupied subset $A$ up to
the cap. The logarithm of the number of subsets is
$O_d((N/k)\log(N+2))$, since the entire box has $O_d(N^d)$ bonds.
Prescribe source $\partial A$ restricted to each cell. In a cell,
scan vertices in lexicographic order. On reaching a vertex,
decide its bonds to later vertices, compare its resulting parity
with the prescribed one and then forget the vertex. Only a
partly processed slice and the following slice need parity bits,
at most $2k^{d-1}$. Keep the degree and the $O(\log(k+1))$
class-count labels in each table. Convolve the completed cell
tables, truncating at degree $N-|A|$. Add the degree and label
shifts of $A$ and test the chosen path. Every accepted assignment
then has even parity and the selected class, and the inverse
restriction to cells is unique.

There are polynomially many cells and at most
$\exp(O_d(\log^2(N+2)))$ degree and label vectors. Counts of
partial assignments have polynomial bit length. Even pairwise
table scans, including sequential tape accesses, therefore give
\[
 \log T_{\rm one}
 =O_d\!\left((N/k)\log(N+2)+k^{d-1}+\log^2(N+2)\right).
\]
The same estimate covers the shell and series division. Taking
$k=\lceil(N\lceil\log_2(N+2)\rceil)^{1/d}\rceil$ gives
$O_d((N\log(N+2))^{1-1/d})$ for this logarithm, allowing
exponential table space. The multiscale estimate below replaces
the global location cost by a summable sequence of local costs.
This comparison of upper bounds proves no lower bound for
periodic methods. See Appendix~\ref{sec:period} for tests
and Appendix~\ref{alg:grid} for pseudocode.

\paragraph{Why individual pattern counts do not suffice directly.}

Star-graph expansions \cite{star} exclude graphs with articulation
points. Exponentially many types remain even with this restriction. Indeed,
at a single joint each piece must be even there by handshaking,
so $P$ factors across the joint. The following example goes beyond
this factorization.

\begin{auxprop}[Nonzero logarithmic weights]\label{prop:ring}
For integers $k\ge3$ and $0\le j\le k$, set $n=10k+2j+4$.
At least $\tfrac12\binom{k}{j}$ nonisomorphic connected simple
graphs with $n$ edges and no articulation point occur as edge
subgraphs of $\Z^3$. For each such graph constructed below, the
coefficient of the product of its distinct edge variables in
$\log P$ is $-2^k$. The same value occurs at degree $n$ in the
univariate logarithm after restricting to terms supported on all
edges. For every sufficiently large even $n$ the number of types
with this property is $\exp(\Omega(n))$.
\end{auxprop}
\begin{proof}
Choose a binary word $(\epsilon_0,\ldots,\epsilon_{k-1})$ of weight
$j$. Place joints $v_i=(2i,0,0)$ for $0\le i\le k$.
For $i<k$ join $v_i$ to $v_{i+1}$ along the axis and also by
a detour to $y=(-1)^i(1+\epsilon_i)$, forward two steps there,
then straight back to the axis. Add two paths from $v_k$ to $v_0$,
each going one step off the axis to $z=1$ or $-1$, traversing
$2k$ steps there, then returning. Only the specified edges are
taken. Alternating the detours and separating the return paths
makes all path interiors disjoint. The
edge count is $\sum_i(2+4+2\epsilon_i)+2(2k+2)=n$.

Joints have degree four and all other vertices degree two.
Deleting an internal vertex leaves the parallel path intact.
Deleting a joint leaves the other joints in a chain. In either
case every remaining path fragment meets a surviving joint.
Suppress degree-two vertices, retaining the lengths on the
parallel edges. The unique pair of length $2k+2>6$ identifies
the closing link. On the remaining chain the lengths $4$ and $6$
recover the word up to reversal. This proves the count.

Write $X_i,Y_i$ for the two path monomials of link $i$,
$1\le i\le m=k+1$. Internal parities force each path to be
chosen as a whole, and joint parities make the number chosen
on every link have the same parity. Hence
\[
 P=\prod_i(1+X_iY_i)+\prod_i(X_i+Y_i).
\]
Factor out the first product and call the quotient of the second
by the first $R$. The logarithm of the first product has no term
meeting every link. Every term in $R$ has odd positive degree in
each pair. Thus only $-R^2/2$ in $\log(1+R)$ contributes to
$\prod_i X_iY_i$, giving $-2^{m-1}$. To project onto exact
support $E$, form
\begin{equation}\label{eq:supportweight}
 W_E(t)=\sum_{A\subseteq E}(-1)^{|E|-|A|}\log P_{(V,A)}(t).
\end{equation}
Each multivariate monomial on support $S$ has multiplier $\sum_{S\subseteq A\subseteq E}(-1)^{|E|-|A|}$,
which equals $\mathbf1_{S=E}$. Thus every surviving term has
degree at least $|E|$. At degree $|E|$ each edge must occur
once. Consequently $W_E(t)=-2^k t^n+O(t^{n+2})$ by bipartiteness.

For any sufficiently large even $n$, take $k$ nearest to
$(n-4)/11$ and $j=(n-4-10k)/2$. Then $j$ is integral and
$|2j-k|\le5$, so $0\le j\le k$. The binomial coefficient is
within a constant factor of the central one, by taking at most
three consecutive ratios $(k-i)/(i+1)$ near $k/2$. The latter
coefficient is at least $2^k/(k+1)$. Since $k=n/11+O(1)$ this
proves the exponential lower bound.
\end{proof}
The equality at order $n$ is for $W_E$. The unprojected
$[t^n]\log P_{(V,E)}$ also includes terms with proper support
and repeated edges. The family obstructs an approach that visits
every contributing abstract type individually. Formula~\eqref{eq:supportweight}
does not exclude cancellations among different supports or
multiplicities in the pressure.

\section{Counting with inherited comparisons}\label{sec:join}

A row assigns an integer weight to each edge of its defining box and zero
outside. For a list $R$ of rows let $R(F)$ denote the vector of sums
on $F$. Fix a global cutoff $N$ and optionally a required edge $e$.
For $S\subseteq V(D)$ define the table
\begin{equation}\label{eq:table}
 \Tr_{D,S,R}(n,u)=
 \#\{F\subseteq E(D):\ \partial F=S,\ |F|=n,\ R(F)=u\},
 \qquad 0\le n\le N ,
\end{equation}
with $e\in F$ required if a mark is specified and $e\in E(D)$.
The table is for one prescribed $S$. Inherited comparisons are
recorded as sums only. Their signs can change when the remaining
edges in the defining box are added.

\paragraph{Joining two boxes.}
Let $\Sel$ be the candidate list on the first longest axis and
$p=|\Sel|$. For $j\in\Sel$, take the rows $W$ and tests of the
chosen rule along the path to $j$. Write $\chi_j$ for the indicator
that these tests pass. Denote the children by $D_1,D_2$.
For a subset $A\subseteq B_j$ put
\[
 k=|A|,\qquad H=(W,R),\qquad z=H(A),\qquad
 S_i=(S\triangle\partial A)\cap V(D_i).
\]
Subscripts $W,R$ denote coordinate projections.
At a nonterminal call we have
\[
 \Tr_{D,S,R}(n,u)=
 \sum_{j\in\Sel}\sum_{A\in\mathcal A_j}
 \sum_{\substack{i+h=n-k\\i,h\ge0}}
 \sum_{\substack{x,y\\(x+y+z)_R=u}}
 \chi_j\bigl((x+y+z)_W\bigr)\,
 \Tr_{D_1,S_1,H}(i,x)\,\Tr_{D_2,S_2,H}(h,y).
\]
Here $\mathcal A_j$ consists of the sets $A\subseteq B_j$
with $k\le\min(n,\lfloor N/p\rfloor)$, subject to $e\in A$ if
a marked edge $e$ belongs to $B_j$. Child rows retain their defining
boxes and global interval endpoints, with weights restricted to
the child. An inherited comparison is tested only
when its defining box has been reassembled.

\paragraph{Two evaluation orders.}
\Count{} forms all entries through degree $N$ by computing the
two child tables for each $(j,A)$ and then combining their nonzero
entries. \Entry{} computes one value by scanning degree splits
and full label pairs, applying the displayed constraints before
recursion. It calls the left child first and skips the right call
if the left count vanishes. The first count can be discarded
after accumulating the product. Appendix~\ref{alg:join} gives both
orders of evaluation.

Put $b=N$ for the table and $b=n$ for a scalar query. Return zero
if $b\notin[0,N]$, if $|S|$ is odd or if $|S|>2b$. At $b=0$ or
a one-vertex box, the only possible contribution is one at
$(0,0)$, provided $S$ is empty and no internal mark is required.
Discard a split with $|S_1|+|S_2|>2(b-k)$. The empty vector has
one value.

For roots of longest side at most $M+1$, including the shell
boxes, generated weights have magnitude at most $M+1$. Full
ranges are $[-D_0,D_0]$ per coordinate with $D_0=N(M+1)$,
or $[0,N]$ for \First. On a larger marked box use $D_0=NL_{\rm root}$
for generated rows, where $L_{\rm root}$ is its longest side.
The cost proof assumes $L_{\rm root}=O_d(N)$ and generated rows
only. For example, in a $60\times60$ box at $N=4$, cut along the first axis. A unit square
straddling plane 24 gives first mean row $2\cdot11=22$ on the
left of the selected plane 30, exceeding the shell bound 12.
An external row $w$ may use $[-N\max|w|,N\max|w|]$.
Keep tests, indices and degrees exact when reducing counts modulo $q$.

\begin{proposition}\label{prop:correct}
For any of the three rules, \Count{} returns \eqref{eq:table}
and \Entry{} its specified entry, also modulo $q\ge2$.
\end{proposition}
\begin{proof}
The initial tests follow from handshaking and the endpoint count.
The empty set is the only possible configuration at a terminal
box or degree zero. Induct on volume. A legal configuration has
one cut by \eqref{eq:partition}, hence a unique $A$ and two
restrictions. Parities add modulo two, so their sources are $S_i$
and $|S_1|+|S_2|\le2(b-k)$. The mark is either checked in $A$ or
passed to its unique containing child. Every internal mark
eventually crosses a cut. Conversely, a child pair with the indicated
sources gives the correct parent source. Additivity gives
$H(F)=x+y+z$. Thus every pair of configurations in the same two
entries passes the tests together or fails together. The accepted
pairs contribute exactly the product of counts and cannot occur at
a second cut. This also justifies the modular short circuit.
\end{proof}

\paragraph{Table driver (\Series).}
For every ordered box of \eqref{eq:shell} take $p_i$ from
\Count{} with empty source and rows and no mark. Apply
\eqref{eq:derivative} and accumulate the weighted $u_n$ into $b_n$.
Return $(n,b_n,b_n/n,(b_n+d\mathbf1_{2\mid n})/n)$ with reduced
fractions, or just the residues of $b_n$ for modular output.
The table calculation will serve as a reference.

\subsection{A scalar driver}\label{sec:scalar}
Fix the output order $n$ and use it as the cutoff throughout
this evaluation, including all lower local degrees. Put
$C(k,h)=[t^h](P_D-1)^k$. As $P_D(0)=1$,
\begin{equation}\label{eq:single}
 [t^n]\,tP_D'/P_D
 =\sum_{j=1}^n j p_j \sum_{k=0}^{n-j}(-1)^k C(k,n-j).
\end{equation}
For a modulus $q$, \Pow{} computes $C(k,h)$ modulo $q$. It returns
$\mathbf1_{h=0}$ for $k=0$ and zero for $h<k$. At $k=1$ the
remaining queries are precisely the positive-degree entries of
$P_D$. For $k\ge2$ put $a=\lfloor k/2\rfloor$ and evaluate
\[
 C(k,h)=\sum_{i=0}^h C(a,i)\,C(k-a,h-i).
\]
The call $\Res(d,n,q)$ visits the ordered boxes of \eqref{eq:shell}
with $M=\lfloor n/2\rfloor$. For each $j$ in \eqref{eq:single}
it queries $p_j$ by \Entry{} before testing whether $jp_j$
vanishes modulo $q$. It accumulates the shell sum one term at
a time, reducing after each operation. Appendix~\ref{alg:scalar}
specifies these loops.

Odd degrees and degrees below four for a nonempty even set
can be omitted at an unmarked source-free root. A forest root
with empty source contributes zero to its logarithmic derivative.
Neither shortcut applies in general to a sourced child. Cutting a
unit square through two parallel edges leaves two one-edge forests,
each with two sources and local degree one.

\section{Simultaneous time and space bounds}\label{sec:cost}
Write $\alpha=1-1/d$, $\lambda=\log(N+2)$. For clarity we use
$N$ for the running cutoff in a graph evaluation. Assume
$N\ge2$ and begin with \Mean{} and \Budget{}.

\subsection{Entropy at a single cut}
\begin{lemma}\label{lem:entropy}
For a cut with $m=|B_j|$ let
$s=\min(m,\lfloor N/|I|\rfloor)$ and $B=\sum_{i=0}^s\binom mi$.
Writing $L_*=N^{1/d}$, one has
\begin{equation}\label{eq:entropy}
 \log B\le c_d\,g(L),\qquad
 g(L)=\begin{cases}
 L^{d-1}, & L\le L_*,\\
 (N/L)\bigl(1+\log(L^d/N)\bigr), & L>L_* .
 \end{cases}
\end{equation}
\end{lemma}
\begin{proof}
For $s=0$ the left side vanishes. The bound $B\le2^m$ suffices
when $L\le L_*$, since $m\le L^{d-1}$. If $N<L^d\le4N$, then
$m\le4N/L$ and the same bound suffices. For $L^d>4N$ and $s>0$
put $x=s/m\le1$. We have
$Bx^s\le(1+x)^m\le\e^s$, hence
$\log B\le s\log(\e m/s)$. Increase $m$ to $L^{d-1}$. The function
$u\log(\e L^{d-1}/u)$ has derivative $\log(L^{d-1}/u)\ge0$ for
$0<u\le L^{d-1}$. We may therefore replace $s$ by
$4N/L<L^{d-1}$, using \eqref{eq:I}. This gives the second line.
\end{proof}

\subsection{From a path to the full recursion tree}
\begin{lemma}\label{lem:tree}
Use \Mean{} or \Budget{} with the full candidate interval $I$ at
each split. For a root of longest length $O_d(N)$, the total
number of calls and attempted crossing sets in \Count{} is at
most $\exp(O_d(N^{1-1/d}+\log^2(N+2)))$.
\end{lemma}
\begin{proof}
Starting from a longest length $L_0$, a split reduces the selected
length to at most $2L_0/3$. Until all lengths are at most this
threshold, each split removes one length above it. Thus within $d$
steps the path ends or its maximum is at most the threshold.
The depth is $O_d(\log(N+2))$ and at most $2d+1$ nodes lie in any
scale interval $(x,2x]$, since $(2/3)^2<1/2$.

Put $A_*=N^{1-1/d}$. For $k\ge0$ and
$2^kL_*<L\le2^{k+1}L_*$,
\[
 g(L)\le A_*2^{-k}\bigl(1+d(k+1)\log 2\bigr).
\]
For $2^{-k-1}L_*<L\le2^{-k}L_*$ one has
$g(L)\le A_*2^{-k(d-1)}$. Convergence gives
$\sum_{v\text{ on path}}g(L_v)=O_d(A_*)$.

At every active call create two child slots per attempted $(j,A)$.
Fill any unused slot with a dummy leaf, including slots lost to
pruning. Its branching number is at most $2L\exp(c_d g(L))$.
The product of the branching numbers on any path is bounded by
$K_*=\exp(O_d(A_*+\log^2(N+2)))$, since the sum of $\log(2L)$
over a path is $O_d(\log^2(N+2))$. Send unit mass down the tree,
dividing it equally among the children at each node. Every leaf
receives at least $1/K_*$, and the total mass of leaves is one.
There are at most $K_*$ leaves. Each node lies on a path to a leaf,
so multiplying by one plus the depth bounds all nodes, including
the slots charged to attempted crossing sets. This proves the claim.
\end{proof}

\subsection{Paying for the labels}
Each ancestor introduces $O(\lambda)$ rows. Hence any list,
including $H$, has length $O_d(\lambda^2)$. There are at most
\begin{equation}\label{eq:T}
 T_*=(N+1)(2D_0+1)^{O_d(\lambda^2)}
       =\exp(O_d(\lambda^3))
\end{equation}
table slots for a prescribed source. Different sources occur
in different calls and are counted in the tree. For $m_0$ edges in
the root and $H_0=\max(1,m_0)$, each exact count is bounded by
$(N+1)H_0^N$, of bit length $O_d(N\lambda)$. Partial counts
are nonnegative and products have at most twice this bit length.
Also $p_j\le H_0^j$ and the absolute expansion of
\eqref{eq:single} has at most $2^{n-1}$ compositions with derivative
factor at most $n$. This bounds intermediate sums of
\eqref{eq:derivative} by $n2^{n-1}H_0^n$. The shell adds only
polynomially many terms with bounded weights.

For \Count{}, the two calls for a fixed crossing set precede the
entry loops. Scanning the whole destination table for every
update costs at most $T_*^3\poly_d(N)$ per attempted $(j,A)$,
whose multiplicity is covered by Lemma~\ref{lem:tree}. Keeping a parent and a
first child at each depth costs $T_*\poly_d(N)$ bits including
masks on these polynomial-size boxes. Tape scans add at most
another such time factor. This proves \eqref{eq:time} for
\Series{} with this larger storage bound.

For \Entry{}, let $M_{j,A}$ count all attempted degree splits
with label pairs, including failures. Set it to zero if the mark
or source test rejects $A$ before these loops. Give each active
node $2\sum_{j,A}\max(1,M_{j,A})$ child slots and fill unused
slots with dummy leaves. This charges early rejections as well as
skipped right calls. Each attempt uses at most polynomial local
work. Since $M_{j,A}\le T_*^2$, each level adds
$O_d(\lambda^3)$ to the log of the branching number. The total
is $O_d(N^\alpha+\lambda^4)$. In \Pow{}, splitting the exponent
gives depth $O(\lambda)$ and at most $2(N+1)$ children per node,
hence $\exp(O(\lambda^2))$ nodes. A leaf calls the graph routine,
which never calls \Pow{}. All shell and degree loops have polynomial
length. With a polynomially bounded modulus, a power frame stores
only indices, one operand and a running sum in $O_d(\lambda)$ bits.

\subsection{Crossing ranks and implicit odd vertices}\label{sec:rank}
Order the $m$ face bonds by the transverse coordinates of their
left endpoints. For each eligible $k$ count from zero to
$\binom mk-1$. The counter is a lexicographic rank, taking the
branch that includes a position before the branch that omits it.
At position $i$ (starting at zero), let $a$ be the residual
rank and $k$ the number still to select. If $k=0$ or $k=m-i$ the
remaining decisions are forced. Otherwise take position $i$
when $a<\binom{m-i-1}{k-1}$ and decrement $k$. On omission,
subtract this binomial coefficient from $a$. The membership query
stops at the requested position and leaves the stored rank intact
(Appendix~\ref{alg:scalar}).
The two branches in the nontrivial case have $\binom{m-i-1}{k-1}$ and
$\binom{m-i-1}{k}$ completions. This proves the membership
test by induction. Every block length is at most the initial
$\binom mk$. To form $\binom uv$, replace $v$ by $\min(v,u-v)$,
start with $B_0=1$, and successively set
$B_i=B_{i-1}(u-v+i)/i$ for $1\le i\le v$.
These are exact divisions and $B_i=\binom{u-v+i}{i}$ increases
weakly to the answer. The temporary product costs at most
$O_d(\lambda)$ extra bits. No binomial table is needed.

For a current box $D$ and $x\in D$, its source satisfies
\begin{equation}\label{eq:implicit}
 \mathbf1_{x\in S_D}=\bigoplus_{C\prec D}\mathbf1_{x\in\partial A_C},
\end{equation}
where $C$ ranges over strict ancestor cuts. Indeed the root source
is empty, $x$ lies in each ancestor, and the child source is the
restriction of $S\triangle\partial A$ to that child. Each ancestor
face is a matching, so there is at most one bond to test at $x$.
Thus \textsc{Source} evaluates the parity by scanning the
ancestor ranks.

In \Entry{} substitute the rank loop for the combination loop.
Temporarily append the current cut and scan vertices of both
children for source sizes and parities. Keep the cut during descent
and pop it afterwards. The shift $H(A)$ can be computed by a
face scan. On generated bond rows it is just $k$ times the
constant weight on that face. All these scans and tape movements
cost polynomial time and make no graph calls. By
Lemmas~\ref{lem:entropy} and \ref{lem:tree}, the rank cost is
\begin{equation}\label{eq:rankcost}
 \sum_{v\ {\rm on\ path}}\left(1+\log\binom{m_v}{k_v}\right)
  +O_d(\lambda^2)=O_d(N^\alpha).
\end{equation}
Use variable-length frames, one copy of each ancestor rank, one
reusable decoding area and $O_d(\lambda)$-bit offsets and lengths.
Other fields, including all row descriptors, values and partial
residues, cost $O_d(\lambda^3)$ per frame.

\paragraph{The shorter list.}\label{sec:firstcost}
At a shortened \First{} node, $k\le\sqrt N$ out of at most
$(M+1)^{d-1}$ positions gives log cost $O_d(\sqrt N\,\lambda)$.
Over a path this adds $O_d(\sqrt N\,\lambda^2)$ rank bits.
Unshortened levels still satisfy \eqref{eq:rankcost}.
At most $\lceil\sqrt N\rceil$ rows are added per split.
Full copies of all inherited fields now cost
$O_d(\sqrt N\,\lambda^2)$ bits per frame, also bounding
the log cost of the literal pair loop at that frame. Thus
\begin{equation}\label{eq:costfirst}
 \log T,\ S=O_d(N^\alpha+\sqrt N\,\lambda^3)
\end{equation}
for the scalar computation at polynomially bounded moduli. This suffices for $d\ge3$.

\subsection{An elementary height bound}\label{sec:linear}
For a formal series let $\|f\|_r=\sum_i|[t^i]f|r^i$.
We give a short proof independent of the zero-free theorem below.
For the closed-walk count see the proof of \cite[Lemma~3.2]{prs}.

\begin{coefest}
Let $J$ be a finite simple graph of maximum degree at most
$\Delta\ge2$, and put $r=1/(2\Delta)$. For every vertex $x$,
\begin{equation}\label{eq:delete}
 \left\|\frac{P_{J-x}}{P_J}\right\|_r\le2,\qquad
 \left\|\frac{tP'_J}{P_J}\right\|_r
 \le |V(J)|\,\frac{\Delta-1}{\Delta}.
\end{equation}
Consequently $|b_n|\le(4d)^n$ for the lattice in Theorem~\ref{main}.
\end{coefest}

\begin{proof}
A connected nonempty even edge set $\gamma$ with $k$ edges has
$3\le v=|V(\gamma)|\le k$ incident vertices. At most
$\Delta(\Delta-1)^{k-2}$ such sets contain a given $x$, by choosing
an Euler circuit from $x$ and encoding its first $k-1$ edges
(the last edge is forced). Separating the component at $x$ gives
\[
 P_J/P_{J-x}=1+\sum_{\gamma\ni x}t^kP_{J-V(\gamma)}/P_{J-x}.
\]
Induct from a single vertex. Deleting the other $v-1$ vertices
one at a time bounds the ratio in each term by $2^{v-1}$ in norm
by convolution. The sum has norm at most
$\sum_{k\ge3}\Delta(\Delta-1)^{k-2}r^k2^{k-1}
=(\Delta-1)/(2\Delta)<1/2$, so geometric inversion proves the
first bound. Assign $k/v$ to each vertex of a component to obtain
\[
 tP'_J/P_J=\sum_x\sum_{\gamma\ni x}(k/v)t^kP_{J-V(\gamma)}/P_J .
\]
Now $(k/v)2^v\le 2^k$ by monotonicity of $2^j/j$ for integer
$j\ge1$. The per-vertex bound is twice the previous sum.
Set $\Delta=2d$ and pass to the coefficientwise limit.
\end{proof}

\paragraph{A reference implementation.}
For $L_m=\operatorname{lcm}(1,\ldots,m)$ we have
\begin{equation}\label{eq:lcm}
 L_m\ge\max_i\binom mi\ge2^m/(m+1).
\end{equation}
Indeed the valuation of $\binom mi$ at a prime $p$ is the sum,
over powers $p^j\le m$, of
$\lfloor m/p^j\rfloor-\lfloor i/p^j\rfloor-\lfloor(m-i)/p^j\rfloor$.
Each summand is zero or one, so $\binom mi$ divides $L_m$.
For \Stream{}, start with $x=0,L=1$ and scan $q=2,3,\ldots$
until $L>2(4d)^n$. With $g=\gcd(q,L)$ skip $q$ if $g=q$.
Otherwise choose $0\le i<q/g$ with
$x+iL\equiv\Res(d,n,q)\pmod q$ and replace $(x,L)$ by
$(x+iL,Lq/g)$. Compatibility comes from the common integer $b_n$
and $L/g$ is invertible modulo $q/g$. Hence $0\le x<L$ at
each stage and centring the final representative recovers $b_n$.
By \eqref{eq:lcm}, $q=O_d(n+1)$ and the accumulated integer has
$O_d(n+1)$ bits. Emit the record and reuse this space. The next
construction removes this last linear storage cost.

\subsection{Bit arithmetic}\label{sec:bitops}
Uniform circuit results for division and iterated multiplication
are stronger than needed \cite{hab}. We give a direct construction.
A descriptor specifies an operand, its width and how to query
bit $i$ of weight $2^i$ (zero outside the width for magnitudes).

For a product $XY$ the column of index $h$ is
$\sum_{l=0}^h X_lY_{h-l}$. For a linear combination it is
$\sum_j c(j)X_{j,h}$, with the constant offset as initial carry.
To query bit $i$, process columns from $0$ to $i$, retaining
only the carry and the current column (Appendix~\ref{alg:bits}).

Use mathematical floor and nonnegative remainders. For column
sum $a_h$ before carry and output bit $d_h$, the recurrence
$a_h+c_h=d_h+2c_{h+1}$ gives
\[
 c_0+\sum_{h=0}^i2^h a_h
 =\sum_{h=0}^i2^h d_h+2^{i+1}c_{i+1}.
\]
Thus signed columns give two's complement at any sufficient width
and implement negation. Let $W\ge2$ bound widths, numbers of
operands, small multipliers and offsets in absolute value.
A product diagonal contains at most $W$ bits, and the absolute
signed carry is bounded by $1+|c_0|+\sum_j|c(j)|$ by induction.
A frame needs $O(\log W)$ bits. Shifts change indices, comparison
scans high bits first. A balanced product of at most $W$ factors
uses intervals of indices and recursively splits them in halves.
Repeated leaves give powers. All descriptions are regenerated from
indices, fixed parameters and operation codes. A constant number of
such stages has depth $O(\log W)$ with polynomial local cost and
fan-out. Depth-first evaluation per bit therefore uses
\begin{equation}\label{eq:bitcalls}
 O(\log^2 W)\ \text{extra bits and}\quad
 (W^{O(1)})^{O(\log W)}=\exp(O(\log^2 W))
 \ \text{operations and leaf calls}.
\end{equation}

\subsection{Signed recovery by small congruences}\label{sec:crtbit}
Let $n\ge1$, $\ell=\lceil\log_2(4d)\rceil$,
$w_n=n\ell+3$ and $m=4w_n$. For each prime $p\le m$, in
increasing order, form the largest power of $p$ not exceeding $m$.
Take the shortest prefix $q_1,\ldots,q_s$ for which
$\sum_i\lfloor\log_2 q_i\rfloor\ge w_n$. Store only $s$.
Trial division and repeated multiplication recover any requested
$q_i$ in polynomial time and $O_d(\lambda)$ bits. The full list
has product $L_m$ of \eqref{eq:lcm}. Since $\lfloor x\rfloor
\ge x/2$ for $x\ge1$ and $\log_2(m+1)\le m/2$ for $m\ge24$,
the sum over the full list is at least
$(m-\log_2(m+1))/2\ge w_n$.

Write $M'=\prod_iq_i$, $M'_i=\prod_{a\ne i}q_a$ and define
\[
 c_i=\bigl((b_n\bmod q_i)(M'_i)^{-1}\bigr)\bmod q_i,
 \qquad A=\sum_{i=1}^s c_i M'_i .
\]
Each $c_i$ is in $[0,q_i)$ and $A\equiv b_n\pmod{M'}$ by
pairwise coprimality. Compute $M'_i\bmod q_i$ by a scan, reducing
after every multiplication. Its inverse can be found by trial.
The index $i$ and a constant number of small residues suffice
outside the call to \Res.

We have $M'\ge 2^{w_n}\ge8(4d)^n$ and $0\le A<sM'$.
There is an integer $J$ with $A/M'=J+b_n/M'$ and
$|b_n/M'|\le1/8$ by \eqref{eq:delete}. Put
$L=\lceil\log_2(8s)\rceil$. Then
\begin{equation}\label{eq:roundcrt}
 J=\left\lfloor\frac12+
     2^{-L}\sum_{i=1}^s\left\lfloor 2^L c_i/q_i\right\rfloor
       \right\rfloor .
\end{equation}
Indeed $\sum c_i/q_i=A/M'$ and rounding down changes this sum
by less than $s2^{-L}\le1/8$. The argument of the outer floor
lies strictly between $J$ and $J+1$. The unscaled sum needs
$O(\log(s+1))$ bits. This avoids comparing full Chinese remainder
representatives.

To evaluate \textsc{SignedBit}$(\delta,h)$, apply the column
rule to $A-JM'+\delta$ with initial carry $\delta$.
Regenerate each $c_i$ by the scan above and request product bits
of $M'$ and $M'_i$ from balanced multiplication trees
(Appendix~\ref{alg:bits}).
This gives bit $h$ of $A-JM'+\delta=b_n+\delta$. The width $w_n$
includes a sign bit for $\delta=0$ and $\delta=d\mathbf1_{2\mid n}$
since $(4d)^n+d<2^{w_n-1}$. For a negative word read its magnitude
by column negation modulo $2^{w_n}$. The operands may be longer,
but their low columns determine the low columns of the difference
exactly.

\subsection{Writing the records}\label{sec:records}
For each $n$ the driver \Bits{} computes $J$ once. The integer
field uses $(\delta,m)=(0,1)$ and the two rational fields use
$(0,n)$ and $(d\mathbf1_{2\mid n},n)$ in that order. The field
type is fixed by position even when $n=1$. Read the sign bit and put $X=|b_n+\delta|$. A first scan
from the most significant bit down computes $X\bmod m$ by
replacing $r$ by $(2r+X_i)\bmod m$, starting at zero. Put
$g=\gcd(m,X\bmod m)$. On a second scan divide by $g$, emitting
the quotient digits and keeping only the running remainder.
Since that remainder is less than $g$, each new digit is zero
or one. Suppress initial zeros and write a single zero if needed.
Write the sign before the magnitude and the reduced denominator
$m/g$ after it for a rational field. In particular a zero
fraction has $g=n$. The scans in Appendix~\ref{alg:output} require
no read operation on the output tape.

\begin{proof}[Proof of Theorem~\ref{main}]
Use \Mean{} or \Budget{} in \Entry{} and compute the source by
\eqref{eq:implicit}. The join, \eqref{eq:shell} and \eqref{eq:single}
give the required residue. Equations~\eqref{eq:roundcrt} and
\eqref{eq:phys} then give the signed numerators. The two scans
above reduce and write each field.

\smallskip\noindent\emph{Peak working space.}
Fix an output order $n$ and put
$\lambda_n=\log(n+2)$. The following estimates include suspended
calls. They are totals over the active path, in working bits.
\begin{center}\small
\begin{tabular}{@{}ll@{}}
\toprule
Live data for one output order & Upper bound\\
\midrule
Variable-length crossing ranks, one per cut, by \eqref{eq:rankcost} &
$O_d(n^\alpha)$\\
Shared rank decoder and binomial arithmetic & $O_d(n^\alpha)$\\
Cut descriptors, row lists, targets and partial sums & $O_d(\lambda_n^4)$\\
Shell indices, small residues and the \Pow{} stack & $O_d(\lambda_n^2)$\\
Product and column queries, signs, divisors and remainders &
$O_d(\lambda_n^2)$\\
\bottomrule
\end{tabular}
\end{center}
A decoder finishes before the next membership test or descent.
A cut frame has $O_d(\lambda_n^2)$ rows of $O_d(\lambda_n)$
bits each, and there are $O_d(\lambda_n)$ frames. A power
frame needs only $O_d(\lambda_n)$ bits. The product widths are
polynomial in $n$, for example $O(m\log(m+1))$ in the prime scan.
Equation~\eqref{eq:bitcalls} thus bounds the suspended bit queries.
A column requests one weight at a time. Each weight calls \Res{}
for one modulus. This routine scans the shells and calls \Entry{}
directly or at a leaf of \Pow{}. The graph recursion makes no
digit queries. Consequently only one graph stack can be live.
The machine retains neither a residue array nor a table of
graph answers. It regenerates each requested output digit. Adding the displayed bounds
and the $O(\log(N+2))$ bits of the prefix loop gives \eqref{eq:space}.

\smallskip\noindent\emph{Bit time.}
The branching estimate for \Entry{} includes rejected
guesses. Multiplying its cost by the \Pow{} tree size
and the number of leaf requests in \eqref{eq:bitcalls} gives
\[
 \exp\!\left(O_d(n^\alpha+\lambda_n^4)\right)
 \exp\!\left(O_d(\lambda_n^2)\right)\poly_d(n)
\]
per order, including repeated scans and tape movements. Since
$\lambda_n^4=O_d(n^\alpha)$, summing over $n\le N$ gives
\eqref{eq:time} for this same execution. For $d\ge3$ the extra
term $\sqrt n\,\lambda_n^3$ for \First{} in \eqref{eq:costfirst}
is also $O_d(n^\alpha)$. To emit residues at an external modulus
$q$, scan the regenerated magnitude modulo $q$ and apply the sign.
Only this scan needs $O(\log q)$ additional bits and time
polynomial in $N,\log q$ per digit.
\end{proof}

\subsection{A mixed difference for the normalized partition function}\label{sec:site}
\begin{proof}[Proof of Corollary~\ref{cor:site}]
We use the mixed difference of Li et al.~\cite[Lemma~C.1]{liDA}
at a finite order in dimension $d$. Fix $n\ge1$ and put
$M=\lfloor n/2\rfloor$, $L=\max(1,M-1)$.
Every support contributing to a box logarithm through order $n$
has total span at most $M$ by Lemma~\ref{lem:support}.
Each contributing product in the logarithm contains a nonempty
even edge set of the underlying simple graph. Such a set contains
a cycle, which cannot lie on a line. Thus at least two spans are
positive even when edges repeat in the product, and $s_i\le L$
for every $i$.

For $\epsilon\in\{0,1\}^d$ set
$a(\epsilon)_i=L-1+\epsilon_i$, so the \emph{vertex} lengths
are $L+\epsilon_i$. In \eqref{eq:inv} a support of span $s$ has
$(L+\epsilon_i-s_i)_+$ choices on axis $i$, where $x_+=\max(x,0)$.
Its alternating weight is
\[
 \prod_{i=1}^d\big[(L+1-s_i)_+-(L-s_i)_+\big]=1 ,
\]
including when $s_i=L$. Thus the same alternating sum of the
$U_{a(\epsilon)}$ equals $U$ through order $n$. Over $\Q$ invert
$t\partial_t$ on the zero-constant terms and exponentiate. This gives
\begin{equation}\label{eq:siteproduct}
 \mathcal Z_d(t)\equiv
 \prod_{\epsilon\in\{0,1\}^d}
 P_{a(\epsilon)}(t)^{\,(-1)^{d-|\epsilon|_1}}
 \pmod{t^{n+1}} .
\end{equation}
Every factor, including each reciprocal, is an integer series
since $P_a(0)=1$. This proves integrality for all $n$.
The bound on the sides is sharp over the integers. With positive
base lengths $\ell_i$, let $b=\min_i\ell_i$ and let $k$ count the
axes attaining $b$. Appendix~\ref{app:sitecheck} shows that
subtracting the corresponding product from $\mathcal Z_d$ gives
first term $k(d-1)t^{2b+4}$. Thus the full prefix through $n$
is correct exactly when $b\ge L$.
From $g_0=1$, $t\mathcal Z_d'=U\mathcal Z_d$ and \eqref{eq:delete},
induction gives $|g_n|\le n^{-1}\sum_{j=1}^n(4d)^j(4d)^{n-j}=(4d)^n$.

For a residue modulo $q\ge2$, split the product in halves and
convolve the two sides at the requested degree $h\le n$, one
summand at a time. A leaf index supplies $\epsilon$ by its $d$ bits.
Use \Entry{} for $P_a$ with empty source and rows and no mark.
For a reciprocal use
\[
 [t^h]P_a^{-1}=\sum_{k=0}^h(-1)^k[t^h](P_a-1)^k
\]
with \Pow{} from Sect.~\ref{sec:scalar}. These operations require
no division modulo $q$. At these roots $P_a\in1+t^4\Z[[t^2]]$, a property preserved
under inversion and multiplication. We may skip odd orders and
order two in the product tree.

The product tree has depth $d$ and at most $[2(n+1)]^d$
leaf calls, each using at most $n+1$ calls to \Pow{} or one to
\Entry{}. All use cutoff $n$ and \Mean{} or \Budget{}. The
longest vertex side is $L+1=O(n+1)$, so the graph bounds of
Sect.~\ref{sec:cost} apply. For the small moduli of
Sect.~\ref{sec:crtbit} the product tree adds $O_d(\log(n+2))$
working bits. Only one graph stack is active. Use \Site{}
of Appendix~\ref{alg:site} in place of \Res{} with the same
width $w_n$ and offset zero. After $(0,1)$, write the signed
integers in order. The height bound justifies the same rounding
and sign tests. Summing time and maximizing space over the orders
gives \eqref{eq:time} and \eqref{eq:space} simultaneously.
\end{proof}

\section{Tight bounds for specified implementations}\label{sec:lower}
All lower bounds in this section and in Appendices~\ref{app:complete}
and~\ref{app:pruned} refer to the stated enumeration, caching and
storage conventions. They give no lower bound for an arbitrary
algorithm computing $b_n$. The witnesses need not survive shell
subtraction. Put $\alpha=1-1/d$.

\begin{proposition}\label{prop:lower}
For fixed $d\ge2$ and all sufficiently large $N$, \Series{}
with exact \Count{} and \Mean{} visits
$\exp(\Omega_d(N^\alpha))$ feasible crossing sets at a single
cut. Its time is $\exp(\Theta_d(N^\alpha))$.
\end{proposition}
\begin{proof}
Take $l=\lfloor(N/3)^{1/d}\rfloor$ and an outer shell box with
sides $M+1-(d-1)(l-1),l,\ldots,l$. While the unique long side
$h$ exceeds $3l$, take the first candidate, with empty crossing,
and go left. This replaces $h$ by $\lceil h/3\rceil>l$ and
ends at $l<H\le3l$. Every internal edge of the terminal box
avoids all ancestor candidate faces, since the first candidate
at each step lies just beyond the left child's last internal
plane. Thus all terminal even sets give this descent with zero
ancestor loads, empty sources and empty right siblings.

Pair consecutive positions along one transverse direction at every
choice of the others. For each of the
$Q=\lfloor l/2\rfloor l^{d-2}$ disjoint pairs, take both
longitudinal paths from the first to the last slice and connect
their ends. The $Q$ rectangles are disjoint and together use
$2HQ\le3l^d\le N$ bonds. For every subfamily all terminal
candidate loads tie. The first cut identifies the subfamily, and
each side of each circuit supplies the required child sources.
Hence $2^Q$ feasible sets are visited, with $Q=\Theta_d(N^\alpha)$.
Section~\ref{sec:cost} supplies the upper bound.
\end{proof}

\begin{corollary}[Full memoization]\label{cor:cache}
For exact \Count{} as above, storing a separate table for each
distinct requested key $(D,S,R)$ until its root returns takes
$\exp(\Theta_d(N^\alpha))$ peak bits over the shell, even with
permutation reuse of whole roots.
\end{corollary}
\begin{proof}
At the terminal cut, every left endpoint identifies its crossing
edge by the matching property. The empty parent source therefore
gives $2^Q$ distinct left sources with nonempty answers, at fixed
box and rows. All records coexist after the last call, including
any hits. The long direction stays unique under axis permutation.
Expanding hits gives the uncached tree of Lemma~\ref{lem:tree}.
Each key has polynomial length and each table uses
$T_*\poly_d(N)$ bits by \eqref{eq:T}. Multiplying proves the upper
bound. Even linear cache search at most squares the time bound.
\end{proof}

\subsection{Scalar calls and the order of evaluation}\label{sec:2dlower}
For the next results the prefix driver runs \Res{} separately at
each order with that order as cutoff. It evaluates $p_j$ before
testing $jp_j\bmod q$. It visits crossing sets individually
without a graph cache, evaluating the left child for each admitted
pair and the right only after a nonzero left value. Use ordered
shell boxes. It may skip source-free forest roots, odd source-free
root degrees and terms of zero shell weight modulo $q$.
For time lower bounds take $n=2\lfloor N/2\rfloor$. Both \Stream{}
and \Bits{} make at least one residue query for this order
(in \Bits{}, to form $J$). The outer shell has weight one.

\begin{auxprop}[Literal planar \First]\label{prop:first}
At each sufficiently large even cutoff $n$, some outer shell box
has $\exp(\Omega(\sqrt n\log n))$ feasible first-plane crossing
sets realized at exactly $n$ bonds. For the driver above with
\First{} in two dimensions, full label enumeration in \Entry{}
and no prior child tests, $\log T=\Theta(\sqrt N\log^3 N)$.
\end{auxprop}
As proved in Appendix~\ref{app:complete}, the lower bound for the literal complete loop
uses impossible right labels that are checked only after a left
call. The first assertion has witnesses made of
vertex-disjoint rectangles.

\begin{auxprop}[Uncached enumeration with resident binary ranks]\label{prop:fixedrank}
For the uncached \Bits{} driver of Sect.~\ref{sec:2dlower} with
resident binary ranks, with or without the rowwise interval tests of Appendix~\ref{app:pruned}, the same execution satisfies
\begin{equation}\label{eq:tightrank}
 \log T_d(N)=\Theta_d(N^\alpha),\qquad S_d(N)=\Theta_d(N^\alpha)
 \quad\text{bits}
\end{equation}
for \Mean{} and \Budget{} when $d\ge2$, and \First{} when $d\ge3$.
\end{auxprop}
\begin{proof}
The scalar analysis of Sect.~\ref{sec:cost}, in particular
\eqref{eq:rankcost} for \Mean{} and \Budget{} and \eqref{eq:costfirst}
for \First{} when $d\ge3$, gives the upper bounds. Rowwise
projection only shrinks the label loops. Computing their endpoints
and testing both children takes polynomial work per attempted
split and a constant number of extra fields per row.
In Proposition~\ref{prop:lower} with cutoff $n$, select exactly
$r=\lfloor Q/2\rfloor$ rectangles. Every subfamily now has the
same even degree $j_*=2Hr\le n$ and terminal load $k=2r$.
For large $n$, $j_*\ge4$. The root loop requests $p_{j_*}$
irrespective of its residue. At each ancestor, zero loads select
the first candidate for all rules. A true configuration supplies
left degree $j_*$, right degree zero, and zero labels, so the
stipulated left calls occur before any short circuit.

At the terminal box all means tie. For $p$ candidates,
$pk\le Hk\le n$, so \First{} accepts the first plane and each
left interval of size $b$ passes $bk\le\lfloor nb/p\rfloor$
in \Budget{}. Thus the same scalar request visits at least
$\binom Qr\ge 2^Q/(Q+1)$ feasible sets at fixed $k$.
The largest of their distinct nonnegative ranks is at least
$\binom Qr-1$, requiring $\Omega_d(n^\alpha)$ resident bits.
This conclusion uses the explicit counter.
\end{proof}

\subsection{The planar cost of \First}\label{sec:interval}
For $d=2$ set $p_0=\lceil\sqrt n\rceil$ at the current cutoff $n$.
The \emph{rowwise} tests project each row separately onto the
two child intervals, with the crossing shift included. They also
check necessary conditions on each child's source and degree as specified in
Appendix~\ref{app:pruned}. The optional \emph{joint} test requires
$\sum_t x_t\le i$ and $\sum_t y_t\le h$ for the two proposed
label vectors at child degrees $i,h$. Both tests are completed
before the first recursive call at every split.

A \emph{full} stack copies every inherited row into each frame.
A \emph{restricted} stack discards a row with empty support in
a child after checking its target is zero. Each slot uses
$\Theta(\log(n+2))$ bits. A descent is accepted if it passes
the enabled tests, even if its recursive call later returns zero.

\begin{auxprop}[Pruned two-dimensional \First]\label{prop:range}
Use the driver of Sect.~\ref{sec:2dlower} with \First{}, rowwise
tests and unmarked roots with empty sources and row lists.
Either setting of the joint test gives correct root answers.
With the joint test, fewer than $p_0$ rows are introduced in
total on any path of accepted descents. For \Stream{} and
\Bits{} with either stack and either setting,
\begin{equation}\label{eq:rangefirst}
 \log T_{\rm pruned}(N)=\Theta(\sqrt N\log^2 N).
\end{equation}
For \Bits{} with resident binary ranks and the stated slot widths,
\begin{equation}\label{eq:rangestacks}
 S_{\rm pruned}(N)=
 \begin{cases}
 \Theta(\sqrt N\log^3 N),&\text{full copies, rowwise tests only},\\
 \Theta(\sqrt N\log^2 N),&\text{restricted copies or joint test}.
 \end{cases}
\end{equation}
\end{auxprop}

Appendix~\ref{app:pruned} proves correctness on genuine
configurations and bounds the space on all accepted paths.
These are different assertions. A selected cut can coincide
with an inherited plane even when no new row can coincide
with it. This is why the crossing shift enters the space proof.

\paragraph{A planar comparison.}
In our normalization, Onsager's integral as given by Viswanathan
\cite[Eqs.~(4)--(5)]{ons} yields
\[
 \Phi_2(t)=\log(1+t^2)-\frac14\sum_{r\ge1}\frac{\binom{2r}r^2}{r}
 \left(\frac{t(1-t^2)}{(1+t^2)^2}\right)^{2r}.
\]
Indeed the odd cosine moments vanish and the normalized even
moments are $\binom{2r}r/4^r$. Expanding the remaining binomials
to order $N$ uses polynomially many rational operations on numbers
of polynomial bit length (the product of all term denominators
already has polynomial bit length). This illustrates the scope of
the implementation bounds.

\section{Certified evaluation at high temperature}\label{sec:tail}
For numerical evaluation we use Suzuki's one-site identity \cite{suzuki}.
Perk \cite[Lemma~3 and Eq.~(17)]{perk} uses its averaged form to obtain
the cubic radius $\tan(\pi/24)$. We recurse on the number of neighbours
and derive a tail bound by deleting a bond. The zero-free theorem of
Galanis, Goldberg and Herrera-Poyatos (GGHP) \cite{gghp} gives a larger
disk. The two arguments control different norms.

For $d\ge2$ define
\begin{equation}\label{eq:radius}
 \rho_d=\tan\!\frac{\pi}{8d},\quad
 r_j(\rho)=\tan(j\arctan\rho),\quad
 C_d(\rho)=\frac{d\rho\,r_{2d-1}(\rho)}{1-\rho\,r_{2d-1}(\rho)}
 \quad(0<\rho\le\rho_d).
\end{equation}
Here $r_{2d}\le1$ and $r_{2d-1}<1$. In particular
$C_d(\rho)<d\rho/(1-\rho)$. Also $\rho_d>1/(4d)$ by
$\tan x\ge x$ for $0\le x<\pi/2$ and $\pi>2$.

\begin{lemma}\label{lem:mom}
For a finite simple graph of maximum degree at most $2d$ write
$G_S(t)=\langle\prod_{x\in S}\sigma_x\rangle$ with the edge factors
$1+t\sigma_x\sigma_y$. More precisely, $G_S$ is a formal quotient
of two uniform spin averages, with insertion $\prod_{x\in S}\sigma_x$
in the numerator and common product of edge factors in both averages.
The denominator has constant term one. For a scalar series put
$\|f\|_\rho=\sum_{n\ge0}|[t^n]f|\rho^n$. Then
$\|G_S\|_\rho\le1$ for $0<\rho\le\rho_d$. For any $x\in S$,
$\|G_S\|_\rho\le r_{\deg(x)}(\rho)$.
\end{lemma}
\begin{proof}
Use the basis $\sigma_A=\prod_{y\in A}\sigma_y$ in the spin algebra
with $\sigma_y^2=1$. Extend the series norm by summing over $A$.

This norm is submultiplicative since
$\sigma_A\sigma_B=\sigma_{A\triangle B}$. The conditional
mean at a vertex $x$ with $j$ neighbours is the ratio $H_j$ of
the odd to even parts in $\sigma_x$ of the incident product, with
the factor $\sigma_x$ removed from the odd part. Adding neighbour
$y$ gives $H_0=0$ and
\[
 H_{j+1}=\frac{H_j+t\sigma_y}{1+t\sigma_yH_j},\qquad
 \|H_{j+1}\|_\rho\le\frac{r_j+\rho}{1-\rho r_j}=r_{j+1}.
\]
Here induction, geometric inversion ($\rho r_j<1$) and tangent
addition apply for $j<2d$. For each $S\ne\varnothing$ choose
$x\in S$. Writing $H_{\deg x}=\sum_A h_{x,A}\sigma_A$ and
summing over $\sigma_x$ gives
$G_S=\sum_A h_{x,A}G_{(S\setminus\{x\})\triangle A}$.
Iterate simultaneously from zero on nonempty sets with
$G_\varnothing=1$ fixed. The maximum norm stays at most one.
Each $h_{x,A}$ has zero constant term, so agreement with the
exact solution gains one order per iteration. Every finite
truncation thus has norm at most one, also at the endpoint.
Take the supremum over truncations and reapply the identity
with any $x\in S$ for the last bound.
\end{proof}

\begin{theorem}\label{thm:tail}
For $0<\rho\le\rho_d$ the reduced pressure satisfies
$\sum_{n\ge1}|b_n|\rho^n\le C_d(\rho)$. It is analytic for
$|t|<\rho_d$ and agrees there with the thermodynamic limit of the
normalized logarithms continued from zero. Define
\[
 m_N=2(\lfloor N/2\rfloor+1),\qquad
 D_N(\rho)=C_d(\rho)-\sum_{n=1}^N|b_n|\rho^n .
\]
For $|t|\le\rho\le\rho_d$ and $\rho>0$,
\begin{equation}\label{eq:err}
 \left|\Phi_d(t)-\sum_{n=1}^N\frac{b_n}{n}t^n\right|
 \le \frac{D_N(\rho)}{m_N}\left(\frac{|t|}{\rho}\right)^{m_N}.
\end{equation}
The same error bound holds for $\psi_d$ when both elementary terms in
\eqref{eq:phys} are kept exact.
\end{theorem}

\begin{proof}
For $e=xy$ let $g=G_{\{x,y\}}$ in the graph without $e$.
Reinserting the factor gives $P_G=P_{G-e}(1+tg)$ and
$Q_{G,e}=P_{G-e}tg$. The endpoint degree after deletion gives
$\|g\|_\rho\le r_{2d-1}$. Geometric inversion and summation
of $Q_{G,e}/P_G$ over at most $d|V|$ bonds prove the bound
for $tP'_G/(|V|P_G)$. Pass to the limit in each finite absolute
sum and increase its length. The formal logarithms converge
absolutely on the closed disk. Exponentiating gives $P_G$ in
the interior by analytic continuation from zero and on the
boundary by continuity. The normalized logarithms have uniform
tails at most $C_d(\rho_d)/(N+1)$, so converge there by
Proposition~\ref{prop:shell}. For real $t$ they give the ordinary
logarithm since every spin factor is positive. The omitted powers
are even and at least $m_N$. Factoring out
$(|t|/\rho)^{m_N}/m_N$ and deducting the used absolute sum
proves \eqref{eq:err}.
\end{proof}

\subsection{A larger disk from the GGHP theorem}
\begin{corollary}[Zero-free disk and an even tail]\label{cor:gghp}
Set
\begin{equation}\label{eq:R}
 R_d=\tan\!\frac{\pi}{4(2d-1)}>\rho_d .
\end{equation}
For every finite free box, $P_G$ is nonzero on $|t|\le R_d$.
The normalized logarithms continued from zero converge locally
uniformly on $|t|<R_d$ to $\Phi_d(t)$, and $|b_n|\le d R_d^{-n}$.
For $|t|<r\le R_d$ and $\eta=|t|/r$,
\begin{equation}\label{eq:ggtail}
 \left|\Phi_d(t)-\sum_{n=1}^N\frac{b_n}{n}t^n\right|
 \le \frac{d\,\eta^{m_N}}{m_N(1-\eta^2)} .
\end{equation}
The same tail applies to $\psi_d$ with its elementary terms retained.
\end{corollary}
\begin{proof}

GGHP \cite[Theorem~1]{gghp} give nonvanishing of
$Z_{\rm mono}(G;B)=\sum_\sigma B^{\#\{\text{equal-spin bonds}\}}$
for maximum degree $\Delta\ge3$ when
$|B-1|\le\tan(\pi/(4(\Delta-1)))|B+1|$.
For $\Delta=2d$, $B=(1+t)/(1-t)$,
\[
 Z_{\rm mono}(G;B)=2^{|V|}(1-t)^{-|E|}P_G(t),\qquad
 (B-1)/(B+1)=t .
\]
Thus all roots $\zeta$ have modulus greater than $R_d$.
By factoring $P_G$ with constant term one,
$[t^n]tP_G'/P_G=-\sum_\zeta\zeta^{-n}$ including multiplicities.
There are at most $d|V|$ roots, giving the claimed coefficient
bound by Proposition~\ref{prop:shell} and a summable majorant
on compact subdisks. Summing the even tail with $1/n\le 1/m_N$
gives \eqref{eq:ggtail}.
\end{proof}

For $d=3$, $\rho_3=\tan(\pi/24)\simeq0.1316525$ and
$R_3=\tan(\pi/20)\simeq0.1583844$. On their common domain one may
take the smaller of \eqref{eq:err} and \eqref{eq:ggtail}.
A bound on each coefficient at $R_d$ need not bound their weighted
absolute sum there. In particular \eqref{eq:ggtail} makes no claim
at $|t|=R_d$. Patel, Regts and Stam
\cite[Theorem~1.1]{prs} give another zero-free radius in $t$,
asymptotic to $1/(\Delta-1)$ as $\Delta\to\infty$.

\paragraph{The real critical point.}
For the simple cubic ferromagnet, Qiu \cite[Theorem~1.1]{qiu}
bounds $r=e^{2K_c}$ using high-temperature paths and an infrared
bound. Applying $(r-1)/(r+1)$ to the rational endpoints gives
$0.21310355<\tanh K_c<0.22545042$.
The real transition thus lies beyond $R_3$. Its location alone
does not control complex zeros. The exact coefficient algorithm
uses neither of these temperature bounds.

\subsection{Precision dependence at a fixed coupling}
\begin{corollary}\label{cor:bits}
Fix $d\ge2$ and a real rational $t$ with $|t|<R_d$. On binary
input $b\ge1$ a machine as in Theorem~\ref{main} can write a dyadic
approximation $V/2^P$ to $\psi_d(t)$ of absolute error at most $2^{-b}$
as two binary integers $V,P$ in
$\exp(O_{d,t}(b^{1-1/d}))\poly_{d,t}(b)$ bit operations and
$O_{d,t}(b^{1-1/d})$ working bits simultaneously.
\end{corollary}

\paragraph{A quotient by bit queries.}
We need a floor for signed rational terms. For $A\ge0,D>0$,
let $w$ be the bit length of $D$, $h$ a bit bound for $A$
plus two and $R=2^w$. With $E=R-D$,
\[
 G=\sum_{i=0}^{h-1}E^i R^{h-1-i},\qquad
 \frac{AG}{R^h}=\frac AD(1-(E/R)^h).
\]
Since $E/R\le1/2$, rounding this last expression down misses
$\lfloor A/D\rfloor$ by at most one. In \textsc{FloorTerm}
set $f=(AG)\mathbin{\mathrm{div}}R^h$ by a shift and
$q=f+\mathbf1_{(f+1)D\le A}$. Return $q$ for positive sign
and $-q-\mathbf1_{qD\ne A}$ for negative sign.
All operations have a constant number of stages in
\eqref{eq:bitcalls}, with widths $O(wh+w+h)$ since $G\le R^h$.

\begin{proof}
Choose a fixed rational
$|t|<r<R_d$. Iterate $v_0=0$ and
$v_{j+1}=(v_j+r)/(1-rv_j)$ up to $j+1=2d-1$.
Testing positive denominators and $v_j<1$ at each positive index
certifies $r<R_d$. Indeed, starting with angle zero, each positive
denominator keeps the next angle below $\pi/2$, and the tangent
test then keeps it below $\pi/4$. Conversely these tests all pass
for $0<r<R_d$. Searching rationals terminates by density and costs
a constant depending only on $d,t$. Write $\varepsilon=2^{-b-2}$
and choose the first even $N\ge2$ for which \eqref{eq:ggtail}
is at most $\varepsilon$. Since $|t|/r<1$, this requires
$N=O_{d,t}(b+1)$. Each test compares powers of fixed rationals
and integer factors of linear bit length. Cross-multiply and compare by
bit queries as in Sect.~\ref{sec:bitops}. This includes $t=0$.

For the elementary terms, integrating $2/(1-z^2)$ from
zero to $(v-1)/(v+1)$ expands $\log v$. In \eqref{eq:phys} the
two resulting lists are $2(1/3)^l/l$ and $d z^l/l$ with
$z=t^2/(2-t^2)$, $l$ positive odd. After $k$ terms a list
$Cx^l/l$ has remainder at most
$B(C,x,2k+1)$, where $B(C,x,l)=Cx^l/(l(1-x^2))$.
All stopping tests are comparisons of rationals by balanced
powers and cross multiplication. They need no stored powers.

Choose the first $k\ge1$ such that
$B(2,1/3,2k+1)+B(d,z,2k+1)\le\varepsilon$.
Together with the first $N$ terms of $\Phi_d$ these lists contain
$H=N+2k$ summands $s_i$. Set
\[
 P=b+2+\lceil\log_2 H\rceil,\qquad
 V=\sum_{i=1}^H\lfloor 2^P s_i\rfloor .
\]
Evaluate each floor with \textsc{FloorTerm} and sum by signed
column queries as in Appendix~\ref{alg:output}.

Both $k$ and $N$ are $O_{d,t}(b+1)$ by geometric decay.
The two truncation errors and the total rounding error
$H2^{-P}$ are each at most $\varepsilon$, also for negative
terms. Thus the error is at most $3\varepsilon<2^{-b}$.
For $t=p/q$ the first list of terms uses unsigned operands
$2^P |b_i||p|^i$ and $i q^i$, with sign from $b_it^i$.
Term magnitudes before scaling are at most $d$ by
Corollary~\ref{cor:gghp} and the elementary formulas, so
$|V|\le H(2^P d+1)$. Use a signed width
$P+\lceil\log_2(H+1)\rceil+\lceil\log_2(d+1)\rceil+2$.
The widths are polynomial in $b+1$ and only one coefficient
query is active. Equation~\eqref{eq:bitcalls} adds
$O_{d,t}(\log^2(b+2))$ bits and a time factor
$\exp(O_{d,t}(\log^2(b+2)))$. Theorem~\ref{main} now applies.
\end{proof}
For fixed nonzero $\beta$ a pressure error $\epsilon$ gives
free-energy error $\epsilon/|\beta|$. The complexity statement
fixes the rational parameter $t$. It is not uniform up to criticality.

\section{Vertex activities and modular recovery}\label{sec:vertex}

We now compute the same pressure using occupied sites. The
energy across a cut depends on both adjacent slices. This
formulation also distinguishes two sources of modular data,
finite boxes and precomputed moment polynomials.
For a finite box $D$ with a plus exterior and fixed $d\ge2$ put
\begin{equation}\label{eq:vertexQ}
 E_D(S)=d|S|-e_D(S),\qquad
 Q_D(x,y)=\sum_{S\subseteq D}x^{|S|}y^{E_D(S)},
\end{equation}
where $e_D(S)$ counts internal bonds with both endpoints in $S$.
Here $S$ denotes occupied vertices.
The interactions with a plus exterior are included in $E_D$.
Indeed $2E_D(S)$ counts bonds from $S$ to its complement in
$\Z^d$. In particular $0\le E_D(S)\le d|S|$, also for a subbox.
Write
\[
 H_m(D)=[x^m]\,x\partial_x\log Q_D,\qquad
 G_m(y)=-\lim_D H_m(D)/|D|.
\]
Define $C_n$ and provisionally a rational function $A_n$ by
\begin{equation}\label{eq:momentV}
 C_n(y)=\binom{2n-1}{n-1}+\sum_{m=1}^n\binom{2n}{n+m}G_m(y),
 \qquad A_n(y)=C_n(y)/(1-y)^n .
\end{equation}
Moussa \cite[p.~316, immediately after (43)]{moussa}
states the degree $n(q_{\rm lat}-2)/2$ for even coordination
$q_{\rm lat}$. Here $q_{\rm lat}=2d$, $x_{\rm Moussa}^2=y$ and
$\pi_n(y)=A_n(y)$, as in \cite[after (B.1)]{li}. Moussa
\cite[p.~316, part~(e)]{moussa} and Li et al.~\cite[before Theorem~4.4]{li}
attribute the divisibility to Bessis, Drouffe and Moussa \cite{bdm}.
We prove integrality separately.
In dimension three $A_n$ is $\operatorname{Pal}_n$ of
\cite[Theorems 4.3, 4.4 and A.3]{li}. We use their spin-reversal
argument \cite[Eqs.~(4.37)--(4.40)]{li} in a Bernoulli product.
Their Appendices E and F discuss dimensions two and four.
For the cubic substitution in \eqref{eq:vphys} see also
\cite[Appendix~C.1, Eq.~(C.1)]{li}.

Put $a_{n,k}=[y^k]A_n$, $r_n(d)=a_{n,(d-1)n}$ and $r_0(d)=1$.
We suppress $d$ when it is fixed. Define the independence polynomial
and its limiting logarithmic coefficients by
\[
 I_D(x)=\sum_{\substack{S\subseteq D\\ e_D(S)=0}}x^{|S|},
 \qquad c_n(d)=\lim_D |D|^{-1}[x^n]\log I_D(x).
\]

\begin{theorem}[Moment polynomials and pressure recovery]\label{thm:vertex}
The limits $G_m$ and $c_n(d)$ exist and $G_m\in\Z[y]$. We have
\begin{equation}\label{eq:integralseries}
 \mathcal H(u,y):=\exp\left(\sum_{n\ge1} A_n(y)\frac{u^n}{n}\right)
       \ \in\ 1+u\Z[y][[u]] .
\end{equation}
For every $n\ge1$,
\begin{equation}\label{eq:strong}
 A_n\in\Z[y],\qquad \deg A_n=(d-1)n,\qquad
 \mathcal D_n:=A'_n/n\in\Z[y].
\end{equation}
In particular $n\mid k a_{n,k}$, and the leading coefficient satisfies
\begin{equation}\label{eq:top}
 r_n(d)=(-1)^{n-1}n c_n(d)\ge1 .
\end{equation}
For $Y=((1-t)/(1+t))^2$ we have
\begin{equation}\label{eq:vphys}
 \Phi_d(t)=d\log(1+t)-
 \sum_{n\ge1}\frac{A_n(Y)}{n}
             \left(\frac{t}{(1+t)^2}\right)^n
 \quad\text{in }\Q[[t]] .
\end{equation}
In the model of Theorem~\ref{main}, the lists of integer coefficients
of $G_m,A_m$ for $1\le m\le N$ and the pressure records through
degree $N$ can be written in one execution using
$\exp(O_d(N^{1-1/d}))\poly_d(N)$ bit operations and
$O_d(N^{1-1/d})$ working bits.

\emph{Finite boxes.} For binary $q\ge2$, box queries and
coefficient arithmetic modulo $q$ alone suffice for all
$b_j\bmod q$ through $N$.
This direct algorithm takes the time in \eqref{eq:time} times
$\poly_d(\log q)$ and
$O_d(N^{1-1/d}+\log(N+2)\log q)$ working bits.
With internal CRT moduli the space bound becomes
$O_d(N^{1-1/d}+\log q)$.

\emph{Moments alone.} It suffices for $b_j\bmod q$ to query
$a_{n,k}$ modulo $q n/\gcd(n,k)$ for $1\le n\le j$ and
$0\le k\le(d-1)n$.
\end{theorem}

\subsection{A finite-order proof of the transformation}
\begin{proof}[Proof of the identities in Theorem~\ref{thm:vertex}]
Give each site a separate activity. On setting all activities off
a support to zero, the weight factors across its nearest-neighbour
components. The logarithm kills disconnected supports. A support
at activity order $m$ has at most $m$ vertices, even with repeated
activities. Its spanning tree bounds the sum of its spans by $m-1$.
With $D_a$ as in Sect.~\ref{sec:boxes}, the translation and inversion
argument of Proposition~\ref{prop:shell} therefore gives, for $1\le m\le N$,
\begin{equation}\label{eq:vshell}
 G_m(y)=-\sum_{\substack{a\in\N^d\\0\le r=N-1-|a|_1\le2d-1}}
           (-1)^r\binom{2d-1}r H_m(D_a).
\end{equation}
Here $r$ is determined by $a$. Since $Q_D(0,y)=1$,
the logarithmic derivative has integral coefficients, and at
activity order $m$ its degree in $y$ is at most $dm$ by
\eqref{eq:vertexQ} and multiplication of series. This also bounds
$\deg C_n$ by $dn$.

Take a periodic cube of side $L\ge3$ with $V=L^d$ sites and define
$Q_L$ by \eqref{eq:vertexQ} with periodic edges. At any fixed
activity order the normalized periodic logarithmic coefficients have the same
limit as the box coefficients. Indeed supports touching a wrap edge
are contained within distance $m$ of a seam. There are $O_{m,d}(L^{d-1})$
placements and the coefficients of each fixed local term are bounded
independently of $L$. The same argument applies to the bond logarithm
at fixed bond order by Lemma~\ref{lem:support}.

Set $p=x/(1+x)$, $z=p(1-p)=x/(1+x)^2$ and $\delta=1-y$.
Independent Bernoulli occupations with parameter $p$ give the polynomial
identity, expanded in $\delta$,
\begin{equation}\label{eq:vbern}
 \frac{Q_L(x,y)}{(1+x)^V}
 =\mathbb E_p\prod_{uv}
  \bigl[1+(\sqrt{1-\delta}-1)\mathbf1_{\sigma_u\ne\sigma_v}\bigr].
\end{equation}
The product runs over the periodic bonds. There are exactly
$2E_L(S)$ disagreeing bonds. Hence the square root is the formal
one with constant one. The coefficient of $\delta^j$ uses at most
$j$ distinct edges and depends on at most $2j$ Bernoulli variables
in each summand. It is a polynomial of degree at most $2j$ in $p$
invariant under $p\mapsto1-p$. Expanding about $1/2$ shows it is a
polynomial in $z$ of degree at most $j$. These degree bounds persist
under the formal logarithm since the constant in $\delta$ is one
and the degrees add. Consequently
\[
 F_L(z,y)=\log(1+x)-V^{-1}\log Q_L(x,y)
\]
has $[\delta^j]F_L$ polynomial in $z$ of degree at most $j$,
vanishing at $z=0$. In particular $[z^n]F_L$ is divisible by
$\delta^n$ as a formal series in $\delta$.

For the branch $x(0)=0$ use $x=z(1+x)^2$. For any formal series $f$ over a characteristic-zero field,
\[
 n[z^n]f(x(z))=[x^{n-1}](1+x)^{2n}f'(x).
\]
Indeed the left side is the coefficient of $z^{-1}dz$ in
$z^{-n}d f(x(z))$. Substitution preserves this coefficient, since
all monomials other than $z^{-1}dz$ are exact differentials and
$dz/z=dx/x-2dx/(1+x)$. Apply the formula to $F_L$ and take the
coefficientwise limit $F$, so $n[z^n]F=C_n$. Indeed the
first term gives $\binom{2n-1}{n-1}$ and the coefficient
of $-H_m(L)/V$ is $\binom{2n}{n-m}$. At fixed $n$,
$[z^n]F_L$ is already a polynomial in $y$ of degree at most
$dn$ since $x(z)$ has valuation one. Divisibility therefore
passes to the limit by finitely many linear conditions.
Thus $A_n\in\Q[y]$ has degree at most $(d-1)n$ and
$F(z,y)=\sum_{n\ge1}A_n(y)((1-y)z)^n/n$.

Finally put $p=1/2$ in \eqref{eq:vbern}, so $z=1/4$, and set
$y=Y$. This substitution is legitimate coefficient by coefficient
because $[\delta^j]F_L$ has degree at most $j$ in $z$.
A disagreeing edge then carries the factor $(1-t)/(1+t)$,
so $Q_L(1,Y)/2^V=P_L(t)/(1+t)^{dV}$, with $P_L$ the periodic
even-bond polynomial. Taking the normalized logarithm and using
$(1-Y)/4=t/(1+t)^2$ proves \eqref{eq:vphys}. This argument
does not evaluate an infinite activity series at $x=1$.

\smallskip\noindent\emph{One integral series for both derivatives.}
Let $X=x(z)\in z\Z[[z]]$, obtained by iterating $X=z(1+X)^2$,
and let $\omega_a=(-1)^r\binom{2d-1}r$ on the shells in
\eqref{eq:vshell}. Since $H_m(D)/m=[x^m]\log Q_D(x,y)$ over
$\Q[y]$ and $X$ has order one, we can use \eqref{eq:vshell}
in $F=\log(1+X)+\sum_{m\ge1}G_m X^m/m$ through order $N$.
Exponentiating gives
\begin{equation}\label{eq:intproduct}
 \mathcal H((1-y)z,y)=\exp F(z,y)
 \equiv(1+X)\prod_a Q_{D_a}(X,y)^{-\omega_a}
 \pmod{z^{N+1}} .
\end{equation}
Each factor has constant term one in $z$, so all integer powers
on the right belong to $\Z[y][[z]]$. For $n\le N$ the coefficient
on the left is $(1-y)^n[u^n]\mathcal H$. We already know that
$[u^n]\mathcal H$ belongs to $\Q[y]$. Polynomial division by
$(1-y)^n$, whose leading coefficient is $\pm1$, therefore puts
this quotient in $\Z[y]$. As $N$ is arbitrary this proves
\eqref{eq:integralseries}. Taking the two logarithmic derivatives
at independent $u,y$ now gives
\[
 A_n=[u^n]\frac{u\mathcal H_u}{\mathcal H},\qquad
 \mathcal D_n=\frac{A'_n}{n}=[u^n]\frac{\mathcal H_y}{\mathcal H}.
\]
Both are integral since $\mathcal H$ is a unit. In particular
$n\mid k a_{n,k}$, with no integrality assumption on division by
a periodic volume.

For the finite-box algorithm we differentiate \eqref{eq:intproduct}
at fixed $z$ instead. Here the argument $(1-y)z$ varies with $y$.
Thus
\begin{equation}\label{eq:fy}
 F_y\equiv-\sum_a\omega_a
       \frac{(\partial_y Q_{D_a})(X,y)}{Q_{D_a}(X,y)}
       \pmod {z^{N+1}},\qquad
 [z^n]F_y=(1-y)^n\mathcal D_n-(1-y)^{n-1}A_n .
\end{equation}
The second equality holds for all $n\ge1$ by the expansion of $F$.

\smallskip\noindent\emph{The top coefficient.}
The highest power of $y$ selects the hard-core gas
\cite[Eq.~(22) and Appendix A1]{bp}. Indeed a set of size $i$
attains exponent $di$ precisely when it is independent. To reach
the bound in a product, every factor must attain its own bound.
Thus $[y^{dn}]H_n(D)=[x^n]xI'_D/I_D$, also proving existence of
$c_n(d)$ by the limit for $H_n$. Only $G_n$ contributes at degree
$dn$ in $C_n$, with multiplier one. Its coefficient is $-nc_n(d)$.
Division by $(1-y)^n$ gives the equality in \eqref{eq:top}.
It remains to show that the coefficient cannot vanish.

We use the finite deletion identity underlying the sign rule
and the pruned self-avoiding walk tree of Scott and Sokal
\cite[Propositions 2.8 and 6.3, Sect.~6.2]{ss}. For any finite
simple graph $H$, order the neighbours $w_i$ of $v$ arbitrarily
and put $H_i=H-\{v,w_1,\ldots,w_{i-1}\}$. Separating sets
containing $v$ and telescoping the neighbour deletions gives
\begin{equation}\label{eq:ratio}
 R_{H,v}(s)=\frac{I_{H-v}(-s)}{I_H(-s)}
   =\left(1-s\prod_i R_{H_i,w_i}(s)\right)^{-1}.
\end{equation}
The empty product is one. By induction on $|H|$ the product
has nonnegative coefficients and constant term one. In the
geometric expansion the term $s^n(\prod_i R_{H_i,w_i})^n$
therefore contributes one to $[s^n]R_{H,v}$. Every other
contribution is nonnegative.
Marking an occupied vertex gives
\[
 -s\partial_s\log I_H(-s)=\sum_{v\in H}(R_{H,v}-1).
\]
Indeed $I_H-I_{H-v}$ enumerates sets containing $v$. Dividing
the marked identity for $H=D$ by $|D|$ and taking the limit
gives $r_n(d)\ge1$ for every $n\ge1$. This proves the exact
degree in \eqref{eq:strong} independently of the growth estimates.
\end{proof}

\subsection{Choosing a slice and counting its contacts}\label{sec:vjoin}
For a candidate $j$ on axis $a$, use the occupied count on
\emph{slice $j$ itself}, immediately to the left of the cut.
The slices are disjoint. Apply \Mean{} to these counts, using
\eqref{eq:row} with vertex indicators. For the selected $j$,
let $A$ be the occupied subset of this slice, $D_1,D_2$ the two
children, and $A^+$ its unit translate on slice $j+1$.
For $S_b=S\cap D_b$ the coupling across the cut is exactly
\begin{equation}\label{eq:venergy}
 E_D(S)=E_{D_1}(S_1)+E_{D_2}(S_2)-c,\qquad
 c=|S_2\cap A^+|.
\end{equation}
There is no missing multiplicity in $c$ because the crossing
edges form a matching. For example two adjacent occupied sites
across a cut have child exponents $d,d$ and total exponent $2d-1$.

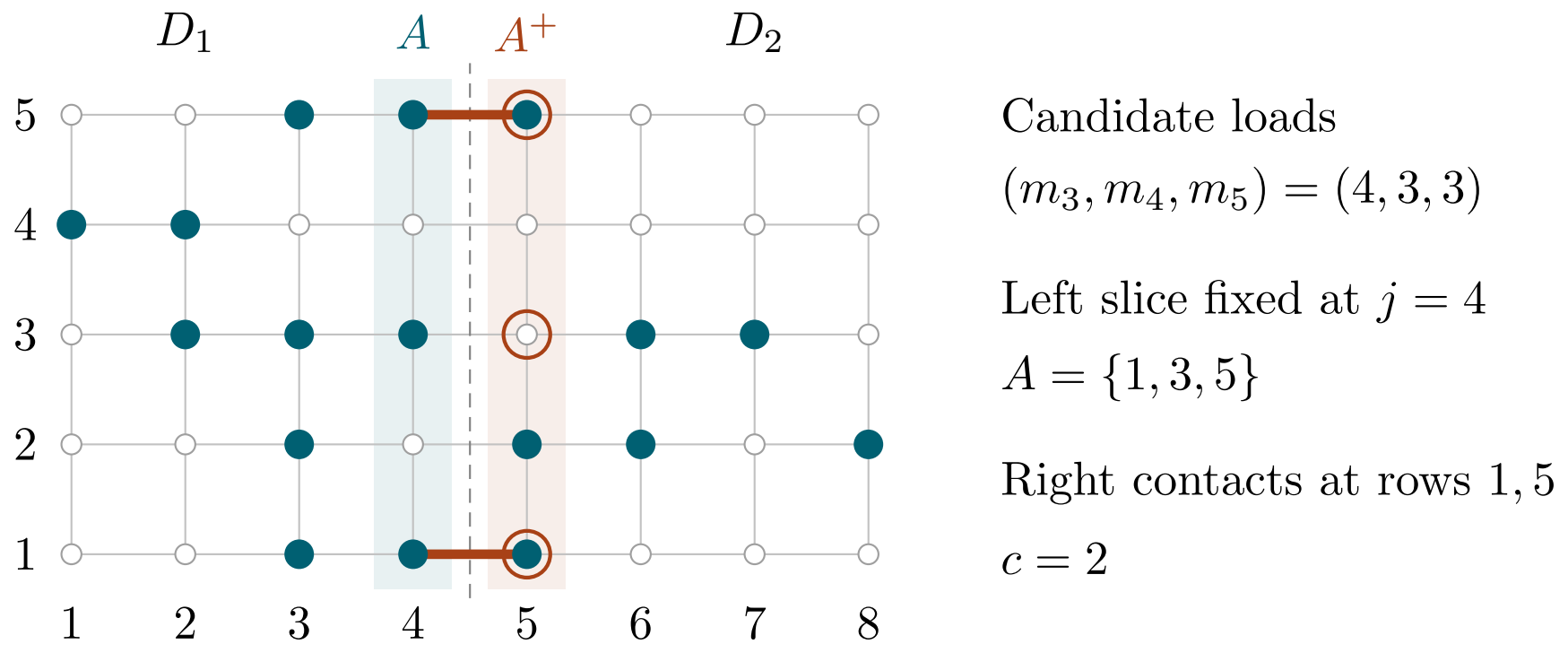
\begin{figure}[!htb]
\centering
\begin{tikzpicture}[x=.84cm,y=.81cm,font=\small]
\fill[sea!9] (3.66,.68) rectangle (4.34,5.32);
\fill[rust!9] (4.66,.68) rectangle (5.34,5.32);
\foreach \x in {1,...,8}{
  \draw[gray!48] (\x,1)--(\x,5);
  \node[below] at (\x,.68) {\x};}
\foreach \y in {1,...,5}{
  \draw[gray!48] (1,\y)--(8,\y);
  \node[left] at (.86,\y) {\y};}
\draw[gray,densely dashed] (4.5,.6)--(4.5,5.47);
\foreach \y in {1,5}{\draw[rust,line width=2pt] (4,\y)--(5,\y);}
\foreach \x in {1,...,8}{
 \foreach \y in {1,...,5}{\filldraw[fill=white,draw=gray!75] (\x,\y) circle (2.1pt);}}
\foreach \x/\y in {1/4,2/3,2/4,3/1,3/2,3/3,3/5,4/1,4/3,4/5,5/1,5/2,5/5,6/2,6/3,7/3,8/2}{
  \fill[sea] (\x,\y) circle (3.1pt);}
\foreach \y in {1,3,5}{\draw[rust,thick] (5,\y) circle (4.9pt);}
\node[sea] at (4,5.75) {$A$};
\node[rust] at (5,5.75) {$A^+$};
\node at (2,5.75) {$D_1$};
\node at (7,5.75) {$D_2$};
\node[anchor=west] at (9,5) {Candidate loads};
\node[anchor=west] at (9,4.31) {$(m_3,m_4,m_5)=(4,3,3)$};
\node[anchor=west] at (9,3.3) {Left slice fixed at $j=4$};
\node[anchor=west] at (9,2.61) {$A=\{1,3,5\}$};
\node[anchor=west] at (9,1.65) {Right contacts at rows $1,5$};
\node[anchor=west] at (9,.96) {$c=2$};
\end{tikzpicture}
\caption{A vertex join in an $8\times5$ box. Filled sites are
occupied. The first mean comparison keeps slices 4 and 5, then
a tie selects 4. The rings on slice 5 indicate the translated
set, including a vacant site. Only the two thick bonds contribute
to the contact count. The occupied right site in row 2 has no
occupied partner.}\label{fig:vslice}
\end{figure}

A constraint list $F$ pins slice occupations, including the
unoccupied sites. A row list $R$ on vertices specifies additive
sums. Let \textsc{VEntry}$(D,F,R,n,e,u)$ count the sets satisfying
$F$ with $|S|=n$, $E_D(S)=e$ and $R(S)=u$. The initial lists are
empty. All inherited pins and rows are implicitly restricted to
the current box. The new left constraint pins the entire slice
to $A$. A new right row $P$ indicates $A^+$. The row list $H=(W,R)$
contains the new mean rows and the old rows. All vertex counts
are assigned to a child, including the vertices of $A$, so there
is no crossing shift for the rows or the degree $n$.
Figure~\ref{fig:vslice} illustrates how the right row counts
contacts with the occupied sites of $A$.

For each proposed $j$ enumerate the possible $A$ in rank order
with $k=|A|\le\min(n,\lfloor N/|I|\rfloor)$, respecting all pins.
Write $i,h$ for the two child sizes and $X,Y$ for their $H$-labels.
Sum the products of child counts over
\[
 i+h=n,\quad i\ge k,\quad X_R+Y_R=u,\quad
 0\le c\le\min(h,k),\quad e_1+e_2=e+c,
\]
with $0\le e_1\le di$, $0\le e_2\le dh$ and the mean tests
applied to $X_W+Y_W$. The right label is $(Y,c)$ for $(H,P)$.
Return zero outside $0\le n\le\min(N,|D|)$ or $0\le e\le dn$.
At $n=0$ return one exactly when $e=0$, $u=0$ and the empty set
satisfies every pin restricted to $D$. The only remaining singleton
case has $n=1$. Accept exactly when $e=d$ and the occupied site
satisfies the pins and targets. The full recursion is in
Appendix~\ref{alg:vertex}.

All row ranges may be taken as $[-N^2,N^2]$ for
\eqref{eq:vshell}, since the longest side is at most $N$.
An interval with reversed endpoints is empty. In a zero-degree
call an occupied pin in the current box rules out the empty set.
Conflicts can also be checked at individual leaves. A prescribed
set selects a unique $j$ and rank. It determines child sizes,
labels, contact count and exponents. Conversely every accepted
pair has the specified slice by the pins, the actual contact count
by the right row, the correct energy by \eqref{eq:venergy} and
the canonical cut by the joint tests. The leaf cases and induction
on volume now prove the count, with reduction modulo any $q\ge2$.
A pin or a contact row may meet many later cuts. Keeping its
original transverse coordinates and testing membership in the
ancestor's rank prevents any change of meaning on restriction.

\subsection{Bit costs and reconstruction}\label{sec:vbit}
\begin{proof}[Proof of the resource bounds in Theorem~\ref{thm:vertex}]
For resource estimates on recursive queries take $q$ polynomially
bounded in $N$. Residue identities hold for any $q\ge2$.
Use the compressed implementation of Sect.~\ref{sec:rank}. Each
new pin or contact row points to one ancestor descriptor on the
active stack. To test a translated site, subtract the axial unit
vector before querying its rank. A pin on a full slice costs no
list of excluded vertices. There is one new rank per level.
Here $m\le L^{d-1}$ and $k\le N/|I|$, so Lemmas~\ref{lem:entropy}
and \ref{lem:tree} give the same path sum as \eqref{eq:rankcost}.
Those proofs use only the cap, the balanced lengths and an upper
bound $O(N)$ on the initial length. The extra contact row increases
the row count by at most one per level. Each of the energy and
contact loops has polynomial length. In particular no child energy
can exceed $dN$, even when a subtraction occurs at the parent.
The scalar branching proof therefore gives
$\exp(O_d(N^{1-1/d}+\log^4(N+2)))\poly_d(N)$ time per modular
entry with $O_d(N^{1-1/d})$ working bits.

Write $Q(i,e)=[x^iy^e]Q_D$ for a root query and
$B(k,h,e)=[x^hy^e](Q_D-1)^k$. Compute $B$ by the balanced
convolution of Sect.~\ref{sec:scalar} in both indices. Thus
\[
 [y^e]H_m(D)=
 \sum_{j=1}^m\sum_{l=0}^e\sum_{k=0}^{m-j}
 (-1)^k jQ(j,l)B(k,m-j,e-l).
\]
The negative shell sum gives $[y^e]G_m$. Apply \eqref{eq:momentV}
and convolve the coefficients of $C_n$ with
$[y^j](1-y)^{-n}=\binom{n+j-1}{j}$ to recover $A_n$.
Every operation can be reduced modulo $q$, without division in
the residue ring (Appendix~\ref{alg:vertex}).

For a binomial coefficient use trial
division to enumerate primes through the upper index, subtract
the prime valuations of the two factorials in the denominator
from that of the numerator, and multiply the corresponding
prime powers modulo $q$. The factorial valuations are sums of
successive integer quotients by prime powers. The prime scan uses
$O_d(\log(N+2)+\log q)$ working bits, including the running
residue. The balanced convolution
has depth $O(\log(N+2))$ and polynomial branching, and calls
the vertex recursion only at its leaves.

\smallskip\noindent\emph{Output widths.}
To bound heights in all dimensions, put $\Delta=2d$,
$\rho=2^{-(\Delta+3)}/\Delta^2$ and use the norm
$\sum_{i,j}|a_{ij}|\rho^i$ of a series in $x,y$.
On induced subgraphs $H$ keep the same $d$ in the energy.
Splitting off the occupied component at $v$ gives
\[
 Q_H/Q_{H-v}=1+\sum_{\gamma\ni v}x^{|\gamma|}
 y^{d|\gamma|-e_H(\gamma)}Q_{H-N_H[\gamma]}/Q_{H-v},
\]
where $\gamma$ is connected and its closed neighbourhood is
excluded from the remaining sites. A spanning tree traversed
twice gives at most $\Delta^{2i-2}$ choices for $i$ vertices.
Inductively bounding each deletion ratio on smaller graphs by
two, as in \eqref{eq:delete}, the sum has norm at most
\[
 \sum_{i\ge1}\Delta^{2i-2}\rho^i 2^{(\Delta+1)i-1}
   =1/(6\Delta^2).
\]
Geometric inversion proves the induction, starting with the
empty product. By $xQ'_H/Q_H=\sum_v(1-Q_{H-v}/Q_H)$ this gives
$\|G_m\|_1\le3\rho^{-m}$, with the coefficient norm in $y$.
The inverse-series multipliers through degree $(d-1)n$ sum to
$\binom{dn}{n}\le 2^{dn}$. Consequently
$\|A_n\|_1\le 2^{(d+2)n}(1+3n\rho^{-n})$ by \eqref{eq:momentV}.
A width of $w=8+N(d+5+\lceil\log_2(1/\rho)\rceil)$ supplies
three guard bits as well as sign for either list. Use the
prime-power scan of Sect.~\ref{sec:crtbit} with this $w$,
replacing \Res{} by the appropriate query. Write coefficients
in increasing order of activity and then of $y$ degree.
The default pressure width in Appendix~\ref{alg:bits} can be too
small. In dimension two, Appendix~\ref{sec:cyl} proves
$r_{239}(2)>2^{720}$, whereas the pressure width is 720 bits.
Appendix~\ref{alg:vertex} specifies the width for both moment lists.

\smallskip\noindent\emph{Recovery at the requested modulus.}
Set $\xi=t/(1+t)^2$ and
$E_n=A_n-(1-y)\mathcal D_n$. It has degree $(d-1)n$ since
over $\Z$ its leading coefficient is $d\,a_{n,(d-1)n}$. Since $t\xi'/\xi=(1-t)/(1+t)$ and
$tY'=-(1-Y)(1-t)/(1+t)$, differentiation of \eqref{eq:vphys} gives
\begin{equation}\label{eq:direct}
 U(t)=\frac{dt}{1+t}-\frac{1-t}{1+t}\sum_{n\ge1}\xi^n E_n(Y).
\end{equation}
With only a moment oracle, let $g=\gcd(n,k)$, $l=n/g$.
Then $l\mid a_{n,k}$ by \eqref{eq:strong}.
Ask for the least residue $a$ modulo $lq$. As $l\mid a$,
$(k/g)(a/l)$ gives $ka_{n,k}/n\bmod q$ by ordinary integer
division, including when $n$ and $q$ have common factors.
Also $a\bmod q$ gives the undifferentiated entry. The uniform
choice $nq$ works for all $k$.

With box queries one can bypass both moment lists. Put
\[
 K_m(y)=\sum_a\omega_a[x^m]\frac{\partial_y Q_{D_a}}{Q_{D_a}},
 \qquad L_{nm}=\binom{2n-1}{n-m}-\binom{2n-1}{n-m-1}.
\]
Use the shells of \eqref{eq:vshell} with any cutoff at least $m$.
Indeed $[x^m]\bigl((\partial_y Q_D)/Q_D\bigr)=\partial_y H_m(D)/m$
over $\Q[y]$, so the shell sum is independent of this cutoff.
The algorithm evaluates the quotient by $Q_D$ at constant
term one, without dividing by $m$.
By inversion, $[z^n]X^m=(m/n)\binom{2n}{n-m}=L_{nm}$ for
$1\le m\le n$ (negative lower indices give zero). Hence
\begin{equation}\label{eq:fixed}
 E_n=-(1-y)^{1-n}[z^n]F_y
     =(1-y)^{1-n}\sum_{m=1}^n L_{nm}K_m
\end{equation}
by \eqref{eq:fy}. For $K(m,e)=[y^e]K_m$, use the positive shell sum in
place of the negative one for $G_m$ and replace
$jQ(j,l)$ by $(l+1)Q(j,l+1)$. For instance $K_1=E_1=dy^{d-1}$
cancels the order-one term of \eqref{eq:direct}. Return zero outside $0\le e<dm$.
Let $c(n,h)=\binom{n+h-2}h$ for $n>1$ and $c(1,h)=\mathbf1_{h=0}$.
Expand at $y=0$, where $1-y$ is a unit. Keep the full polynomial
through $(d-1)n$ by \eqref{eq:strong} before substituting $Y$.
This order matters since $Y(0)=1$. Write $E_{n,k}=[y^k]E_n$
and $R(a,b,h)=[t^h](1-t)^a(1+t)^{-b}$. By \eqref{eq:fixed},
\[
 E_{n,k}=\sum_{m=1}^n L_{nm}\sum_{h=0}^k c(n,h)K(m,k-h).
\]
Extracting a coefficient in \eqref{eq:direct} gives, for $j\ge1$,
\[
 b_j=d(-1)^{j-1}-
 \sum_{n=1}^j\sum_{k=0}^{(d-1)n}
 E_{n,k}R(2k+1,2n+2k+1,j-n).
\]
All coefficient operations use the same $q$, including every
recursive box query (Appendix~\ref{alg:recovery}).

Add $d$ at positive
even orders for $[t^j]t\psi'_d$. Rational pressure records need
exact reduction since $j$ can be a nonunit modulo $q$.
For exact output use \textsc{VertexResidue} in \Bits{} with
the original width, one internal modulus at a time. There are
$O_d(N^2)$ list entries and polynomially many outer indices per
query. The product trees, graph calls and bit generation have the
one-way dependencies of Theorem~\ref{main}. For direct arithmetic
at a long modulus, each of $O_d(\log(N+2))$ active frames uses
$O(1)$ further residues of $O(\log q)$ bits. Schoolbook product
and division with remainder use $O(\log q)$ temporary bits and
polynomial time in $\log q$. This gives the stated direct
bound and preserves \eqref{eq:space} for polynomially bounded $q$.
Alternatively scan the exact digits as in Theorem~\ref{main} with
one extra $O(\log q)$-bit remainder. This last method permits small
internal CRT moduli.
\end{proof}

\paragraph{Why the input matters.}
An entire list of formal moments modulo three, even with
\eqref{eq:integralseries}, \eqref{eq:strong}, the leading coefficients, both endpoint
values $A_n(0),A_n(1)$ and evenness of the substituted pressure
prescribed, need not determine $U\bmod3$. The endpoint at zero has a direct physical
interpretation. Every finite nonempty occupied set has a boundary,
so $G_m(0)=0$ and $A_n(0)=\binom{2n-1}{n-1}$.

To prove the statement, let $\tau\in u\Z[[u]]$ be the unique
solution of $\tau=u(1+\tau)^2$, determined one order at a time.
Define
\begin{equation}\label{eq:perturbation}
 W=\tau^9(1+\tau)^{18}y^3(1-y)(1-y+y^2),\qquad
 \sum_{n\ge1}\frac{\Delta A_n(y)}n u^n=-\log(1-W).
\end{equation}
The logarithm is initially over $\Q[y]$. Since the $u$-dependent
factor equals $(\tau^3(1+\tau)^6)^3$, differentiation gives
\[
 \Delta A_n=[u^n]\frac{uW_u}{1-W}\in3\Z[y],
 \qquad
 \frac{\Delta A'_n}{n}=[u^n]\frac{W_y}{1-W}\in\Z[y].
\]
The perturbation also preserves \eqref{eq:integralseries},
since it multiplies $\mathcal H$ by $(1-W)^{-1}$.
All positive powers of $W$ vanish at both endpoints. The $j$th
power starts at $u^{9j}$ and has $y$-degree $6j$, so
$\deg_y\Delta A_n\le6\lfloor n/9\rfloor<(d-1)n$. Thus replacing
$A_n$ by $A_n+\Delta A_n$ preserves all the stated data, including
the exact degree.

Upon substituting $u=\xi$, $y=Y$, uniqueness gives $\tau=t$.
Since $1-Y=4t/(1+t)^2$ and
$(1+t)^4(1-Y+Y^2)=1+14t^2+t^4$, we get
\begin{equation}\label{eq:pertphys}
 W(\xi,Y)=4t^{10}(1+14t^2+t^4)(1-t^2)^6.
\end{equation}
The change in \eqref{eq:vphys} is $+\log(1-W(\xi,Y))$.
It is even and has integer logarithmic-derivative coefficients,
but $\Delta b_{10}=-40\not\equiv0\pmod3$.
This is a statement about the information in the specified
formal data. It constructs no second Ising system and gives
no lower bound for finite-box queries. Appendix~\ref{sec:examples} gives
two coefficient algorithms for the example.

\paragraph{Comparison with integer packing.}
Li et al.~\cite[Appendix~C.1, Eq.~(C.1)]{li} already expand
$\xi^n A_n(Y)$ into $t^n\sum_k a_{n,k}(1-t)^{2k}/(1+t)^{2n+2k}$
for $d=3$. 
The derivative at fixed $z$ in \eqref{eq:fy} supplies the
integral coefficients in \eqref{eq:fixed}. Their notation
\cite[Eqs.~(4.26),
(6.1), (E.6)--(E.7)]{li} has fugacity equal to our $x$,
$\eta=1/4$ and $(1-y)\eta=\xi$ at $y=Y$. In dimension three
the elementary part is consistent with \eqref{eq:vphys} since
$-\frac34\log Y+\frac32\log(1-t^2)=3\log(1+t)$.
Li et al.~\cite[Appendix B, Theorems B.4
and B.5]{li} give reconstruction using $W_n=A_n(M)$,
$M=2^{9N}$. By integrality their bound gives $|a_{n,k}|\le2^{8n}-1$.
After dividing by $M^{2n}$ the lower terms sum in absolute value
to at most $(2^{8n}-1)/(M-1)<1/2$. Equation~\eqref{eq:top} therefore
gives bit length $\Theta(nN)$ for $1\le n\le N$. If requested,
we can generate $W_n$ by modular evaluation and increase the
width $w$ by $18N^2$ without changing the asymptotic bounds.
Our complexity estimate includes the computation of the box
polynomials. It does not estimate the cost of evaluating their
periodic trace.

\section{Growth of the leading moment coefficients}\label{sec:growth}
Equation~\eqref{eq:top} relates $r_n(d)$ to a hard-core gas at
negative activity. The positive-coordinate subtree of Scott
and Sokal \cite[Example~8.3, Eq.~(8.53)]{ss} gives the bound
$\lambda_c(\Z^d)\le d^d/(d+1)^{d+1}$ on the negative-fugacity
threshold. To compare individual coefficients we track which
axes can still be traversed in either direction.
Define the following formal power series with constant term one.
\begin{equation}\label{eq:hierarchy}
 \mathcal B_d=P=1+sP^{d+1},\qquad
 \mathcal B_k=1+s\mathcal B_k^{k+1}\mathcal B_{k+1}^{2(d-k)}\quad(0\le k<d).
\end{equation}
Put $h_{d,n}=[s^n]\mathcal B_0$ and $g_{d,n}=[s^n](1-sP^{2d})^{-1}$.
The factor $s$ makes each coefficient of positive order depend
only on lower orders, which gives uniqueness.

\begin{theorem}[Leading coefficients]\label{thm:growth}
For $d\ge2$ and $n\ge1$,
\begin{equation}\label{eq:cone}
 r_n(d)\ge h_{d,n}\ge g_{d,n}
 \ge 1+d\left(\tfrac12\binom{2n}n-1\right).
\end{equation}
The exponential growth rate exists and satisfies
\[
 \gamma_d:=\lim_{n\to\infty}r_n(d)^{1/n}
 =\sup_{n\ge1}r_n(d)^{1/n}<\infty,\qquad
 \gamma_d\ge\frac{(d+1)^{d+1}}{d^d},\qquad
 \gamma_3>13 .
\]
\end{theorem}

\begin{proof}
\smallskip\noindent\emph{Local limit and growth.}
For a locally finite simple graph use \eqref{eq:ratio} on finite
induced neighbourhoods. Through order $n$ the ratio depends only
on the rooted ball of radius $n$. Indeed, the outer $s$ leaves
order $n-1$ to each child, whose ball of that radius after the
prescribed deletions is determined inside the original ball.
Induction from order zero gives stabilization, also after any
fixed deletions. Finite ratios are independent of the neighbour
ordering, so their stabilized coefficients are as well.
For boxes in the fixed lattice only finitely many rooted
balls occur at each fixed radius $n$. The fraction of vertices
with the full lattice ball tends to one. Averaging the marked identity therefore identifies
the limiting root ratio as $R=\sum_{n\ge0}r_ns^n$. It has the
form $R=(1-J)^{-1}$, where $J$ is $s$ times the product of the
limiting child ratios and has nonnegative coefficients.
In $\sum_{i\ge0}J^i$, concatenate ordered compositions of $m$
and $n$ with weights given by the coefficients of $J$. Splitting
at partial sum $m$ is unique, so $r_{m+n}\ge r_m r_n$.
We have $r_1=1$. On graphs of maximum degree at most $2d$,
all ratios are bounded coefficientwise by
$T=1+sT^{2d+1}=(1-sT^{2d})^{-1}$ by induction on order. The coefficients of $T$ grow at most
exponentially by Lagrange inversion. For fixed $m\ge1$ write
$n=jm+i$, $0\le i<m$. Then $r_n\ge r_m^j r_i\ge r_m^j$,
so $\liminf r_n^{1/n}\ge r_m^{1/m}$. Taking the supremum gives
$\gamma_d=\sup_{m\ge1}r_m^{1/m}<\infty$.

\smallskip\noindent\emph{Partially restricted balls.}
Write $\succeq$ for coefficientwise domination. Intersect the
lattice ball of $\ell^1$ radius $l$ centred at $v$ with prescribed
sign constraints $\epsilon_i(x_i-v_i)\ge0$ on $k$ distinct axes,
$\epsilon_i\in\{-1,1\}$.
If $H$ is an induced subgraph of $\Z^d$ containing this region,
then $R_{H,v}\succeq \mathcal B_k$ through order $l$. For $l=0$ the constants agree. For $l>0$ each of the $k$ forward
neighbours on restricted axes retains all $k$ restrictions at its
new centre. Each of the $2(d-k)$ moves on free axes imposes one
additional restriction in the direction just taken. All these
regions of radius $l-1$ lie in the parent region and exclude $v$
and every other neighbour of $v$, because the displacement on the
chosen axis has advanced at least one step. They therefore survive
the earlier deletions in their respective factors. They may overlap
across factors. Bound any remaining factors by one. Induction
and the outer $s$ give the claimed comparison since
$\mathcal B_k=(1-s\mathcal B_k^k \mathcal B_{k+1}^{2(d-k)})^{-1}$, omitting the last factor
at $k=d$. In particular $R\succeq \mathcal B_0$.

Iteration from ones in \eqref{eq:hierarchy} gives $\mathcal B_k\succeq P$
since the products have $2d-k+1\ge d+1$ factors. Thus
$\mathcal B_0=(1-s\mathcal B_1^{2d})^{-1}\succeq(1-sP^{2d})^{-1}\succeq P$.
For $C=1+sC^2$ we have $P\succeq C$ and
$P^{2dj}\succeq1+d(C^{2j}-1)$ for $j\ge1$. Sum with weights
$s^j$ and use $(1-sC^2)^{-1}=(1+(1-4s)^{-1/2})/2$ to finish
\eqref{eq:cone}. Since $\binom{2n}n=\prod_{j=1}^n(1+n/j)\ge2^n$,
this also gives $r_n\ge2^{n-1}$.
Since $[s^n]P=\binom{(d+1)n}{n}/(dn+1)$ by inversion,
Stirling's formula gives the general lower bound, $256/27$ in
dimension three.

\smallskip\noindent\emph{Rooted comparisons.}
Write $\mathcal R_d(s)=1+\sum_{n\ge1}r_n(d)s^n$ for the limiting
ratio $R$ in dimension $d$. The radius of the hard-core pressure in
activity is $1/\gamma_d$, since $r_n(d)=n|c_n(d)|$. This radius
concerns the highest energy coefficients of the moments. We draw
no conclusion from it about the growth of the Ising coefficients
$b_n$.

We first record monotonicity for rooted induced subgraphs.
If $H\subseteq G$ and $v\in H$, then
$R_{G,v}\succeq R_{H,v}$. In the deletion formula at $v$, order
the common neighbours first and identically in both graphs.
The child graphs at these neighbours are still nested. All other
factors have nonnegative coefficients and constant one.
Induction on order, using the outer $s$, proves the assertion.
This applies also to infinite graphs by stabilization.

\smallskip\noindent\emph{Comparison across dimensions.}
Scott and Sokal \cite[Example~8.5, Eq.~(8.56)]{ss} attach two
semi-infinite paths to each site of $\Z^d$ and obtain
$\lambda_c(\Z^{d+1})\le\lambda_c(\Z^d)/(1+\lambda_c(\Z^d))^2$.
We retain all horizontal bonds above the bottom layer and
compare the coefficients of the rooted series.

Let $B(s)$ be the ratio at a bottom vertex of the half-space
$\Z^2\times\{0,1,\ldots\}$. For an induced subgraph $A$ of
$\Z^2$ containing $v$, put $A$ on the bottom layer and keep
all higher layers complete. Denote the ratio at $(v,0)$ by
$T(A,v)$. Then
\begin{equation}\label{eq:lift}
 T(A,v)\succeq R_{A,v}(sB(s)),\qquad
 \mathcal R_3(s)\succeq B(s)\succeq\mathcal R_2(sB(s)).
\end{equation}
To prove the first comparison, list the horizontal neighbours
$w_1,\ldots,w_j$ first and the upward neighbour last.
In the factor at $w_i$ the new bottom layer is precisely
$A_i=A-\{v,w_1,\ldots,w_{i-1}\}$. All layers above it are
intact. The final factor contains the complete half-space
starting at level one, with root on its bottom layer. Hence
\[
 T(A,v)\succeq
 \left(1-sB(s)\prod_{i=1}^j T(A_i,w_i)\right)^{-1}.
\]
The planar deletion identity at argument $sB(s)$ gives the
first comparison by simultaneous induction on order for all
$A,v$. The constant terms are one and $sB(s)$ has order one.
Taking $A=\Z^2$ and using monotonicity once more proves the
second comparison.

The planar comparison alone gives $\gamma_3>12.5$ by a
finite tangent test (Appendix~\ref{sec:cert}). We obtain the
stronger bound by a separate comparison.

\smallskip\noindent\emph{A covering inequality.}
For periodic strips Scott and Sokal \cite[Example~8.4]{ss} lift
walks to compare pruned self-avoiding walk trees. We give the
corresponding coefficientwise argument directly for deletion
ratios. Let $\pi:\widetilde H\to H$ be a covering of locally
finite simple graphs, so that it maps the neighbours of each
vertex bijectively onto those of its image. If $\pi(x)=v$, then
\begin{equation}\label{eq:cover}
 R_{\widetilde H,x}\succeq R_{H,v}.
\end{equation}
Prove this simultaneously for all covers by induction on the
order, starting with constant terms one. Lift the order of the
neighbours $w_i$ of $v$ to the neighbours $x_i$ of $x$.
For $H_i=H-\{v,w_1,\ldots,w_{i-1}\}$ the induced graph on
$\pi^{-1}(V(H_i))$ covers $H_i$, contains $x_i$ and is contained in
$\widetilde H-\{x,x_1,\ldots,x_{i-1}\}$. Indeed, the preimage
removes entire fibres, whereas the deletion rule removes just
the indicated lifts. Writing $\widetilde H_i$ for this actual child, monotonicity
and the induction hypothesis give, through order $n-1$,
\[
 R_{\widetilde H_i,x_i}\succeq
 R_{\widetilde H[\pi^{-1}(V(H_i))],x_i}
 \succeq R_{H_i,w_i}.
\]
The restricted cover may be disconnected. Only the component
of the chosen root enters its ratio. The nonnegative products
and the outer $s$ in \eqref{eq:ratio} give the claim at order $n$.

\smallskip\noindent\emph{A finite cylinder.}
Let $H_h=C_5\mathbin{\square} C_5\mathbin{\square} L_h$ be the Cartesian product of
two five-cycles and a path on $h$ vertices. Reduction of the two
horizontal coordinates modulo five maps the slab
$\Z^2\mathbin{\square} L_h$ onto $H_h$ by a covering, including at the
free ends. The slab is induced in $\Z^3$. The cylinder contains odd cycles and cannot embed in the
bipartite lattice. For each $v\in H_h$ choose any lift $x$. Then
\eqref{eq:cover} and monotonicity give
$R_{H_h,v}\preceq R_{\Z^2\mathbin{\square} L_h,x}\preceq\mathcal R_3$.
For $H=H_{18}$ each independent set of size $j$ has $j$
possible marked vertices. Summing the occupied contributions
to $I_H(-s)$ and dividing by $-I_H(-s)$ thus gives
\begin{equation}\label{eq:coverpressure}
 D_H(s):=-s\frac{d}{ds}\log I_H(-s)
   =\sum_{v\in H}(R_{H,v}-1)\preceq450(\mathcal R_3(s)-1).
\end{equation}
Give each vacant site weight $13$ and each occupied site
weight $-1$. The integer recurrence in Appendix~\ref{sec:cyl} gives
\begin{equation}\label{eq:cylsign}
 -906\cdot10^{471}<13^{450}I_H(-1/13)<-905\cdot10^{471}.
\end{equation}
Since $I_H(0)=1$, continuity gives a zero
$I_H(-\sigma)=0$ with $0<\sigma<1/13$.
A zero of multiplicity $m$ contributes $-ms/(s-\sigma)$ to
$D_H$, so the pole cannot cancel. Nonnegativity and
\eqref{eq:coverpressure} imply
\[
 1/\gamma_3=\operatorname{rad}(\mathcal R_3)
 \le\operatorname{rad}(D_H)\le\sigma<1/13 .
\]
Hence $\gamma_3>13$. This argument needs neither the nearest
zero nor a limit in the cylinder height. Appendix~\ref{sec:cyl}
gives a second certificate on a graph with $390$ vertices.
For context, the cubic negative-activity singularity is estimated
at $-0.07448(4)$ in \cite[Table~I]{bp}, suggesting a growth
rate near $13.43$. The proof uses no singularity estimate.
\end{proof}

\paragraph{Computing the lower series.}
Let $T_k=1+vT_k^{k+1}$. For $m,i\ge1$, inversion of $T_k-1$
gives $[v^i]T_k^m=(m/i)\binom{m+(k+1)i-1}{i-1}$.
Substitute $v=s\mathcal B_{k+1}^{2(d-k)}$ for $k<d$ and $v=s$
for $k=d$. Including the constant gives
\begin{equation}\label{eq:coneinv}
 \mathcal B_k^m=\sum_{i\ge0}\frac{m}{m+(k+1)i}
 \binom{m+(k+1)i}{i}s^i\mathcal B_{k+1}^{2(d-k)i},
\end{equation}
with the last factor omitted at $k=d$. Only $i\le n$ is
needed for coefficient $n$. Table~\ref{tab:bounds} illustrates
the gain from retaining the unrestricted axes.

\begin{table}[!htb]
\centering\small
\caption{Cubic bounds in \eqref{eq:cone}. The last column uses
the hard-core coefficients in \cite[Appendix~A1]{bp}.}\label{tab:bounds}
\begin{tabular}{@{}rrrr@{}}
\toprule
$n$ & Orthant $g_{3,n}$ & Partial restrictions $h_{3,n}$ & Leading coefficient $r_n$\\
\midrule
3  & 52 & 64 & 64\\
4  & 405 & 639 & 651\\
8  & 1900221 & 8014043 & 10690323\\
10 & 140594545 & 933959879 & 1540944687\\
13 & 94177770067 & 1190263273843 & 2861044841708\\
15 & 7383643986995 & 140457321606668 & 445909846722299\\
\bottomrule
\end{tabular}
\end{table}

\section{Numerical checks}\label{sec:checks}
Table~\ref{tab:tests} distinguishes the implementations used in
the exact checks. The three bond rules were tested with binary
output through order eight. The order-26 comparison used a
separate dense plane sweep. It checks the coefficients and the
error certificate. The reference programs use pruning and
fixed-capacity arithmetic caches. The space bounds refer to
the bit model of Theorem~\ref{main}.

\paragraph{Cross-checks of the algorithms.}
For the witness of Proposition~\ref{prop:fixedrank} with
$d=3,n=192$, direct enumeration of the $\binom84=70$ subfamilies
gave distinct ranks ranging from 0 to 12869. Appendix~\ref{app:pruned} compares
both stack conventions with independent planar counts.
Appendix~\ref{sec:period} checks the periodic construction
against a cycle basis on 25 box and spacing pairs.
Appendix~\ref{sec:cert} gives three exact computations of
\eqref{eq:cylsign}, tests \eqref{eq:cover} on finite covers and
checks \eqref{eq:lift} in 9216 rooted cases. Online Resource 1
includes two independent computations of the second cubic
certificate \eqref{eq:distance} and of the planar width
test \eqref{eq:widthtest}.

\paragraph{Normalized partition function.}
We tested both \Mean{} and \Budget{} against a separate site
sweep with triangular subtraction and the recurrence
$ng_n=\sum_{j=1}^n b_jg_{n-j}$. In dimensions $2,3,4$ the
cutoffs for \eqref{eq:siteproduct} were $8,6,4$.
All 42 binary records, including order zero, agreed.
With \Mean{} we also checked 126 direct residues at
$q=2,4,6,8,9,15$. The alternative shell product of
Appendix~\ref{app:sitecheck} reached orders $8,8,6$ with both
rules, giving 50 pairs and, with \Mean{}, 150 residues.
All 630 individual inverse coefficients tested against
integer division of series agreed. In three dimensions
$g_2=0$, $g_4=3$, $g_6=22$ and $g_8=192$.
The order-26 checks used dense tables.

\paragraph{Moment and derivative checks.}
Independent-set enumeration reproduced the cubic hard-core
coefficients \cite[Appendix~A1]{bp} through order 13. The product
\eqref{eq:intproduct} agreed with bond enumeration for $2\le d\le5$.
Appendix~\ref{sec:extra} gives the detailed tests.

\begin{table}[htb]
\centering\small
\caption{Simple cubic tests. The last column gives $b_N$ in the first
five rows and $g_N$ in the last. The two order-26 rows share the
same modular box polynomials. A separate integer sweep checks
both results in Appendix~\ref{app:sitecheck}.}
\label{tab:tests}
\begin{tabular}{@{}lrlr@{}}
\toprule
Implementation & $N$ & Comparison & Coefficient\\
\midrule
Ranked vertex counts to signed bits &4 & plaquettes &12\\
Binary bond output, all three rules &8 & site sweep &1500\\
Vertex sweep and transformed moments &10 & independent sets, bonds &19800\\
Recursive bond tables &16 & triangular subtraction &72236124\\
Dense sweep, two moduli &26 & $26a_{26}$ from \cite[Table~I]{af} &115377512914248\\
Dense product, two moduli &26 & integer inversion &4539862959852\\
\bottomrule
\end{tabular}
\end{table}

\paragraph{Dense plane sweep.}
The modular sweep tracks the odd vertices on the current plane.
Including an in-plane bond toggles both endpoints and raises the
degree by one. Outgoing edges are forced at precisely the odd sites.
The empty mask gives the free-box polynomial before transfer.
Masks are even and the black source count fixes degree parity.
At $N=26$ the largest array has $14\cdot2^{24}$ words ($1.75$ GiB
at 64 bits, $448$ MiB at 16 bits). Applying \eqref{eq:shell} and
\eqref{eq:derivative} to 86 sorted nonforest shapes gave
$115377512914248$ and $61923$ for $b_{26}$ modulo $2^{64}$ and
$65535$. At $\rho=13165/100000$ rational tangent addition gives
$C_3(\rho)\rho^{-26}<2.648\cdot10^{22}$. Twice this is below
the product of these coprime moduli, giving unique signed recovery.
All 13 even $a_n$ agree with \cite[Table~I]{af}, including
$a_{26}=4437596650548$ before the elementary correction.

\paragraph{A pressure certificate.} Take $d=3$, $t=1/32$, $\rho=13/100$ and $r=15838/100000$.
Rational tangent addition verifies $\rho<\rho_3$ and $r<R_3$.
Here $C_3(\rho)=81648726809/250259774397$. At order 16 the bounds
\eqref{eq:err} and \eqref{eq:ggtail} are below $1.29\times10^{-13}$
and $3.57\times10^{-14}$, respectively. At order 26 they are
below $5.33\times10^{-20}$ and $2.05\times10^{-21}$.
For each $x=1/2,t^2$ we sum $x^j/j$ for $1\le j\le100$.
The error in $-\log(1-x)$ is at most $x^{101}/(101(1-x))$.
Adding the two errors with weights $1,3/2$ to the smaller
series bound and the exact error of rounding the calculated
centre gives
\[
 \left|\psi_3(1/32)-0.69461562171604106772275\right|
 <2.06\times10^{-21}<2^{-68}.
\]
Independently, using 50 odd terms for each of
$2\operatorname{arctanh}(1/3)$ and
$3\operatorname{arctanh}(t^2/(2-t^2))$, with tail at $x$ bounded
by $x^{101}/(101(1-x^2))$ before scaling, gives a total error at
most $2.0502\cdot10^{-21}$ by rational arithmetic.

\section{Conclusion}\label{sec:conclusion}

For the zero-field simple cubic Ising model, the pressure
coefficients through order $N$ can be written as reduced fractions
in $\exp(O(N^{2/3}))\poly(N)$ bit operations using $O(N^{2/3})$
working bits in the same execution. The dominant scale is
$L\asymp N^{1/3}$. At smaller scales the area of a face limits
the number of crossing bonds. At larger scales the order of
the series limits the number occupied on a suitably chosen face.
Selecting one such face per configuration at each split makes
these estimates compatible with exact counting.

The same counting routine yields the normalized partition
function per site. The mixed difference of box logarithms
\cite[Lemma~C.1]{liDA} needs just $2^d$ factors at each order,
or $d+1$ distinct shapes by isotropy. At even order $N\ge6$,
shortening one base length by one in this formula misses
exactly $d-1$ rectangles. The shell formula can use more
factors but smaller boxes. Both approaches regenerate
digits from small residues without storing a list of coefficients.
The non-D-finiteness of the cubic normalized series \cite{liDA}
is compatible with the bound in Corollary~\ref{cor:site}.

For fixed $d\ge2$ the exponent is $1-1/d$. At fixed rational
$t$ with $|t|<R_d$, Corollary~\ref{cor:bits} gives the same
exponent in the number of bits of absolute precision requested
for the pressure. The zero-free disk controls the truncation
error. Generating exact coefficients needs no analyticity
assumption. We checked binary pressure records with all three
scalar bond rules through order eight. Two dense sweeps reproduced the known cubic series through
order 26. These tests check the coefficients independently of
the working-space analysis.

The vertex expansion distinguishes two kinds of modular input.
Finite-box counts modulo $q$ suffice for $b_n\bmod q$ even
when $\gcd(n,q)>1$. Formal moment coefficients modulo $q$ alone
can lose information needed for this recovery. The leading
moment coefficients $r_n(d)$ describe a hard-core gas. The
bound $\gamma_3>13$ in Theorem~\ref{thm:growth} concerns
their growth and implies no computational lower bound for $b_n$.

In the implementation of Proposition~\ref{prop:fixedrank},
the recursion for one coefficient of a single cubic-lattice
box polynomial can visit $\exp(\Omega(N^{2/3}))$ crossing sets.
Can the parity constraints on the two sides of a face be
imposed jointly at lower cost? Evaluating the sum of products in
Sect.~\ref{sec:join} without listing the crossing sets remains
a possible route to $\exp(O(\sqrt N))\poly(N)$ or polynomial
time for the complete cubic series.

\section*{Statements and Declarations}
\paragraph{Data and code availability.}
Resource (\texttt{ESM\_18.zip}, available upon request by emailing the author) contains the source code,
input parameters, reference outputs and integer certificates.
Its README gives commands for checking the data, testing the
manuscript tables and rerunning both order-26 sweeps.
The comparison data are from \cite[Table~I]{af} and
\cite[Appendix~A1]{bp}.

\paragraph{Use of generative AI.}
The author employed ChatGPT‑6.3 to assist with literature searches, mathematical derivations, manuscript preparation, figure scripts, and computational verification workflows. GLM‑5.4 was used to check the mathematical derivations and numerical codes.

\clearpage
\appendix
\makeatletter
\def\appendixsectionprefix{Appendix\space}
\renewcommand{\@seccntformat}[1]{\csname appendix#1prefix\endcsname\csname the#1\endcsname\quad}
\makeatother
\numberwithin{equation}{section}
\renewcommand{\theHequation}{app.\thesection.\arabic{equation}}

\section{Planar enumeration with complete label loops}\label{app:complete}
Let $N$ denote the requested prefix and $n\le N$ the current
root cutoff. A free rectangular box has side lengths in vertices.
Let $L$ be the longest side, taking the first in case of equality.
At $L\ge2$ the possible cuts are between slices $j,j+1$ on this
axis. Start with
\[
 I=[\lceil L/3\rceil,\lfloor2L/3\rfloor]\cap\Z,
 \qquad p_0=\lceil\sqrt n\rceil,\quad p=\min(p_0,|I|).
\]
Keep the first $p$ planes of $I$. A configuration of at most
$n$ bonds has at least one plane of load at most $\lfloor n/p\rfloor$.
\First{} uses the first such plane. A proposal checks that cap
on the crossing set and requires strict excess at every earlier
plane. We call these earlier plane indicators the new rows $W$.
They record counts of occupied bonds, including for children
whose own parity source is nonempty.

\paragraph{Scalar call.}
At a box $D$ with prescribed odd-degree set $S$, internal degree
$m$ and target $u$ for inherited rows $R$, let $\Entry$ count all
solutions (or their residue modulo $q\ge2$). The root has no
mark, no source and no rows. Admissible crossings $A$ have
$|A|\le\min(m,\lfloor n/p\rfloor)$. Write $D_1,D_2$ for the
left and right children, respectively, $H=(W,R)$,
$S_b=(S\triangle\partial A)\cap D_b$ and $z=H(A)$.
Child degrees and targets satisfy
\[
 i+h=m-|A|,\quad (x+y+z)_R=u,\quad
 (x+y+z)_t>\lfloor n/p\rfloor\quad(t\in W).
\]
For each cut and $A$, discard $|S_1|+|S_2|>2(m-|A|)$.
In the literal loop try both label vectors in $[0,n]^{|H|}$
for every nonnegative degree split. After the displayed tests,
call the left child first. Only a nonzero answer invokes the
right child. Accumulate the product. At entry reject odd source
size or $|S|>2m$. A single site or degree zero accepts just the
empty set with zero targets and empty source. The unique cut,
source rule and additivity give a bijection for a completed join,
as in Proposition~\ref{prop:correct}. There is no graph cache.

The evaluation order and allowed root shortcuts are exactly
those of Sect.~\ref{sec:2dlower}. The space lower bounds for
\Bits{} assume that every pending lexicographic rank of
Sect.~\ref{sec:rank} remains on the stack.

\paragraph{General upper bound.}
With $\lambda=\log(n+2)$ each of the $O(\lambda)$ levels adds
at most $p_0-1$ rows. A literal pair loop contributes
$O(\sqrt n\,\lambda^2)$ to the logarithm of its branching number
per level. At a shortened list, at most $\sqrt n$ crossings
among $O(n)$ positions contribute $O(\sqrt n\,\lambda)$.
For a full list the bound in Lemma~\ref{lem:entropy} applies.
Multiply the branching bounds on a path. To see that the maximum
such product controls the number of leaves, split unit mass equally
among the child slots at each node, including a dummy leaf for
any unused slot. Each leaf receives at least the reciprocal of
the maximum product. The logarithm of total time is therefore
$O(\sqrt N\log^3(N+2))$ including the outer subroutines of Sect.~\ref{sec:cost}.
The same expression bounds the full \Bits{} stack in bits, as in
Eq.~\eqref{eq:costfirst}.

\begin{proof}[Proof of Proposition~\ref{prop:first}]
Take vertex lengths $\lceil n/4\rceil+1,\lfloor n/4\rfloor+1$
and put $p=\lceil\sqrt n\rceil$, $s=\lfloor n/p\rfloor$,
$h=\lfloor s/2\rfloor$. The list is shortened. From
$u=\Theta(n)$ disjoint consecutive transverse pairs on the
first plane choose $h$ and put a unit square across each.
Their load $2h$ passes the cap. Strictly before the incident
slices there are $\Theta(n^2)$ disjoint square sites. Fill the
remaining $n-4h$ edges there, first reserving a six-edge rectangle
if the remainder is two modulo four. The crossing sets distinguish
$\binom uh\ge(u/h)^h$ choices, proving the first assertion.

For the literal loop choose the last retained plane and descend
left for $a=\lfloor(\log_3 n)/4\rfloor$ steps, keeping degree $n$
on the left, degree zero on the right and $A=\varnothing$.
Both lengths stay $\Omega(n^{3/4})$ by balance, so the list
size remains $p$. At step $j=1,\ldots,a$ assign each of the
$j(p-1)$ left labels independently from
\[
 I_j=\{s+1+(a-j)w,\ldots,s+(a-j+1)w\},\qquad
 w=\lfloor(n-s)/a\rfloor.
\]
Use zero right labels on new rows and inherited target minus
left label on old ones. The previous interval is strictly higher,
so all entries lie in $[0,n]$. The new lower tests and inherited
equalities hold. A positive right label is impossible at degree
zero, but the left call is made before that is checked. Hence
there are at least $w^{(p-1)a(a+1)/2}$ left histories, including
recomputations. Its logarithm is $\Omega(\sqrt n\log^3 n)$.
Equation \eqref{eq:costfirst} gives the upper bound.
\end{proof}

\section{Interval and joint pruning at all planar depths}\label{app:pruned}
For a row $w$, set $w_-=\min(0,\min w)$, $w_+=\max(0,\max w)$,
with both zero on an edgeless box. Let $M_-,M_+$ count negative
and positive edges in the child. At degree $i$ the sum belongs to
$[w_-\min(i,M_-),w_+\min(i,M_+)]$, found by a box scan. For
\First{} this is $[0,\min(i,M_+)]$. Reject out-of-range targets.
Before a child call check both children for even source size at most
twice the degree, degree at most edge capacity, and no positive
degree below four with empty source. Also require degree parity to
equal the parity of the source count on one colour, by summing
occupied degrees over that colour.

In place of the full pair loop, \textsc{RangePairs} works with row
\emph{indices}, even for coincident planes (Appendix~\ref{alg:planar}).
For inherited row $r$ put $v_r=u_r-z_{|W|+r}$ since $H=(W,R)$.
Write $v=v_r$ for this coordinate.
With original child intervals $X$ and $Y$, enumerate the left
value in $X\cap(v-Y)$ and take $y=v-x$. For a new row with
$X=[a,b]$, $Y=[c,e]$, subtract its crossing shift from the
threshold to get $f$. For $x+y\le f$ restrict $x\le f-c$ and
$y\le f-a$. For $x+y>f$ restrict $x>f-e$ and $y>f-b$. Discard
empty intervals and test each remaining pair against the original
comparisons.

Each inherited right value is forced. Projecting an inequality
uses the most favourable opposite endpoint. The final check
enforces the actual inequality. Every feasible pair is therefore
retained once. This procedure tests each row separately.

\paragraph{Restricting the stored rows.}
We implement the two stacks of Sect.~\ref{sec:interval} as follows.
The parent retains its loop state. Use global vertex intervals
$[l_a,r_a)$ and let $(a,j)$ denote the plane between $j-1,j$.

The full stack retains every coordinate. The restricted stack
retains a row exactly when $l_a<j<r_a$ in the child, rejecting
any nonzero target on a discarded row.
The target check is automatic for yielded pairs. A zero restriction
stays zero at every descendant. Removing such a coordinate merely
removes a radix of one, preserving the traversal and all answers.

\paragraph{Testing both budgets at every planar split.}
For \First{} write $n$ for the root cutoff, $p_0=\lceil\sqrt n\rceil$
and $s=\lfloor n/p_0\rfloor$. This $s$ is a common lower bound for the local cap
$\lfloor n/p\rfloor$. The tests passed to \textsc{RangePairs}
use the actual local cap. Compute the full shift $z=H(A)$ and
apply the source and degree tests to both children before
generating pairs. When the joint test is enabled, discard a pair
if $\sum_t x_t>i$ or $\sum_t y_t>h$ before either descent.
For the surviving pairs call the left child first and call the
right child only for a nonzero left count.
\begin{proof}[Proof of Proposition~\ref{prop:range}]
We first bound the number of active rows geometrically. Then
we prove two claims, one for actual even graphs and one for
the recursion tree, including unsuccessful calls.

\smallskip\noindent\emph{Active planes with either test.}
Track each axis separately. A plane is active if it contains an
internal bond of the current box. While the length $L>3p_0$,
at most one batch of previously introduced planes on this axis
is active, all at local positions at least $L-p_0+1$.
Indeed other-axis cuts do not move these positions. A cut
$j\le2L/3<L-p_0+1$ puts old active planes wholly on the right
and the at most $p_0-1$ new earlier planes on the left. The
positions are at least $(L-j)-p_0+1$ on the right and
$j-p_0+1$ on the left, as required. This proves the invariant
from an initially empty list, including the transition to a short
interval. Once $L\le3p_0$, all subsequent additions on that
axis total at most $L\sum_{j\ge0}(2/3)^j=O(p_0)$.

\smallskip\noindent\emph{Necessary conditions for a coincidence.}
At a split of longest length $L$ let $a=\lceil L/3\rceil$,
$b=L-a=\lfloor2L/3\rfloor$ and $p=\min(p_0,b-a+1)$.
If a new row is required ($W\ne\varnothing$), even a tentative
pair passing \textsc{RangePairs} needs a plane with capacity
strictly greater than $\lfloor n/p\rfloor$. Indeed each new
plane lies entirely in the left child. Its capacity is at most
$L$ in two dimensions. Thus
\begin{equation}\label{eq:capacity}
 n<Lp\le b^2+b-a(a-1)\le b^2+2 ,
\end{equation}
since $b\le2a$ and $a(3-a)\le2$.

Suppose an active old row and a new row refer to the same
plane at local position $k$. The old batch covers every
position $k,\ldots,L-1$. To see this, at its creation the
batch ran up to the plane immediately preceding the chosen
cut. Any descendant retaining the row at $k$ must lie in
the left child of that cut. Its upper endpoint can only move inward.
All these intervening planes are still active. The new batch
covers $a,\ldots,k$. Thus the batches include at least $b=L-a$
distinct planes and at least $b+1$ row occurrences.

\smallskip\noindent\emph{Claim 1. The joint test preserves every
root configuration.}
Follow the canonical decomposition of a fixed even root set
of at most $n$ bonds. Assume a first coincidence of a new and
an active inherited plane. Each of the $b$ distinct parallel
planes just identified carried at least $s+1$ occupied bonds
when it was first monitored, since its own cap was at least $s$. These
bonds remain part of the same root set, even if a later cut
removes some of them from the current box. Distinct parallel
planes account for disjoint bonds. Moreover every edge of a
finite even graph belongs to a cycle, and a cycle using one
axis of a free rectangle must use at least two bonds along
the other axis. Thus
\[
 n\ge b(s+1)+2 .
\]
Since $p_0(s+1)>n$, this forces $b<p_0$. Also
$n\ge(p_0-1)^2+1$ implies $s+1\ge p_0-1\ge b$.
It follows that $n\ge b^2+2$, contradicting \eqref{eq:capacity}.
No first coincidence is possible. Different axes use disjoint
bonds, and an inactive row stays inactive. Consequently the
monitored bonds in either child are disjoint and their total
load cannot exceed the child's degree. Each genuine decomposition
survives both tests. Conversely an accepted completed join still
satisfies all original constraints. This proves equality of
the integer counts at the root. Reduction modulo $q$ and
skipping a product with zero left factor preserve that equality.

\smallskip\noindent\emph{Claim 2. The joint test bounds the total
number of rows introduced on any accepted path.}
A partial call need not extend to an even root set. For its
degree $m$ and inherited targets $u$ put $P=m-\sum_t u_t$.
Let $c$ count all rows introduced at previous accepted splits
on this path, including rows since discarded. We prove
\[
 P\ge0,\qquad P+c(s+1)\le n,\qquad
 \text{the active inherited planes are distinct}.
\]
At the root $c=0$ and $P=m\le n$. Assume the invariant at
the parent. If the next cut equals an old plane it can have
nonzero shift. Distinctness of active inherited planes gives
$\sum z_R\le |A|$, and $z_W=0$ since new planes precede the cut.
For $w=|W|$ and $P_1=i-\sum_t x_t$, $P_2=h-\sum_t y_t$,
additivity and the strict tests give
\[
 P_1+P_2=P-|A|+\sum z_R-\sum_{t\in W}(x_t+y_t)
 \le P-w(s+1).
\]
The joint test checks \emph{both} $P_1,P_2\ge0$ before the
left call. Hence $P_j+(c+w)(s+1)\le n$ for either child $j$,
even if that child returns zero. Discarding zero targets
does not change its budget. In particular $c+w\le n/(s+1)<p_0$.
A first coincidence would require $c+w\ge b+1$, whereas
\eqref{eq:capacity} gives $p_0\le b+1$. Thus distinctness
also propagates. This proves the invariant without assuming
that the guesses have a realization.

A temporary batch awaiting its test adds at most $p_0-1$
rows. Full copies with the joint test therefore require
$O(p_0\log(n+2))$ bits per frame and $O(\sqrt n\log^2(n+2))$
bits in total, including the ranks by Sect.~\ref{sec:rank}.

\smallskip\noindent\emph{Time upper bound.} Inactive coordinates have a single value or fail immediately.
Each of the $O(p_0)$ remaining coordinates takes at most $n+1$
values. Charge every mixed-radix tuple attempted, including
those that fail the final comparisons before a pair is returned. A shortened list permits at most $\sqrt n$ crossings
out of $O(n)$ positions, and a full list satisfies
Lemma~\ref{lem:entropy}. Each level therefore contributes
$O(\sqrt n\log(n+2))$ to the logarithm of the branching bound.
The mass argument of Lemma~\ref{lem:tree} over $O(\log(n+2))$
levels gives the upper bound, including the smaller outer costs.

\emph{Lower bound by compatible configurations.}
Take $n=2\lfloor N/2\rfloor$ and the outer box of
Proposition~\ref{prop:first} at cutoff $n$. The request for the
coefficient at degree $n$ is made in \Res{} even when $n$ is zero
modulo the working modulus. Put
\[
 a=\lfloor(\log_3 n)/4\rfloor,\qquad
 s=\lfloor n/p_0\rfloor,\qquad h=\lfloor s/2\rfloor .
\]
For $a$ steps take the first candidate and descend left. Both
lengths throughout are $\Omega(n^{3/4})$ since each length was
initially $\Theta(n)$ and can decrease by at most a factor of
three at each step. All lists have size $p_0$ for large $n$.

At step $i$ let $m_i$ be the transverse length. Use zero-based
transverse coordinates and form disjoint consecutive pairs in
$[\lceil3m_i/4\rceil,\lfloor7m_i/8\rfloor)$. There are
$u_i=\Theta(m_i)$ pairs. Choose any $h$ and place a unit square
across the first candidate for each pair. Its two transverse
vertices on either slice occupy the chosen pair. The new crossing
load is $2h\le s$.

To check compatibility, the part left over from one step in
the next box consists of transverse edges on the high end slice
of the split axis. The new squares avoid the high ends of both
axes. At the next split the old edges lie entirely in the right
child. For a repeated axis they are on its high end slice, and
for the other axis their transverse coordinates are at least
$3m_i/4$. They cannot cross the next first candidate. All later
squares are internal to the successive left boxes. Thus no two
batches intersect and no later insertion changes an earlier load.

The construction uses $4ah=o(n)$ edges. Fill the remaining
$n-4ah$ edges in the low-coordinate half of each direction of the
deepest box. This rectangle contains $\Omega(n^{3/2})$ disjoint
unit-square sites. If the remainder is two modulo four, first
reserve a corner for a six-edge rectangle. For large $n$ the
remaining budget is nonnegative and divisible by four. This
padding avoids the last residual edges and all earlier cuts.

Every choice gives an even root set of exactly the requested
degree. Restricting that set supplies valid child sources, degrees
and labels at each step, so all stated tests pass. The first plane
has no earlier monitors. In particular every joint budget passes
since the restrictions realize the requested labels. For each distinct choice the loop makes
the left call before the modular test of its return value. If
two histories reach an identical later state the procedure still
recomputes it. The number of left-call histories of length $a$
is at least
\[
 \prod_{i=1}^a\binom{u_i}{h}
 \ge\prod_{i=1}^a (u_i/h)^h
 =\exp(\Omega(\sqrt n\log^2 n)),
\]
since $u_i/h=\Omega(n^{1/4})$, $h=\Theta(\sqrt n)$ and
$a=\Theta(\log n)$. This proves the lower bound for the prefix.

\emph{Restricted stack and common rank lower bound.}
The active-plane bound gives $O(p_0)$ rows per frame, each with
a constant number of $O(\log n)$-bit fields. The depth and the
rank estimate for shortened levels give the upper bound in
\eqref{eq:rangestacks}, including mixed counters and a decoding
area. For the lower bound choose at each step the largest ordinary
rank among the $\binom{u_i}h$ admissible sets just constructed.
All choices coexist on one path, since the boxes and $h$ are
independent of those choices. The deepest left call retains at least
$\sum_i\lfloor\log_2\binom{u_i}h\rfloor
=\Omega(\sqrt n\log^2 n)$ rank bits. This uses the requirement
that ancestor ranks stay resident. This argument applies
to both stacks with either setting of the joint test.

\emph{Full stack without the joint test.}
The upper bound is \eqref{eq:costfirst}. We exhibit a different
path to show why the inactive slots matter. In the same outer box
take the \emph{last} retained candidate for $a$ steps, always
entering the left child with $A=\varnothing$. All sources stay
empty. Put $b=2(\lfloor s/2\rfloor+1)$, the least even integer
strictly above $s$. Give the right child degree $b$ and the left
child the remaining degree. Both degrees are even and at least four
for large $n$, as $ab=o(n)$. Both children have lengths
$\Omega(n^{3/4})$ and ample edge capacity.

Set the new row pairs to $(b,0)$ and all inherited pairs to
$(0,u_t)$ for inherited target $u_t$. New planes are internal to
the left and have capacity $\Omega(n^{3/4})$ each. Nonzero old
targets come only from the preceding split. If the axis repeats,
these planes lie strictly inside the right child by the high-end
invariant. If the axis changes, every such plane intersects the
right child in $\Omega(n^{3/4})$ edges. Thus its individual capacity
is at least $b$. Each row passes its interval test and the equality or
inequality on its two child values. Thus the left call occurs
even if its answer vanishes. For example at $n=531442$ the first
left child would need $729\cdot730=532170$ bonds on disjoint
planes with only $530712$ available. The joint test rejects it.
At the deepest call without this check the suspended lists contain at least
$(p_0-1)\sum_{i=1}^{a}i$ slots, each of the stipulated width.
This proves the remaining lower bound.
\end{proof}

\subsection{Path and count tests}
Consider a $6\times4$ box in zero-based coordinates, $n=8$,
and the boundaries of the two unit squares with lower left
corners $(1,0)$ and $(1,2)$. Write $x=j$ for the cut between
columns $j-1,j$. The candidate loads at $x=2,3,4$ are $4,0,0$,
so the cap two selects $x=3$ and makes $x=2$ an inherited row.
Follow the left child, split at $y=2$, and take the lower child.
Its $3\times2$ box first splits at $x=1$. In the right
$2\times2$ child the selected cut is $x=2$, shifting the inherited
row by two. No new monitored row is created there.
The nonzero inherited shifts below test exactly this distinction.
The comparison programs that enumerate complete configurations
test true paths. The induction on $P$ above also controls accepted
guesses without a realization.

For nine planar box and cutoff pairs the two rowwise stacks
agreed with exhaustive counts in 186 paired queries modulo
$2,15,101$. At $9\times3$, cutoff five modulo 15, each made
173 calls. Total inherited row occurrences fell from 75 to 41.
A split square checked both sourced forests. We also enumerated
7425 integer interval projections.

An independent edge frontier verified 192 queries with the test
limited to $L>3p_0$, and 396 queries comparing rowwise, early
and all-level pruning (both stacks for the last). For $12\times4$,
cutoff six modulo 101, early pruning gave 1372 calls versus
1405 without it and 1276 at all levels. Across the 396 full-stack
all-level queries, 1539 pairs were rejected and 222 accepted pairs
had nonzero inherited shift. Separately we generated every nonempty
even set in boxes $3\times5,4\times5,5\times5,8\times3$ by
plaquette symmetric differences at cutoffs $|F|,|F|+1$
(172536 instances). Including seeded samples and strips, we checked
disjoint active rows and both budgets at 3209333 nonempty splits.

At $n=531442$ two even sets had three successive first cuts of
load 728 and resident rank lengths $6510+5351+5351$ bits.
The separate last-candidate path passed the marginal tests with
4374 row slots. These counts refer to the constructed paths and their
prescribed slots. They do not measure machine memory.

A further independent program, \texttt{joint\_audit.py}, used
the face boundaries of a planar rectangle as a binary cycle
basis. Independence follows by looking at the exposed edge in
the first nonempty row of selected faces. Their number is
$|E|-|V|+1$, the dimension of the cycle space of a connected
rectangle. Thus a Gray-code traversal of face subsets generates
each even graph once. For each nonempty graph $F$ we used
$n=|F|$ and $|F|+2$. On the four rectangles $4\times4$,
$6\times4$, $7\times3$ and $9\times3$, this gives
$2\sum_{j\in\{9,15,12,16\}}(2^j-1)=205816$ root queries.
The traversal tracked the actual edge sets and global plane
positions. It found 3664768 nonempty splits, with 12 nonzero
shifts on selected old planes and no old--new row coincidence.
These are counts for this test only.

\section{A single periodic grid of cuts}\label{sec:period}
The algorithm of Sect.~\ref{sec:compare} uses the periodic
geometry of Zbarsky
\cite{zb} and a fixed-budget bisection on classes. A finite box
has lower coordinate zero in each direction. A bond from $x$
to $x+e_j$ is in class $x_j\bmod k$. In particular the union of
the chosen class is removed simultaneously in all directions.
Coordinates in direction $j$ belonging to the same cell have
the same value of $\lfloor(x_j+k-1-r)/k\rfloor$. A change in
this value occurs exactly on a bond of class $r$.

For each class $r$, the path to $r$ bisects the interval of
classes using \eqref{eq:budget} with $p=k$. For each choice of
$A\subseteq C_r$ with $|A|\le\lfloor N/k\rfloor$, initialize a
unit table at $(|A|,W(A))$ and convolve it with the tables of all
cells, truncating the total degree at $N$. Apply the path tests
after the last convolution (Appendix~\ref{alg:grid}).

Since two bonds of a periodic class can share a vertex, combine
endpoints on different faces by symmetric difference.
The unit table has value one at its stated key and zero elsewhere.
Convolution adds degrees and row labels and multiplies counts.
In a cell, start with zero degree, zero labels and empty parity
set $B$. At $x$, for each edge to a later vertex $y$, either leave
the entry unchanged or add one to its degree, add the edge labels
and toggle $x,y$ in $B$. Discard degrees above $N-|A|$. Check the
parity of $x$ against the prescribed source and remove $x$ from
the surviving keys, adding counts at equal keys.
After the decisions at $x$ all incident bonds in the cell have
been decided. This proves the transition by induction and shows
that the final parity key is empty. The class tests in the parent
use the complete configuration, so the same induction as for
\Budget{} gives exactly one accepted class, including for the
empty graph. In particular the collapsed cells cannot be treated
as independent before retaining their additive statistics.

\paragraph{Independent comparison.}
The oracle in \texttt{single\_scale.py} chooses a spanning tree,
forms the unique fundamental cycle for each chord, and visits
all binary sums of these cycles. Subtracting the cycles of the
chords in an even graph leaves an even subgraph of a tree,
necessarily empty. This proves existence and uniqueness. The two algorithms
agreed coefficient by coefficient at all spacings below.
Across the 25 pairs there were 21152 attempts at crossing sets,
including rejected ones.
\begin{center}\small
\begin{tabular}{@{}lrrl@{}}
\toprule
Vertex lengths & $N$ & $k$ & Even coefficients from degree zero\\
\midrule
$3\times4$ &10& $1$--$5$ & $1,0,6,7,20,21$\\
$4\times5$ &8& $2$--$6$ & $1,0,12,17,89$\\
$2^3$ &10& $1$--$5$ & $1,0,6,16,9,0$\\
$2\times3\times3$ &7& $2$--$6$ & $1,0,20,78$\\
$2^4$ &6& $2$--$6$ & $1,0,24,128$\\
\bottomrule
\end{tabular}
\end{center}
All odd coefficients vanish. The powers in the first column
denote cubes in the indicated dimensions. This code stores full
tables and is independent of the proof of the main space bound.

\section{Integer certificates for the growth bounds}\label{sec:cert}

\subsection{Finite graphs for the growth and width estimates}\label{sec:cyl}
Let $\mathcal S$ be the family of independent sets of
$C_5\mathbin{\square} C_5$, including the empty set.
Fix $(p,q)=(13,1)$. For $S\in\mathcal S$ define $F_0(S)=\mathbf1_{S=\varnothing}$ and
\begin{equation}\label{eq:cyltransfer}
 F_h(S)=(-q)^{|S|}p^{25-|S|}
     \sum_{\substack{T\in\mathcal S\\T\cap S=\varnothing}} F_{h-1}(T),
 \qquad Z_h=\sum_{S\in\mathcal S}F_h(S).
\end{equation}
Two successive layers are compatible exactly when their masks
are disjoint. A site contributes $p$ if vacant and $-q$ if occupied.
Induction on $h$ shows that $F_h(S)$ sums the weights of all
independent sets with final mask $S$. With free ends there is
no constraint joining the last layer to the first. A set of size
$j$ has weight $p^{25h-j}(-q)^j$, so
$Z_h=p^{25h}I_{H_h}(-q/p)$.

\paragraph{Reproducible integer calculation.}
The site sweep in Appendix~\ref{alg:cert} generates the masks
as it proceeds. Number a site $i=5y+x$ within a layer,
with $0\le x,y<5$. Let $D_i$ be the bit mask of its horizontal
neighbours with smaller indices, taking coordinates modulo five.
Start with weight one at the empty mask. At each site, send
$p$ times the old weight to the mask with bit $i$ cleared.
If bit $i$ and all bits in $D_i$ were clear, also send the
old weight multiplied by $-q$ to the mask with bit $i$ set.
Sum equal keys and record the total after each complete layer.
Before a step the bits with indices smaller than $i$ describe
the current layer. The others describe the previous one, with
zero bits below the first layer. The test therefore checks the
vertical bond below $i$ and every earlier neighbour in its own
layer, including wrap edges. Each bond is checked at its later
endpoint. Clearing or setting bit $i$ preserves this invariant.
The sweep therefore evaluates \eqref{eq:cyltransfer}.
The largest dictionary contains $67621$ keys.

The first $17$ totals are positive and $Z_{18}<0$.
The signed integer $Z_{18}$ has $474$ digits in magnitude.
Inequality~\eqref{eq:cylsign} compares it with two integer
endpoints. As each five-cycle contains at most two occupied
sites, each layer has at least 15 vacant sites. In particular
$13^{15h}$ divides $Z_h$, a useful check at every height.

\paragraph{Two independent layer implementations.}
The first forms masks from five cyclic independent rows, imposing
disjointness also between the first and last rows. For any vector $f$
the sum over disjoint masks is
\[
 \sum_{T\cap S=\varnothing} f(T)=
 \sum_{U\subseteq S}(-1)^{|U|}
       \sum_{T\supseteq U} f(T),\qquad S,T\in\mathcal S .
\]
Indeed the weight of $f(T)$ is $(1-1)^{|S\cap T|}$ with $0^0=1$.
For each bit in turn, add the entry of every mask containing it
to the entry with that bit removed. This gives the inner sums,
since $\mathcal S$ is closed under subsets. Apply the signs and
reverse the direction of each addition to obtain the outer sums.

The second algorithm branches on deleting a vertex or including it and
removing its closed neighbourhood. It groups the resulting
$25531$ masks into $188$ orbits under translations and square
symmetries. For a representative $S$ and an orbit $O$ count
the masks $T\in O$ disjoint from $S$ by direct intersection.
The recurrence preserves a common value per mask within an orbit.
Multiply this value by the orbit size only in the final sum
over masks. Both layer algorithms and the site calculation give identical
integers at each of the $18$ heights. The full totals appear
in \texttt{logs/cylinder\_check.txt}.

\paragraph{An independent graph with 390 vertices.}
In this paragraph $G_h$ denotes a graph. For $h\ge1$ take vertices
$0,\ldots,h-1$ and join two if their absolute difference belongs
to $J=\{7,15,17\}$.
The map
\[
 \pi(x,y,z)=7x+15y+17z
\]
from the subgraph of $\Z^3$ induced by $0\le\pi<h$ onto $G_h$
is a covering. Indeed $(-2i,i,0)$ maps to $i$. The six neighbours
in the full lattice give the six distinct increments $\pm7,\pm15,\pm17$.
Restricting the image to the interval removes precisely the
forbidden increments, also at the ends. By \eqref{eq:cover} and
induced monotonicity, $D_{G_h}\preceq h(\mathcal R_3-1)$.

For an integer evaluation, visit the interval in increasing order.
Start with weight one at mask zero. The low bit of a 17-bit mask
is the most recent occupation, with missing past sites vacant.
Shift left once, discarding the high bit. For a vacant vertex add
13 times the old weight to the shifted mask. For an occupied
vertex subtract the old weight at the shifted mask with low bit
set, provided bits $6,14,16$ of the \emph{old} mask were clear.
This tests precisely the possible earlier neighbours. Summing
equal masks partitions the choices by their last 17 sites, so
the total at step $h$ is $13^h I_{G_h}(-1/13)$. We obtain
\begin{equation}\label{eq:distance}
 -205\cdot10^{407}<13^{390}I_{G_{390}}(-1/13)<-204\cdot10^{407}.
\end{equation}
The same pole argument as for \eqref{eq:cylsign} gives $\gamma_3>13$.

A second recursion keeps the set of prohibited future sites,
initially empty. At site $i$, the vacant branch removes $i$
and multiplies by 13. The occupied branch is allowed only
when $i$ is absent. It inserts $\{i+j:j\in J,\ i+j<390\}$
and multiplies by $-1$. This set records exactly the future
neighbours of earlier occupied sites. Each prefix counts all
independent sets on that prefix since later sites may all be
left vacant. The two recursions in \texttt{distance\_graph.py}
agree at all 390 lengths, with peak dictionary sizes 7209 and
2262, respectively. The full signed value in
\eqref{eq:distance} appears in \texttt{logs/distance\_graph.txt}.

\paragraph{Why the moment lists need their own width.}
For $H=C_8\square L_{24}$, reduction modulo eight along the
infinite strip $\Z\square L_{24}$ is a covering. The strip is
induced in $\Z^2$. Put $F=I_H(-s)=\sum_i f_i s^i$ and
$D_j=[s^j](-sF'/F)$. As in \eqref{eq:coverpressure},
$D_j\le192\,r_j(2)$ for $j\ge1$.
Each row has 47 independent masks, obtained by testing all eight
adjacent pairs, including the wrap pair, in the 256 possible masks.
Each mask has size at most four. Apply \eqref{eq:cyltransfer}
on these masks with weight $(-s)^{|S|}$ for each row $S$.
After 24 rows this gives $F$ of degree at most 96.
Set $f_j=0$ above that degree. Multiplication by $F$ gives
\[
 D_j=-j f_j-\sum_{i=1}^{j-1} f_iD_{j-i}.
\]
Integer evaluation of this recurrence through $j=239$ gives
\begin{equation}\label{eq:widthtest}
 \left\lfloor\frac{1000D_{239}}{192\cdot2^{720}}\right\rfloor=1026 .
\end{equation}
Thus $r_{239}(2)>2^{720}$. In fact at least 722 bits are needed
with a sign bit. For $d=2$ and $N=239$ the sufficient width
in Sect.~\ref{sec:vbit} is 4310. The obstruction concerns
the signed output word even if the product of the chosen
moduli happens to be much larger than $2^{720}$. This lower
bound on one entry does not locate the first failing order.

As a second check, \texttt{moment\_width.py} visits
one site at a time, packing unsigned coefficients in base
$2^{193}$. It tests the previous row, the previous site within
a row and the wrap edge at each row end. The partial count
never exceeds $2^{192}$, so no carry occurs. Restore the
alternating signs after extracting the coefficients. To check
\eqref{eq:widthtest} directly, start from $P=-sF'$ and $Q=F$.
For a requested coefficient of index $j$ in $P/Q$, multiply
both by $Q(-s)$. The new denominator is even. Keep only the
powers congruent to $j$ modulo two in the numerator, drop
one factor $s$ there if $j$ is odd, and replace $s^2$ by $s$
in both polynomials. The index becomes $\lfloor j/2\rfloor$,
and the new denominator still has constant term one.
Iteration to index zero gives the same integer $D_{239}$.
Both $F$ and $D_{239}$ are recorded in \texttt{logs/moment\_width.txt}.

\paragraph{A test of the covering direction.}
For $m=3,4,5$ and $k=1,2$ use the projections
$C_{2m}\mathbin{\square} L_k\to C_m\mathbin{\square} L_k$ modulo $m$. For every
induced base graph and every root in it, take the full inverse
image and one lift of the root. Enumerating independent sets
and dividing the two polynomials in \eqref{eq:ratio} directly
verified \eqref{eq:cover} through degree 12 in all
$\sum_{m,k}mk\,2^{mk-1}=6460$ cases. In $906$ cases there was
a strict inequality in at least one coefficient. The infinite
cover used in the theorem is justified by the induction in
Sect.~\ref{sec:growth}.

\subsection{A separate planar bound from the half-space comparison}
Here $s$ again denotes the negative of the hard-core activity.
The following proof of $\gamma_3>12.5$ uses
\eqref{eq:lift} and finite planar coefficients independently of
the cylinder calculation.
Use $P_{23}(x)=\sum_{j=0}^{23}r_j(2)x^j$.
Let $I_{w,h}$ be the independence polynomial of a rectangle
with vertex sides $w,h$. The marked connected-support inversion
of \eqref{eq:vshell} gives
\begin{equation}\label{eq:plane23}
 P_{23}(s)\equiv 1+
 \sum_{\substack{w,h\ge1\\0\le j=24-w-h\le3}}
 (-1)^j\binom3j
 \left(-s\frac{d}{ds}\log I_{w,h}(-s)\right)
 \pmod {s^{24}} .
\end{equation}
Indeed for independent sets a connected activity support of order
$n$ still spans at most $n-1$ steps, hence its smallest rectangle
has $w+h\le n+1$. The minus sign follows from
\eqref{eq:top}. The next two calculations use widths at most 12
after exchanging axes. A third uses four larger rectangles.

At $x_0=21149/200000$ set
$u=P'_{23}(x_0)$, $v=P_{23}(x_0)-x_0u$.
The integer calculation below gives
\begin{equation}\label{eq:tangent}
 \left\lfloor10^6(u-25/2)\right\rfloor=969,\qquad
 \left\lfloor10^6v\right\rfloor=96 .
\end{equation}
Both floors can be evaluated with the common denominator $200000^{23}$.
Since $P_{23}$ is convex on $[0,\infty)$, it lies above
$ux+v$ there. For $0<s<1/\gamma_3$, \eqref{eq:lift} ensures
$1\le B(s)<\infty$. Coefficientwise comparison with the
\emph{finite} polynomial now gives
\[
 B(s)\ge P_{23}(sB(s))\ge usB(s)+v.
\]
Thus $1/s\ge u+v/(sB(s))>u$ throughout that interval.
Letting $s$ increase to the radius yields $\gamma_3\ge u>25/2$.
This argument never evaluates an infinite series at its radius.

\subsection{Independent rectangle calculations}\label{app:rect}

Use $M=23$. At order $i$ a connected support occupies a
rectangle with sum of vertex side lengths at most $i+1$.
In the row calculation of Appendix~\ref{alg:cert},
$F=I_{w,h}(-s)$, where $I$ is the
independent-set polynomial. The vectors $C$ and $A$ are indexed
from zero to $M$. A subscript on $F$ denotes coefficient extraction.

Process rectangles by increasing $w+h\le M+1$. Start with unit
weight at the empty row. At each new independent mask $S$, multiply
the sum over disjoint predecessor masks by $(-s)^{|S|}$ and
truncate through degree $M$. Sum the last row to get $F$.

Horizontal independence excludes adjacent occupied sites in a
row. Disjointness of two successive masks excludes precisely
the vertical contacts, so induction on the rows gives the
independence polynomial at $-s$. The recurrence for $C$ follows
by multiplying $C=-sF'/F$ by $F$. The
implementation in \texttt{layer\_bound.py} using whole rows
forms $1/F$ first, then multiplies by $-sF'$. The subtraction
is triangular because a translated support of span $(a,b)$ in
vertex lengths has $(w+1-a)(h+1-b)$ placements. The solution
$A[w,h]$ is the weight of the minimal rectangle. In particular,
it vanishes below order $w+h-1$, which is checked as an invariant.
The two orientations share $C$. Both occurrences of a
nonsquare rectangle enter the final sum. A direct implementation
of \textsc{Rectangles} in \texttt{appendix\_tests.py} used
144 shapes of width at most 12 for 276 ordered rectangles and
reproduced every coefficient through order 23.

The other implementation uses a single site at a time and
the signed four-shell formula \eqref{eq:plane23}. As in the
first calculation, exchange the axes so $w\le h$. The state is the occupancy of the preceding
$w$ sites in raster order. The oldest bit tests the upper
neighbour, the newest bit tests the left neighbour except at a
row start. Shift the state and append zero, or append one when
both tests permit it. Before applying the sign, store the
numbers of independent sets in successive powers of $2^{146}$.
The latter transition multiplies by $2^{146}$. Since $wh\le144$,
every intermediate digit is at most $2^{144}$, so addition
cannot carry between degrees. Extract the unsigned coefficients,
apply the logarithmic derivative recurrence, and multiply degree
$i$ by $(-1)^{i-1}$. This computes $C$ for the shell sum.
The two routines agree in all 24 entries.

A third calculation uses no total-span shells. Put
$D_{w,h}=-s\,d\log I_{w,h}(-s)/ds$. Then
\[
 P_{23}(s)\equiv 1+D_{23,23}-D_{22,23}-D_{23,22}+D_{22,22}
       \pmod{s^{24}} .
\]
A connected support at degree at most 23 has both vertex lengths
at most 23. For a length $a\le23$, the difference between the
numbers of placements in lengths 23 and 22 is
$(24-a)-\max(23-a,0)=1$. Applying this on both axes proves the
formula. The program \texttt{rect.py} uses disjoint-mask sums on
open rows and packs unsigned counts in base $2^{150}$, since
$\binom{529}{23}<2^{150}$. Signed intermediate sums are exact
integer linear combinations. Truncation occurs only after the
disjoint sums have regained nonnegative coefficients. The third
calculation gives the same vector.

\subsection{Exact tangent test}

The algorithms give the following vector, with the
index range in the first column.
\begin{center}\small
\begin{tabular}{@{}rl@{}}
$0$--$5$   & $1,\ 1,\ 5,\ 31,\ 209,\ 1476$\\
$6$--$10$  & $10739,\ 79780,\ 601905,\ 4595485,\ 35419710$\\
$11$--$14$ & $275109858,\ 2150537435,\ 16901814190,\ 133452123796$\\
$15$--$17$ & $1057920031536,\ 8415814301249,\ 67154532191892$\\
$18$--$20$ & $537329475734825,\ 4309891197881968,\ 34645390262565934$\\
$21$--$23$ & $279053008719294358,\ 2251703565578609928,\ 18199124231586214680$.
\end{tabular}
\end{center}
Let $a=21149$, $b=200000$, $D=b^{23}$ and write
$r_j=r_j(2)$. The integers $U,V$ below equal the slope and intercept multiplied by $D$.
\[
 U=\sum_{j=1}^{23}j r_j a^{j-1} b^{24-j},
 \qquad V=\sum_{j=0}^{23}(1-j)r_j a^j b^{23-j}.
\]
Exact integer division gives
\[
 \left\lfloor 10^6(2U-25D)/(2D)\right\rfloor=969,\qquad
 \left\lfloor 10^6 V/D\right\rfloor=96 .
\]
Thus $2U>25D$ and $V>0$. In particular the half-space bound
implies $(D-Us)B(s)\ge V$ in the open interval of convergence
of the full cubic ratio. The planar bound $\gamma_3>12.5$ follows
even if the full ratio is finite at its radius. The exact
integers appear in \texttt{logs/tangent.txt}.

\subsection{Testing the half-space inequality without deletion}

Take a base $V$ equal to the Cartesian product of two triangles.
Vertices of its $3\times3$ array are adjacent exactly when
distinct and in the same row or column. In a stack of $h$
layers join matching sites of successive copies, keeping only
$A\subseteq V$ at the bottom. With $Z_0(A)=1$, sum the possible
bottom independent sets $S$ to obtain
\[
 Z_h(A)=\sum_{\substack{S\subseteq A\\S\ {\rm independent}}}
        (-s)^{|S|}Z_{h-1}(V\setminus S),\qquad
 T_h(A,v)=Z_h(A\setminus\{v\})/Z_h(A).
\]
Only the sites just above $S$ are forbidden in the next layer.
Put $B_0=1$ and $B_h=T_h(V,v)$, independent of $v$ by transitivity.
With $R_{A,v}=T_1(A,v)$, the induction of \eqref{eq:lift}
predicts $T_h(A,v)\succeq R_{A,v}(sB_{h-1}(s))$.
For $h=1,\ldots,4$, every $A\subseteq V$ and every $v\in A$ the subset sums and
ordinary series division in \texttt{finite\_layers.py}
confirmed the inequality through order 12. Of
$4\cdot9\cdot2^8=9216$ comparisons, 6723 differed in at least
one coefficient. This tests the direction and ordering of
the comparison on finite graphs. The infinite-lattice conclusion
follows from the proof of \eqref{eq:lift}.

\subsection{A check using only the cone recursion}
In this paragraph $R$ is the limiting cubic ratio of Sect.~\ref{sec:growth}.
Set $D=10^{12}$ and initialize $a=c=e=D$. Perform the following
three integer updates in order, using fresh values, for 18 rounds.
\[
 a\gets D+\left\lfloor\frac{25a^4}{272D^3}\right\rfloor,\quad
 c\gets D+\left\lfloor\frac{25c^3a^2}{272D^4}\right\rfloor,\quad
 e\gets D+\left\lfloor\frac{25e^2c^4}{272D^5}\right\rfloor .
\]
They give $(a,c,e)=(1175474232503,1245126854545,1489406281857)$
and $25e^6>272D^6$. Indeed iteration of \eqref{eq:hierarchy}
in order $3,2,1$ from ones gives polynomial lower bounds on
$\mathcal B_3,\mathcal B_2,\mathcal B_1$. At $s_0=25/272$, monotonicity and downward rounding
keep $a/D,c/D,e/D$ below or equal to the corresponding values.
The last polynomial $p\preceq \mathcal B_1$ thus has $s_0p(s_0)^6>1$.
By continuity the strict inequality holds at some $0<s_*<s_0$.
As $R\succeq\sum_{j\ge0}(sp^6)^j$, the series for $R$ diverges
there. The root test and existence of the limit give
$\gamma_3\ge1/s_*>10.88$. This concerns the leading moment
coefficients, with no assertion about the growth of $b_j$.

\section{Integral series and two input models for pressure recovery}\label{sec:examples}

\subsection{An integer product calculation}\label{app:product}
For a finite test of \eqref{eq:intproduct}, \texttt{product.py}
enumerates site subsets in the shells of \eqref{eq:vshell} and
multiplies $(1+x)\prod_a Q_{D_a}(x,y)^{-\omega_a}$ through
degree $N$ in $x$. Each inverse is formed by a finite geometric
sum and checked by multiplication. Substitute
$X=\sum_{j=1}^N\binom{2j}j z^j/(j+1)$ by Horner's rule.
At order $n$ divide by $(1-y)^n$ starting at the constant
coefficient and check all remaining terms through $dn$ for zero.
Write $H$ for the resulting truncation of $\mathcal H$.
Take $A=uH_u/H$, $D=H_y/H$ and verify $A_y=uD_u$.
Equation~\eqref{eq:direct} with $[u^n](A-(1-y)D)$ then gives
the following coefficients. Exhaustive enumeration of bond
subsets on the different shells of \eqref{eq:shell} agrees at
every degree, including zeros.
\begin{center}\small
\begin{tabular}{@{}rrrl@{}}
\toprule
$d$ & $N$ & $r_N(d)$ & Nonzero $b_j$ for $1\le j\le N$\\
\midrule
2 & 8 & 601905 & $b_4=4,\ b_6=12,\ b_8=36$\\
3 & 7 & 909434 & $b_4=12,\ b_6=132$\\
4 & 6 & 332517 & $b_4=24,\ b_6=456$\\
5 & 5 & 52676 & $b_4=40$\\
\bottomrule
\end{tabular}
\end{center}
The coefficient arrays here serve only as a check. The working
space analysis uses the scalar algorithms in Sect.~\ref{sec:vbit}.

\subsection{Formal moments with both endpoints fixed}\label{app:formal}

Let $c=y^3(1-y)(1-y+y^2)$, $w=\tau^9(1+\tau)^{18}$,
$\tau=u(1+\tau)^2$, $W=wc$, and $D_n=\Delta A_n$. We use
$D_n$ only in this subsection. In \texttt{endpoint.py}
the arrays are ordinary integer polynomials. The triangular
recursion is $(1-W)\sum_{n\ge1}D_nu^n=uW_u$.
As in Appendix~\ref{alg:tests}, we solve in increasing order of
$n$, form $\Delta E_n=D_n-(1-y)D'_n/n$ and substitute in
\eqref{eq:direct}.
Here $\xi=t/(1+t)^2$ and $Y=(1-t)^2/(1+t)^2$. Every iteration
of $\tau$ fixes one more coefficient and the division by $n$
is exact in the integers. The return is the change in the
logarithmic derivative by \eqref{eq:direct}.

For an independent computation, \texttt{formal.py} starts from
the logarithm. For $1\le j\le\lfloor n/9\rfloor$, Lagrange
inversion gives
\begin{align*}
 \frac{n}{j}[u^n]\tau^{9j}(1+\tau)^{18j}
 &=\frac1j[z^{n-1}](1+z)^{2n}
       \frac{d}{dz}\big(z^{9j}(1+z)^{18j}\big)\\
 &=9\binom{2n+18j}{n-9j}
   +18\binom{2n+18j-1}{n-9j-1}.
\end{align*}
Take a binomial with negative lower index to be zero. Multiply
each term by $c^j$ and sum in $j$ to obtain $D_n$. Substitute
in $-\sum_{n\ge1}\xi^nD_n(Y)/n$ over the rationals, and apply
$t\,d/dt$ last. A univariate check uses
$W_*=4t^{10}(1+14t^2+t^4)(1-t^2)^6$ and
\[
 \Delta b_m=-m[t^m]W_*+
          \sum_{j=1}^m([t^j]W_*)\Delta b_{m-j},
 \qquad \Delta b_0=0.
\]
This is the coefficient equation for
$t\,d\log(1-W_*)/dt$. Through order 50 the two moment tables
agree, with 636 nonzero entries. All three derivative calculations
give $-40,-384,3808$ at orders $10,12,14$ and zero at all odd
orders tested. The all-orders equalities and the failure of
determination modulo three follow from \eqref{eq:perturbation}--\eqref{eq:pertphys}.
Only the listed restrictions on formal moments are imposed.

\subsection{A local test of the original-modulus algorithm}\label{app:localtest}

Here we use the actual zero-field model. This test of \eqref{eq:fixed} uses neither shell weights nor stored moments. For an
occupied subset $S$ put
\[
 f_v(S)={\bf1}_{v\in S}
       \left(d-\sum_{i=1}^d{\bf1}_{v+e_i\in S}\right),
 \qquad E(S)=\sum_{v}f_v(S)=d|S|-e_D(S).
\]
The $e_i$ are coordinate unit vectors and $e_D(S)$ counts bonds internal to $S$. Each such bond is counted once in the positive direction. For $D=\{v:\|v\|_1\le M-1\}$ put
\[
 Q=\sum_{S\subseteq D} x^{|S|}y^{E(S)},\qquad
 J=\sum_{0\in S\subseteq D} f_0(S)x^{|S|}y^{E(S)-1}.
\]
Every nonempty finite set has $E(S)\ge1$.
Then $[x^m]J/Q=K_m(y)$ for $1\le m\le M$. To see this,
give each site its own variable $y_v$ and replace $y^{E(S)}$
by $\prod_v y_v^{f_v(S)}$. Differentiating the logarithm at
$y_0$ and then identifying the variables gives $J/Q$.
Disconnected occupied supports factor over their components,
so only connected supports meeting zero survive. At degree $m$
they lie in the ball of radius $m-1$. The weights of a support
are unchanged by adding vacant sites. In a large box the sum of
the marked derivatives is the ordinary $y$ derivative, and all
but a vanishing fraction of the sites have this same coefficient.
This proves the identity over the integers before reduction.
The calculation requires no division by a volume.
Writing $K(x)=\sum_{m=1}^M K_m x^m$, solve $QK=J$ through
order $M$, substitute $x=X(z)$ and $y=1-\delta$, and check
that $[z^n]K$ has no terms of degree below $n-1$ in $\delta$.
Shifting the remaining coefficients down by $n-1$ defines
$P_n(\delta)$ (Appendix~\ref{alg:tests}).

The shift uses the polynomial identity in \eqref{eq:fixed}, so
$P_n(\delta)=E_n(1-\delta)$. In particular no inverse of
$\delta$, 4 or $n$ is needed in the residue ring.
The implementation \texttt{kernel.py} builds the coefficients
of $X$ in increasing order and uses exactly this shift.
For each $q=2,\ldots,37$ and $q=3(2^{256}+1)$, the nonzero
integer reference entries before reduction were
$(b_4,b_6)=(4,12)$ at $(d,M)=(2,6)$, $b_4=12$ at $(3,5)$
and $b_4=24$ at $(4,4)$. All other entries in the tested
ranges vanish. The subset enumeration deliberately uses much
more space than the scalar algorithm in Sect.~\ref{sec:vbit}.

\subsection{Further checks of the moment and pressure coefficients}\label{sec:extra}
Direct multiplication in \eqref{eq:intproduct} followed by
both logarithmic derivatives agreed with exhaustive bond counts
for $(d,N)=(2,8),(3,7),(4,6),(5,5)$ (Appendix~\ref{app:product}).
Exhaustive masks verified 795 modular queries with pins and contacts.
Free-box subsets followed by descending polynomial division gave
zero remainders and $n\mid k a_{n,k}$ for
$(d,N)=(2,8),(3,7),(4,6),(5,6)$. Independent-set deletion in
three dimensions and a site sweep agreed through order ten,
ending at $1540944687$. An independent-set frontier calculation
on 79 sorted shapes reproduced \cite[Appendix~A1]{bp} through
order 13 (Table~\ref{tab:bounds}).
For $d=2,3,4,5$ we tested deletion on balls and orthants up to
radii $4,2,2,1$, respectively. A separate subset count checked
all $k=0,\ldots,d$ on partially restricted balls up to radii
$5,3,2,2$ (49 cases). In each dimension through order 24 we
checked the two \emph{bounds} by series iteration and by
Lagrange inversion as in \eqref{eq:coneinv}.
Comparison with \cite[Appendix~A1]{bp} for $r_n$ extends to
$n=13$ in these dimensions and $n=15$ in dimension three.
Appendix~\ref{sec:cert} also verifies the planar tangent
bound and a weaker estimate from the cone recursion.

\paragraph{Modular recovery.}
Lifted recovery agreed with the cubic bond series through order
ten modulo $2,\ldots,33$. Balanced convolution through six used
47 distinct moduli $nq$, giving e.g.\ $(b_4,b_6)\bmod 9=(3,6)$.
The uncached scalar code emitted $G_m,A_m$ through two and
pressure records through four in dimensions two and three.
At $q=2,4,6,9,15,25$ we checked 300 entries of $K_m$ through
four. All 16180 box calls in the entry and pressure tests retained
their requested modulus. Another 1235 calls through order four
retained the 258-bit modulus $3(2^{256}+1)$.
With separate box data at 21 moduli,
\eqref{eq:fixed}, direct substitution and both moment moduli agreed
in 672 comparisons (through ten for $d=2,3$ and six for $d=4,5$).
The perturbation \eqref{eq:perturbation} was computed by formal
series multiplication and by Lagrange inversion through order 50.
All 636 nonzero perturbed entries and all substituted coefficients
agreed, including $(\Delta b_{10},\Delta b_{12},\Delta b_{14})
=(-40,-384,3808)$. A further calculation using a local energy
insertion in place of a box shell checked the low orders for
$d=2,3,4$ at 37 moduli (Appendix~\ref{app:localtest}).

\paragraph{Independent vertex counts.}
Another calculation eliminated connected induced vertex sets
by inclusion in descending size, avoiding rectangular shells.
It included 162913 translation classes of size eight in three
dimensions. Shifting the resulting derivative to $y=1-\delta$
and removing $\delta^{n-1}$ gave 345 correct residues at 15 moduli
through orders $9,8,6$ for $d=2,3,4$.
Direct periodic spin sums and the unnormalized transform agreed
through 12 at ten moduli. For $3\times3,3\times4,4\times4$ tori
the third coefficients before volume division were $18,12,0$.

\subsection{Checks of the normalized series}\label{app:sitecheck}

\paragraph{Mixed differences and the cutoff.}
Program \texttt{site\_series.py} defaults to \eqref{eq:siteproduct}.
Besides the scalar tests in Sect.~\ref{sec:checks},
\texttt{mixed\_tests.py} tests 27 empty-interval queries on
the tree, one per order from 0 to 26. A site sweep with exact polynomial
products and unit division verifies orders through $12,8,4$
for $d=2,3,4$, respectively. For $d=3,n=8$, the values at
$L=3,2$ are 192 and 186.

\paragraph{Sharpness for adjacent side lengths.}
For a vector $\ell$ of positive integers let $Q(\ell)$ be the
product in \eqref{eq:siteproduct} with vertex lengths
$\ell_i+\epsilon_i$. Fix an integer $M\ge3$. Suppose that
$\ell_i\ge M-2$ on every axis and put
$k=\#\{i:\ell_i=M-2\}$. Then
\begin{equation}\label{eq:cutdeficit}
 \mathcal Z_d(t)-Q(\ell)\equiv k(d-1)t^{2M}\pmod{t^{2M+2}} .
\end{equation}
In particular, write $Q_A=Q(\ell)$ when
$\ell_i=M-1-\mathbf1_{i\in A}$. Shortening the base lengths
on the axes in $A$ gives the deficit in \eqref{eq:cutdeficit}
with $k=|A|$.

To prove \eqref{eq:cutdeficit}, apply the placement count of
Sect.~\ref{sec:site} to each translation class of logarithmic
monomials. Its multiplier in $\log Q(\ell)$ is
\[
 \prod_i\big[(\ell_i+1-s_i)_+-(\ell_i-s_i)_+\big]
 =\prod_i\mathbf1_{s_i\le\ell_i}.
\]
Through order $2M$ the only classes lost have $s_i=M-1$ for
some $i$ with $\ell_i=M-2$. There must be a second positive span. By
Lemma~\ref{lem:support} it is one, all others vanish, and the
degree is exactly $2M$. Since $M-1>1$, the long axis is unique.
In the resulting two-row strip, the longitudinal cuts already
require $2(M-1)$ edges counted with multiplicity. Each nonempty
simple even set in a term of $\log P$ needs at least two transverse
edges. Without a transverse edge the support is a forest, and
the number crossing the cut between the rows is even. Thus only
the linear term $P-1$ contributes. Both distinct edges at each
longitudinal cut are forced, and parity forces exactly the two
end rungs. This rectangle has logarithmic coefficient one.
There are $k$ choices of long axis and $d-1$ transverse
directions for each. Each ordered pair gives one translation
class. The logarithms agree below degree $2M$, so the
difference at $2M$ is unchanged by exponentiation. Evenness gives
\eqref{eq:cutdeficit} through degree $2M+1$.

For arbitrary positive $\ell_i$ take $M=2+\min_i\ell_i$.
Now $k>0$, so the first error occurs at $2\min_i\ell_i+4$.
Consequently $Q(\ell)$ is correct through order $n$ if and only
if $\min_i\ell_i\ge\max(1,\lfloor n/2\rfloor-1)$. This statement
concerns the full integer prefix for the adjacent-side product.
Single odd coefficients vanish for every choice of lengths.
The first discrepancy can also vanish upon reduction modulo a
divisor of $k(d-1)$. For example, in dimension two the base
$(1,1)$ gives $Q=1+t^4$, since the only nontrivial factor
is the square. The planar expansion of Sect.~\ref{sec:interval} gives
$\mathcal Z_2-Q=2t^6+5t^8+O(t^{10})$. The integer prefix through
degree six fails, but the prefix modulo two is correct. This
example also shows that the remainder order in \eqref{eq:cutdeficit}
cannot in general be increased. Other factorizations and boundary
corrections are outside this assertion.

\paragraph{Spin check.}
Program \texttt{spin\_cutoff.py} computes $H_j$ in
\eqref{eq:spinbox} independently of the bond sweeps. Between
planes it applies a tensor product of matrices with diagonal
entries $1$ and off-diagonal entries $z$, one per site of the
plane. Within a plane it multiplies by $z$ for each disagreement.
It packs coefficients in base $2^{v+1}$. At any intermediate
step each fixed boundary assignment counts at most $2^v$
partial spin assignments, so no carry can occur between
coefficients. For $f_j=(1+t)^{m-j}(1-t)^j$ the identity
$(1-t^2)f_j'=(m-2j-mt)f_j$ gives the conversion to bond counts.
All coefficients through order 26 agree on 105 of the 123 sorted
cubic-lattice boxes below, namely all those of transverse area
at most 12. The other 18 are outside this spin check.
Separately, 48 tests of \eqref{eq:cutdeficit} cover all subsets
$A$, including the empty set, for $M=3,\ldots,10$ in $d=2$ and
$M=3,4$ in $d=3$. They compare $Q_\varnothing-Q_A$ through
degree $2M+1$ using exact polynomial products and unit division.

\paragraph{Shell calculation.}
Integrate \eqref{eq:shell} over $\Q$ with zero constant term and
exponentiate to get $\mathcal Z_d(t)\equiv\prod_a P_a(t)^{\omega_a}
\pmod{t^{N+1}}$ with the shell weights of \eqref{eq:shell}.
At $d=3,N=8$, dropping forests leaves
42 positive and 35 reciprocal factors with repetitions. At $N=26$,
\texttt{layer.cpp} uses 86 sorted nonforest shapes, multiplying
each weight by its orbit size. For $v=t^2$, $P=\sum p_i v^i$,
form $J=P^{-1}$ by $J_0=1$, $J_i=-\sum_{j=1}^i p_jJ_{i-j}$.
Multiply by $P$ or $J$ in descending degree through $v^{13}$ for
each copy modulo $2^{64}$ and $65535$ separately. This uses the
pressure sweep's box inputs and no division by an order.

For $r=15838/100000<R_3$, Corollary~\ref{cor:gghp} gives
$|a_{2j}|\le3r^{-2j}/(2j)$. Taking absolute values in the
exponential and increasing the exponent $3/2$ to $2$ yields
\[
 |g_{2m}|\le [v^m](1-v/r^2)^{-3/2}\le(m+1)r^{-2m}
 \le14r^{-26}<9\cdot10^{21}<2^{64}\cdot65535/2
 \qquad(0\le m\le13).
\]
Thus the two residues determine each signed coefficient uniquely.
We obtained $g_{26}=4539862959852$ and $g_{26}\bmod 65535=20472$.

\paragraph{Independent integer check.}
In \texttt{prefix26.cpp} a horizontal bond toggles the interval
between its endpoints in a serpentine list of plane prefix
parities. Adjacent differences with zero padding give the
outgoing mask. The sweep retains both degree parities, checks
each addition for overflow and gives 123 sorted shapes
(560 ordered boxes of total span at most 13, including forests).
In increasing total span, \texttt{reduce26.py} solves for $B_a$ by
\[
 P_a=\prod_{s\le a}B_s^{\prod_i(a_i-s_i+1)},\qquad
 \mathcal Z_3\equiv\prod_{|s|_1\le13} B_s\pmod{t^{27}} .
\]
The diagonal exponent is one. Taking logarithmic derivatives
gives \eqref{eq:inv}, proving the second identity and allowing
the larger mixed boxes to be reconstructed through order 26.
Both $g_{2m}$ and $b_{2m}$ agree with the modular calculation
for $0\le m\le13$, taking $b_0=0$. The pressure recurrence gives
the same $g_{2m}$. The mixed tree in Appendix~\ref{alg:site}
agrees on the eight reconstructed inputs of vertex lengths 12
or 13 at $q=2,6,26,65535,2^{64}$. Reconstructing the factors
of $Q_A$ also verifies \eqref{eq:cutdeficit} in all 77 cases
with $A\ne\varnothing$ and $3\le M\le13$ in dimension three.
Only the 123 tables are inputs from the integer sweep.
The large-box tests reconstruct the polynomials and do not
run the scalar graph recursion at order 26. The largest
integer array has $27\cdot2^{24}$ eight-byte entries
($3.375$ GiB).

\clearpage
\section{Pseudocode}\label{app:alg}
Use \Bits{} for pressure and \textsc{SiteStream} for $\mathcal Z_d$.
Appendices~\ref{alg:tests} and \ref{alg:cert} give finite checks,
\ref{alg:planar} specializes planar \First{}, and \ref{alg:grid}
uses tables. Ranges include endpoints unless half-open.
Missing entries and empty sums are zero. Reduce modular counts
after each operation. Keep indices, ranks, tests, labels and
integer divisions exact. Tests retain their defining parameters.

\subsection{Cut selection and bond counts}\label{alg:join}
Here $I$ denotes the actual list $\Sel$ of Sect.~\ref{sec:cut}.
\Count{} and \Entry{} use \textsc{Join} with zero accumulators.
Set $S_i=(S\triangle\partial A)\cap V(D_i)$.
In scalar mode query $S_i$ by \textsc{Source} on the stack extended
by this cut. Scan for sizes and $z=H(A)$. Retain the rank through
both calls, with no face mask or source list. Each test stores
an operator and a threshold for the row at the same index.

\par\smallskip\noindent\begin{minipage}{\linewidth}\small
\begin{verbatim}
Path(I,j):
    p = length(I); rows = []; tests = []
    if First:
        W = [count(i) for i in I preceding j]
        return W, [(>, floor(N/p)) for w in W]
    J = I
    while length(J)>1:
        split J into consecutive B,C with |B|=floor(length(J)/2)
        if Mean:   w = |C|*count(B)-|B|*count(C); t = 0
        if Budget: w = count(B); t = floor(N*|B|/p)
        append w to rows
        append ((<=, t) if j in B else (>, t)) to tests
        J = B if j in B else C
    return rows, tests
\end{verbatim}
\end{minipage}\par\smallskip

\par\smallskip\noindent\begin{minipage}{\linewidth}\small
\begin{verbatim}
Join(D,S,R; mode, n,u):                     # n,u only for Entry
    b = N in Count, n in Entry
    if b outside [0,N] or |S| odd or |S| > 2*b: return zero
    if b == 0 or |D| == 1:
        if S nonempty or required edge internal to D: return zero
        if mode == Count: return unit table at (0,0)
        return indicator(n == 0 and u == 0)
    choose first longest axis, candidate list I (shorten for First)
    for j in I:
        form D1,D2, face B; W,tests = Path(I,j); H=(W,R)
        for k = 0,...,min(b,|B|,floor(N/length(I))):
            for rank = 0,...,binomial(|B|,k)-1:
                A = descriptor(B,k,rank)
                if mark in B but outside A: continue
                define S1,S2 by restriction as above; scan for z
                if |S1|+|S2| > 2*(b-k): continue
                if mode == Count:
                    X = Count(D1,S1,H)
                    if X empty: continue
                    Y = Count(D2,S2,H)
                    for (i,x):v in X and (h,y):w in Y:
                        if i+h+k <= N and tests pass on (x+y+z)_W:
                            table[i+h+k,(x+y+z)_R] += v*w
                else:
                    for i+h = n-k, i,h >= 0:
                        for x,y in full row ranges on both children:
                            if (x+y+z)_R != u or tests fail on (x+y+z)_W: continue
                            v = Entry(D1,S1,H,i,x)
                            if v != 0: total += v*Entry(D2,S2,H,h,y)
    return table or total
\end{verbatim}
\end{minipage}\par\smallskip
\newpage
\subsection{Crossing ranks and one coefficient modulo a given integer}\label{alg:scalar}
A crossing set is encoded by its cardinality and its rank in
lexicographic order. \textsc{Member} decodes a single bit using a
temporary copy of the rank. The stack contains the ancestor cuts
of the current box, with transverse coordinates as in
Sect.~\ref{sec:rank}. In \textsc{Source}, \texttt{rootbit} is
the indicator of $x$ in the original root source. Its default
is zero for all series queries. A prescribed root source in
Proposition~\ref{prop:correct} supplies this bit before any
ancestor is tested.

\par\smallskip\noindent\begin{minipage}{\linewidth}\small
\begin{verbatim}
Member(m,k,a,t):
    for i = 0,...,t:
        if k == 0: return 0
        if k == m-i: return 1
        h = binomial(m-i-1,k-1)
        take = (a < h)
        if i == t: return indicator(take)
        if take: k = k-1
        else:    a = a-h

Source(x,stack,rootbit = 0):
    bit = rootbit
    for C in stack:                     # cuts above the current box
        if x lies on either slice incident to C:
            t = transverse index of x in the face of C
            bit = bit XOR Member(C.m,C.k,C.rank,t)
    return bit
\end{verbatim}
\end{minipage}\par\smallskip

For a positive order $n$, set the global cutoff to $n$ throughout
the recursion. The balanced convolution implements \eqref{eq:single}.
Each \Entry{} call uses the ranks above and the same modulus $q$.
The shell sum \eqref{eq:shell} then gives $b_n\bmod q$.

\par\smallskip\noindent\begin{minipage}{\linewidth}\small
\begin{verbatim}
Power(D,k,h):                         # n, q and rule are fixed
    if k == 0: return indicator(h == 0)
    if h < k: return 0
    if k == 1: return Entry(D,empty,[],h,[])
    a = floor(k/2); z = 0
    for i = 0,...,h:
        c = Power(D,a,i)
        if c != 0: z = (z + c*Power(D,k-a,h-i)) mod q
    return z
\end{verbatim}
\end{minipage}\par\smallskip

\par\smallskip\noindent\begin{minipage}{\linewidth}\small
\begin{verbatim}
Residue(d,n,q):
    M = floor(n/2); b = 0
    for s = max(0,M-2*d+1),...,M:
        w = (-1)^(M-s) * binomial(2*d-1,M-s)
        for a in weak compositions of s into d parts:
            D = box with vertex sides a+1; u = 0
            for j = 1,...,n:
                c = j*Entry(D,empty,[],j,[]) mod q
                if c == 0: continue
                for k = 0,...,n-j:
                    u = (u + (-1)^k*c*Power(D,k,n-j)) mod q
            b = (b + w*u) mod q
    return b
\end{verbatim}
\end{minipage}\par\smallskip
\newpage
\subsection{Bit queries and signed reconstruction}\label{alg:bits}
The operands in Sect.~\ref{sec:bitops} are specified by bit queries.
Indices start at the least significant bit. A magnitude has zero
bits outside its width. Arithmetic uses floor division and the
remainder in $\{0,1\}$ for division by two, even for a negative carry.

\par\smallskip\noindent\begin{minipage}{\linewidth}\small
\begin{verbatim}
ProductBit(X,Y,i):
    carry = 0
    for h = 0,...,i:
        v = carry
        for l = 0,...,h: v += Bit(X,l)*Bit(Y,h-l)
        carry = floor(v/2)
    return v mod 2

ColumnBit(offset,c,X,s,i):              # offset + sum c(j)*X(j)
    carry = offset
    for h = 0,...,i:
        v = carry
        for j = 1,...,s: v += c(j)*Bit(X(j),h)
        carry = floor(v/2)
    return v mod 2
\end{verbatim}
\end{minipage}\par\smallskip

For fixed $d,n$ the oracle $Q(d,n,q)$ returns $a\bmod q$.
The default width applies to $|a|\le(4d)^n$ for \Res{},
\textsc{VertexResidue} and \Site{}. For a moment entry use
the explicit width of Appendix~\ref{alg:vertex}, with offset zero.
In either case choose the prime-power prefix \emph{after} fixing
$w$, so that its product is at least $2^w\ge8|a|$.
Recompute $J$ for each entry as in Sect.~\ref{sec:crtbit}.
\textsc{Weight} is independent of $J$.
After preparation, \textsc{SignedBit} returns bit $h$ of $a+\delta$
in two's complement. All products are bit queries.

\par\smallskip\noindent\begin{minipage}{\linewidth}\small
\begin{verbatim}
Prepare(Q, width = default):         # retain w,s,L,J for this entry
    if width == default: w = n*ceil(log2(4*d))+3
    else: w = width
    s = length of shortest prime-power prefix for w, with m = 4*w
    L = ceil(log2(8*s))
    z = 2^(L-1)
    for i = 1,...,s: z += floor(2^L*Weight(Q,i)/modulus(i))
    J = floor(z/2^L)

Weight(Q,i):
    q = modulus(i); v = 1
    for a = 1,...,s:
        if a != i: v = v*modulus(a) mod q
    return (Q(d,n,q)*inverse(v,q)) mod q

SignedBit(Q,delta,h):
    # Prod(i) is a balanced product with factor i set to 1
    # Prod(0) includes all factors
    carry = delta
    for t = 0,...,h:
        v = carry - J*Bit(Prod(0),t)
        for i = 1,...,s: v += Weight(Q,i)*Bit(Prod(i),t)
        carry = floor(v/2)
    return v mod 2
\end{verbatim}
\end{minipage}\par\smallskip
\newpage
\subsection{Exact records and certified evaluation}\label{alg:output}
Use the magnitude scans of Sect.~\ref{sec:records}, with
column negation for a negative word. The argument $Q$ is
\Res{} or \textsc{VertexResidue}. Delimit all fields.
The last two fields are fractions even at $n=1$.

\par\smallskip\noindent\begin{minipage}{\linewidth}\small
\begin{verbatim}
Scan(X,m):
    r = 0
    for i = w-1,...,0: r = (2*r+Bit(X,i)) mod m
    return r

WriteMagnitude(X,g):
    r = 0; started = false
    for i = w-1,...,0:
        digit,r = divmod(2*r+Bit(X,i),g)
        if started or digit != 0:
            emit digit; started = true
    if not started: emit 0

BitStream(d,N,Q):
    for n = 1,...,N:
        Prepare(Q)
        emit n
        for field = 1,...,3:
            den = 1 if field == 1 else n
            delta = d if field == 3 and n even else 0
            negative = SignedBit(Q,delta,w-1)
            define X by absolute value of SignedBit(Q,delta, .)
            g = gcd(den,Scan(X,den))
            if negative: emit minus sign
            WriteMagnitude(X,g)
            if field >= 2: emit slash and den/g
        end record
\end{verbatim}
\end{minipage}\par\smallskip

For Corollary~\ref{cor:bits}, fix $|t|<r<R_d$ and put
$B(C,x,l)=Cx^l/(l(1-x^2))$. Use the floor correction in
Sect.~\ref{sec:tail}. Query terms, powers, comparisons and floors
by index and bit. The signed width for $V$ is
$P+\lceil\log_2(H+1)\rceil+\lceil\log_2(d+1)\rceil+2$.

\par\smallskip\noindent\begin{minipage}{\linewidth}\small
\begin{verbatim}
Dyadic(d,t,b,r):
    eta = abs(t)/r; z = t^2/(2-t^2)
    N = 2
    while 2^(b+2)*B(d,eta,N+2) > 1: N += 2
    k = 1
    while 2^(b+2)*(B(2,1/3,2*k+1)+B(d,z,2*k+1)) > 1: k += 1
    H = N+2*k; P = b+2+ceil(log2(H))
    Term(i):                               # i starts at 1
        if i <= N: use b_i*t^i/i by bit queries at cutoff i
        else if i <= N+k: use 2*(1/3)^l/l with l = 2*(i-N)-1
        else: use d*z^l/l with l = 2*(i-N-k)-1
        define sign,A,D for 2^P times the selected term
        return FloorTerm(sign,A,D)
    Vbit(h) = ColumnBit(0,signs(Term),magnitudes(Term),H,h)
    write signed magnitude from Vbit, then P
\end{verbatim}
\end{minipage}\par\smallskip
\newpage
\subsection{Vertex counts and moment polynomials}\label{alg:vertex}
The slice in Sect.~\ref{sec:vjoin} lies immediately to the left
of its cut. Use \textsc{Member} for both pins and translated
contact rows. The root box $D$ is fixed within each evaluation
of $Q$ and $B$. Query $Q(i,e)$ with empty pins and labels.
Use \eqref{eq:vshell} and return zero outside a coefficient range.
List extensions preserve their inputs. Pins and contact rows
refer to the same live rank. For exact list output the oracle
stores only the current indices. Set the width of Sect.~\ref{sec:vbit}
before selecting any moduli, and use it through the last output bit.
Pressure records in Appendix~\ref{alg:output} keep the default width.
All sums and products for the queried coefficient are reduced modulo $q$.

\par\smallskip\noindent\begin{minipage}{\linewidth}\small
\begin{verbatim}
VEntry(D,F,R,n,e,u):                       # fixed N,d and modulus q
    if n < 0 or n > min(N,volume(D)) or e < 0 or e > d*n: return 0
    if n == 0:
        return indicator(e == 0, u == 0, empty set satisfies F)
    if volume(D) == 1:
        return indicator(n == 1, e == d, D satisfies F, R(D) == u)
    choose first longest axis and all candidates I
    ans = 0
    for j in I:
        W,tests = Path(I,j) using Mean on occupied left slices
        H = concatenate(W,R); form D1,D2; m = size of slice j
        for k = 0,...,min(m,n,floor(N/length(I))):
            for rank = 0,...,binomial(m,k)-1:
                A = descriptor of (slice j,m,k,rank)
                if inconsistent with inherited pins on slice j: continue
                F1 = concatenate(F, [pin slice j exactly to A])
                R2 = concatenate(H, [indicator of translate(A)])
                for i = k,...,n:
                    h = n-i
                    for X,Y in row ranges for H on D1,D2:
                        if X_R + Y_R != u or tests fail on X_W+Y_W: continue
                        for c = 0,...,min(h,k):
                            for e1 = max(0,e+c-d*h),...,min(d*i,e+c):
                                v = VEntry(D1,F1,H,i,e1,X)
                                if v != 0:
                                    w = VEntry(D2,F,R2,h,e+c-e1,(Y,c))
                                    ans = (ans + v*w) mod q
    return ans
\end{verbatim}
\end{minipage}\par\smallskip

\newpage
\paragraph{From finite boxes to signed moment coefficients.}
In the listing below $Q(h,e)=[x^h y^e]Q_D$ and
$B(k,h,e)=[x^h y^e](Q_D-1)^k$ for the current box.
The listing uses cutoff $N$ for all shells. For a query of $G_m$
one may use cutoff $m$ in the shell and its box calls, as in
\texttt{vertex\_stream.py}, since \eqref{eq:vshell} is valid for
every $N\ge m$. The width $w_M$ still uses the list cutoff $N$.
For each output entry, \texttt{Oracle} fixes the choice of list
$T$ and the indices $n,e$ while the modulus $q$ varies.
Recompute the rounding integer $J$ in \textsc{Prepare}
for each new record.
The two lists use the same width $w_M$. The last loop
writes magnitudes as in Appendix~\ref{alg:output}, including a
single zero digit for zero.

\par\smallskip\noindent\begin{minipage}{\linewidth}\small
\begin{verbatim}
B(k,h,e):
    if k == 0: return indicator(h == 0 and e == 0)
    if h < k or e < 0 or e > d*h: return 0
    if k == 1: return Q(h,e)
    a = floor(k/2)
    return sum B(a,i,l)*B(k-a,h-i,e-l) over 0<=i<=h, 0<=l<=e

G(m,e):
    out = 0
    for ordered spans in the vertex shells:
        r = N-1-sum(spans); D = corresponding box
        H = sum j*Q(j,l)*(-1)^k*B(k,m-j,e-l)
            over 1<=j<=m, 0<=l<=e, 0<=k<=m-j
        out -= (-1)^r * binomial(2*d-1,r) * H
    return out mod q

C(n,e):
    return indicator(e == 0)*binomial(2*n-1,n-1)
           + sum binomial(2*n,n+m)*G(m,e) over 1<=m<=n

A(n,e):
    return sum binomial(n+j-1,j)*C(n,e-j) over 0<=j<=e

MomentLists(d,N):
    rho = 2^(-2*d-3)/(2*d)^2
    wM = 8+N*(d+5+ceil(log2(1/rho)))
    for pair (T,c) in [(G,d),(A,d-1)]:
        for n = 1,...,N:
            for e = 0,...,c*n:
                Oracle(d,n,q) = T(n,e) evaluated modulo q
                Prepare(Oracle, wM)
                emit list name, n, e and delimiters
                if SignedBit(Oracle,0,wM-1): emit minus sign
                define X by absolute value of SignedBit(Oracle,0, .)
                WriteMagnitude(X,1)
                end record
\end{verbatim}
\end{minipage}\par\smallskip
\newpage
\subsection{Modular recovery from vertex counts}\label{alg:recovery}
Use $c(n,h)$, $L_{nm}$ and $K(m,e)$ from Sect.~\ref{sec:vbit}.
For $K(m,e)$ return zero unless $0\le e<dm$. In the listing
for $G$ change the subtraction to addition and replace $jQ(j,l)$
by $(l+1)Q(j,l+1)$. A binomial coefficient with negative lower
index is zero. Equation~\eqref{eq:fixed} gives $E_n$ at the
original modulus.

\par\smallskip\noindent\begin{minipage}{\linewidth}\small
\begin{verbatim}
E(n,k,q):
    return (sum c(n,h)*L(n,m)*K(m,k-h) over 0<=h<=k, 1<=m<=n) mod q

R(a,b,h,q):
    return (-1)^h * sum binom(a,i)*binom(b+h-i-1,h-i)
                       for i=0,...,min(a,h), reduced modulo q

VertexResidue(d,j,q):
    v = d*(-1)^(j-1) mod q
    for n = 1,...,j:
        for k = 0,...,(d-1)*n:
            v = (v-E(n,k,q)*R(2*k+1,2*n+2*k+1,j-n,q)) mod q
    return v
\end{verbatim}
\end{minipage}\par\smallskip
\subsection{Formal moments and a local check}\label{alg:tests}
For Appendix~\ref{app:formal} use $c=y^3(1-y)(1-y+y^2)$,
$\xi=t/(1+t)^2$ and $Y=1-4\xi$. All divisions here are exact
integer divisions.

\par\smallskip\noindent\begin{minipage}{\linewidth}\small
\begin{verbatim}
Perturb(M):
    tau = 0
    repeat M times: tau = u*(1+tau)^2 through degree M in u
    w = tau^9*(1+tau)^18 through degree M
    D[0] = 0
    for n = 1,...,M:
        D[n] = n*w[n]*c + sum(w[j]*c*D[n-j] for j = 9,...,n-1)
        assert D[n](0) == D[n](1) == 0
        for k with coefficient a != 0 in D[n]:
            assert k <= 6*floor(n/9) < n and 3 divides a and n divides k*a
        E[n] = D[n] - (1-y)*(derivative of D[n] in y)/n
    return -(1-t)/(1+t) * sum(xi^n*E[n](Y) for n = 1,...,M) through M
\end{verbatim}
\end{minipage}\par\smallskip

For Appendix~\ref{app:localtest} use the ball of radius $M-1$
and the same $\xi$. In this calculation $Q$ and $J$ are the
unmarked and marked polynomials on that ball.

\par\smallskip\noindent\begin{minipage}{\linewidth}\small
\begin{verbatim}
LocalTest(d,M,q):
    enumerate Q through degree M-1 and J through M by subsets of D
    K[0] = 0
    for m = 1,...,M:
        K[m] = J[m] - sum(Q[j]*K[m-j] for j = 1,...,m-1) mod q
    X = 0
    repeat M times: X = z*(1+X)^2 through degree M in z, modulo q
    for n = 1,...,M:
        H = [z^n] sum(X^m*K[m](1-delta) for m = 1,...,n)
        assert all coefficients below degree n-1 in delta vanish
        P[n] = H shifted down by n-1 powers of delta
    return d*t/(1+t) - (1-t)/(1+t)*sum(xi^n*P[n](4*xi)) through M
\end{verbatim}
\end{minipage}\par\smallskip
\newpage
\subsection{Interval projection and the two planar stacks}\label{alg:planar}
The tests of Appendix~\ref{app:pruned} use the shift of the
entire crossing set. The coordinates of $W$ precede those of
$R$ in $H$. Project each comparison from the original child
intervals. A mixed-radix counter runs over their Cartesian product.

\par\smallskip\noindent\begin{minipage}{\linewidth}\small
\begin{verbatim}
RangePairs(D1,D2,i,h,W,R,u,z,tests):
    H = concatenate(W,R); v = vector of length(R)
    X = row intervals on D1 at degree i
    Y = row intervals on D2 at degree h
    for r = 1,...,length(R):                  # H = (W,R)
        t = length(W)+r; v[r] = u[r]-z[t]
        X[t] = intersect(X[t], [v[r]-max(Y[t]), v[r]-min(Y[t])])
    for t in positions of W within H:
        [a,b] = X[t]; [c,e] = Y[t]
        op,threshold = tests[t]; f = threshold-z[t]
        if op is <=:
            X[t] = [a,min(b,f-c)]; Y[t] = [c,min(e,f-a)]
        else:
            X[t] = [max(a,f+1-e),b]; Y[t] = [max(c,f+1-b),e]
    if any interval is empty: return
    for x,yW in mixed radix over X and Y_W:
        if tests pass on x_W+yW+z_W:
            yield x, concatenate(yW,v-x_R)
\end{verbatim}
\end{minipage}\par\smallskip

For the planar \First{} rule use global half-open intervals.
The flag \texttt{full} retains every row. Otherwise a row survives
only when its plane is internal to the child. In both cases
the parent retains its loop state.

\par\smallskip\noindent\begin{minipage}{\linewidth}\small
\begin{verbatim}
Descend(child,H,i,x):
    F = empty list
    for t in positions of H:
        (a,j) = plane of H[t]
        if full or child.left[a] < j < child.right[a]: append (H[t],x[t]) to F
        else if x[t] != 0: return 0
    return Entry(child,child.source,rows(F),i,labels(F))
\end{verbatim}
\end{minipage}\par\smallskip

After checking both child sources and degrees, replace the full
label loop in \Entry{} by the following loop. The flag
\texttt{joint} enables both budget tests at every depth.

\par\smallskip\noindent\begin{minipage}{\linewidth}\small
\begin{verbatim}
for x,y in RangePairs(D1,D2,i,h,W,R,u,z,tests):
    if joint and (sum(x)>i or sum(y)>h): continue
    v = Descend(D1,H,i,x)
    if v != 0: total += v*Descend(D2,H,h,y)
\end{verbatim}
\end{minipage}\par\smallskip
\newpage
\subsection{Periodic classes and the cell calculation}\label{alg:grid}
For Appendix~\ref{sec:period}, $C[r]$ denotes the class of all
bonds whose lower axial coordinate is $r$ modulo $k$.
Apply the class tests to the total labels after convolution.

\par\smallskip\noindent\begin{minipage}{\linewidth}\small
\begin{verbatim}
Periodic(D,N,k):
    out[0..N] = 0
    for r = 0,...,k-1:
        left = 0; right = k; W = []; tests = []
        while right-left > 1:
            mid = floor((left+right)/2)
            append indicator(left <= class < mid) to W
            b = floor(N*(mid-left)/k)
            append (load <= b if r < mid else load > b) to tests
            if r < mid: right = mid
            else:       left = mid
        for A subset of C[r] with |A| <= floor(N/k):
            H = unit table at (|A|,W(A))
            for cell D' of D after removal of C[r]:
                S = odd endpoints of A restricted to D'
                J = Cell(D',S,N-|A|,W)
                H = convolution(H,J) truncated at total degree N
            for (i,u),value in H:
                if tests pass on u: out[i] += value
    return out
\end{verbatim}
\end{minipage}\par\smallskip

A cell uses degree bound $m=N-|A|$. Its keys record the degree,
row sums and the parity set among vertices still to be visited.
For a bond $e$ the expression $W(e)$ denotes its vector of weights.

\par\smallskip\noindent\begin{minipage}{\linewidth}\small
\begin{verbatim}
Cell(D',S,m,W):
    J = unit table at (0,0,empty)
    for x in lexicographic vertex order:
        for e=xy with y later than x in D':
            K = copy(J)
            for (i,u,B),value in J with i < m:
                K[i+1,u+W(e),B xor {x,y}] += value
            J = K
        discard states of J with indicator(x in B) != indicator(x in S)
        delete x from the remaining parity keys, combining equal keys
    return the table with final empty parity key suppressed
\end{verbatim}
\end{minipage}\par\smallskip
\newpage
\subsection{Integer checks for the hard-core bounds}\label{alg:cert}
Use the masks $D_i$ of Appendix~\ref{sec:cyl}. Each dictionary
entry contains a signed integer. Sum over all final masks at each
height to obtain $Z_h$ in \eqref{eq:cyltransfer}.

\par\smallskip\noindent\begin{minipage}{\linewidth}\small
\begin{verbatim}
Cylinder():
    p,q = 13,1
    A = {0: 1}
    for h = 1,...,18:
        for i = 0,...,24:
            b = 2^i
            B = empty dictionary
            for mask,v in A:
                B[mask with bit i cleared] += p*v
                if (mask AND (D[i] OR b)) == 0:
                    B[mask OR b] -= q*v
            A = B
        Z[h] = sum of all values in A
    assert min(Z[1],...,Z[17]) > 0
    assert -906*10^471 < Z[18] < -905*10^471
    return Z
\end{verbatim}
\end{minipage}\par\smallskip

For Appendix~\ref{app:rect} set $M=23$. Cache the derivative
vector for the shorter width $u$ and longer height $v$. Perform
the subtraction for each ordered rectangle, with $a,b\ge1$.

\par\smallskip\noindent\begin{minipage}{\linewidth}\small
\begin{verbatim}
Rectangles(M):
    r = (1,0,...,0); cache = empty dictionary
    for p = 2,...,M+1:
        for w = 1,...,p-1:
            h = p-w; u = min(w,h); v = max(w,h)
            if (u,v) absent from cache:
                row = {empty: 1}
                repeat v times:
                    new = empty dictionary
                    for independent row masks S of length u:
                        Tsum = sum(row[T] for stored T disjoint from S)
                        new[S] = (-s)^|S| * Tsum through degree M
                    row = new
                F = sum(row[S] for all S)
                C = zero vector indexed from 0 to M
                for i = 1,...,M:
                    C[i] = -i*F[i] - sum(F[j]*C[i-j] for j = 1,...,i)
                cache[u,v] = C
            A[w,h] = copy(cache[u,v])
            for (a,b) with a<=w, b<=h and a+b<p:
                A[w,h] -= (w+1-a)*(h+1-b)*A[a,b]
            r += A[w,h]
    return r
\end{verbatim}
\end{minipage}\par\smallskip

For the tangent calculation in Appendix~\ref{sec:cert} use the
integers $U,V,D$ defined there. Both divisions take the floor.

\par\smallskip\noindent\begin{minipage}{\linewidth}\small
\begin{verbatim}
assert (10^6 * (2*U-25*D)) div (2*D) == 969
assert (10^6 * V) div D == 96
\end{verbatim}
\end{minipage}\par\smallskip

\newpage
\subsection{Normalized partition function per site}\label{alg:site}

Choose \Mean{} or \Budget{} once. For each positive output order
$n$, every graph query has global cutoff $N_{\rm graph}=n$
and modulus $q$ from \Site{}, even when the local degree is smaller.
Each root is unmarked, with empty source, row list and ancestor
stack. Number the bits of $j$ from zero. Bit $i$ gives the
increment $\epsilon_i$ in the vertex length $L+\epsilon_i$.
The corresponding span is $L-1+\epsilon_i$. In \textsc{Tree}, $[l,r)$
is half-open. A negative sign specifies a reciprocal.
Reduce sums and products modulo $q$ after each operation.

\par\smallskip\noindent\begin{minipage}{\linewidth}\small
\begin{verbatim}
Factor(d,n,j):                           # 0 <= j < 2^d
    L = max(1,floor(n/2)-1)
    D = box with vertex lengths L+bit(j,i) for i = 0,...,d-1
    return D, (-1)^(d-popcount(j))

SiteResidue(d,n,q):
    fix d,n,q for all calls below
    return Tree(0,2^d,n)

Tree(l,r,h):
    if h == 0: return 1
    if l == r or h < 4 or h odd: return 0
    if r-l == 1:
        D,sign = Factor(d,n,l)
        if sign == 1: return Entry(D,empty,[],h,[])
        total = 0
        for k = 1,...,floor(h/4):
            total = (total + (-1)^k*Power(D,k,h)) mod q
        return total
    m = floor((l+r)/2); total = 0
    for i = 0,2,...,h:
        if i == 2 or h-i == 2: continue
        v = Tree(l,m,i)
        if v != 0: total = (total + v*Tree(m,r,h-i)) mod q
    return total
\end{verbatim}
\end{minipage}\par\smallskip

Since $P_D-1\in t^4\Z[[t^2]]$, the loop for a reciprocal at
$h>0$ can omit $k=0$ and $4k>h$. In \Pow{} the code likewise
keeps only even degrees at least four times the number of
factors on each side of the convolution. This pruning uses the
empty source at the root and does not extend to arbitrary
sources in graph subproblems.
For the shell check of Appendix~\ref{app:sitecheck}, replace
the factor list by the ordered nonforest shell boxes, taking
$|\omega_a|$ copies with the sign of $\omega_a$. Use the
resulting count in place of $2^d$ and regenerate a requested
leaf by index in a fresh pass. With polynomially many leaves
the depth becomes $O_d(\log(n+2))$. Each level costs at most
$2(n+1)$ recursive calls per node, giving an additional factor
$\exp(O_d(\log^2(n+2)))$ in time and $O_d(\log^2(n+2))$ bits
for this tree at the small CRT moduli.

Use \textsc{Prepare} and \textsc{SignedBit} from
Appendix~\ref{alg:bits} and the magnitude writer from
Appendix~\ref{alg:output}. The integer field has no denominator.

\par\smallskip\noindent\begin{minipage}{\linewidth}\small
\begin{verbatim}
SiteStream(d,N):
    emit record (0,1)
    for n = 1,...,N:
        Prepare(SiteResidue)
        emit n and a field delimiter
        if SignedBit(SiteResidue,0,w-1): emit minus sign
        define X by absolute value of SignedBit(SiteResidue,0, .)
        WriteMagnitude(X,1)
        end record
\end{verbatim}
\end{minipage}\par\end{document}